\documentclass[acmsmall,screen,nonacm]{acmart}

\usepackage{xspace}
\newcommand{\R}{\texttt{R}\xspace}
\newcommand{\Ru}{\texttt{R\_}\xspace}

\newcommand{\function}[1]{\texttt{#1}}
\newcommand{\op}[1]{\texttt{#1}}

\newcommand{\selfRedundant}{\function{selfRedundant}\xspace}
\newcommand{\redundantBy}{\function{redundantBy}\xspace}
\newcommand{\flushable}{\texttt{flushable}\xspace}
\newcommand{\idempotent}{\texttt{idempotent}\xspace}
\newcommand{\commutative}{\texttt{commutative}\xspace}
\newcommand{\constructive}{\texttt{constructive}\xspace}
\newcommand{\subsumed}{\texttt{subsumed}\xspace}
\newcommand{\orderedAfter}{\texttt{ordAfter}\xspace}
\newcommand{\polog}{PO-Log\xspace}
\newcommand{\approach}{Morpheus\xspace}
\newcommand{\tool}{Morpheus\xspace}
\newcommand{\hb}{\prec_{\mathsf{hb}}}
\newcommand{\ao}{\prec_{\mathsf{ao}}}
\newcommand{\eb}{\prec_{\mathsf{eb}}}

\makeatletter
\let\Bbbk\@undefined
\makeatother
\usepackage{amssymb}
\usepackage{hyperref}
\usepackage{cleveref}
\usepackage{multirow}
\usepackage{subcaption}
\usepackage{listings}
\usepackage{tikz}
\usetikzlibrary{arrows.meta,positioning,fit,backgrounds,calc}
\usepackage{enumitem}
\usepackage{array}
\usepackage{makecell}
\usepackage{wrapfig}

\newcommand{\formula}[1]{%
\[
\begin{small}
\begin{array}{c}
#1
\end{array}
\end{small}
\]
}

\usepackage{amsthm}
\usepackage{thmtools}
\usepackage{thm-restate}

\declaretheoremstyle[
  spaceabove=6pt, spacebelow=6pt,
  bodyfont=\itshape,
  headfont=\bfseries,
  headpunct={.},
  postheadspace=0.5em,
  notefont=\normalfont,
  notebraces={(}{)}
]{cleanthm-restate}

\declaretheoremstyle[
  spaceabove=6pt, spacebelow=6pt,
  bodyfont=\normalfont,
  headfont=\bfseries,
  headpunct={.},
  postheadspace=0.5em,
  notefont=\normalfont,
  notebraces={(}{)}
]{cleandef-restate}

\declaretheorem[style=cleanthm-restate, name=Theorem,    numberwithin=section]{theorem}
\declaretheorem[style=cleanthm-restate, name=Lemma,      sharenumber=theorem]{lemma}
\declaretheorem[style=cleanthm-restate, name=Corollary,  sharenumber=theorem]{corollary}
\declaretheorem[style=cleandef-restate, name=Definition, sharenumber=theorem]{definition}
\declaretheorem[style=cleandef-restate, name=Remark,     sharenumber=theorem]{remark}
\declaretheorem[style=cleandef-restate, name=Property,  sharenumber=theorem]{property}

\usepackage[noend]{algpseudocode}
\usepackage{algorithm}
\algrenewcommand\algorithmiccomment[2][\footnotesize]{{#1\hfill\(\triangleright\) #2}}
\algblockdefx[ON]{On}{EndOn}{\textbf{on }}{\textbf{end on}}
\makeatletter
\ifthenelse{\equal{\ALG@noend}{t}}%
  {\algtext*{EndOn}}
  {}%
\makeatother

\lstdefinelanguage{VeriFx}{
  keywords={proof, forall, val, def, override, new, match, case, false, true, this, class, if, else, return},
  sensitive=true,
  morecomment=[l]{//},
  morecomment=[s]{/*}{*/},
  morestring=[b]",
}

\definecolor{red}{RGB}{200,0,0}
\definecolor{green}{RGB}{0,200,0}
\definecolor{blue}{RGB}{0,0,200}
\usepackage{ifthen}

\begin{document}

\title{Synthesizing Pure Operation-Based CRDTs}

\author{Dina Borrego}
\orcid{0009-0001-6147-9110}
\affiliation{%
  \institution{NOVA School of Science and Technology}
  \country{Portugal}}
\affiliation{%
  \institution{Vrije Universiteit Brussel}
  \country{Belgium}}
\email{d.borrego@campus.fct.unl.pt}

\author{Jim Bauwens}
\orcid{0000-0003-1310-2893}
\affiliation{%
  \institution{Vrije Universiteit Brussel}
  \country{Belgium}}
\email{jim.bauwens@vub.be}

\author{Carlos Baquero}
\orcid{0000-0002-3933-6850}
\affiliation{%
  \institution{Universidade do Porto}
  \country{Portugal}}
\email{cbm@fe.up.pt}

\author{Nuno Preguiça}
\orcid{0000-0002-1513-1527}
\affiliation{%
  \institution{NOVA School of Science and Technology}
  \country{Portugal}}
\email{nuno.preguica@fct.unl.pt}

\author{Carla Ferreira}
\orcid{0000-0003-3680-7634}
\affiliation{%
  \institution{NOVA School of Science and Technology}
  \country{Portugal}}
\email{carla.ferreira@fct.unl.pt}

\author{Elisa Gonzalez Boix}
\orcid{0000-0002-9966-6421}
\affiliation{%
  \institution{Vrije Universiteit Brussel}
  \country{Belgium}}
\email{egonzale@vub.be}

\renewcommand{\shortauthors}{{Borrego et al.}}

\begin{abstract}
Despite the widespread adoption of conflict-free replicated data types (CRDTs), designing new CRDTs remains challenging, requiring specialized expertise to ensure strong convergence while developing mechanisms, such as compaction functions, that prevent unbounded memory growth.
Prior work on synthesizing replicated data types from sequential specifications either produces mixed-consistency designs that reintroduce synchronization to ensure convergence or preserve invariants, or targets state-based CRDTs without fully automating the search for designs.
This paper presents a formal framework for synthesizing pure operation-based CRDTs, together with their compaction functions, from sequential specifications.
Given the semantic properties of a sequential specification and an arbitration order over conflicting operations, the framework derives safe compaction functions that provably preserve strong convergence and sequential semantics.
We implement the framework in \tool, a tool that enumerates all valid arbitration orders from a single specification, letting developers select from a portfolio of correct CRDT designs.
Compared to the state of the art, \tool autonomously explores all valid conflict-resolution policies within seconds.
Our evaluation shows that the synthesized designs avoid unbounded metadata growth, exhibiting metadata overhead comparable to, or in some cases lower than, manually optimized CRDTs (e.g., RWSet).
All results are mechanically verified in Rocq.

\end{abstract}


\maketitle

\section{Introduction}
Highly available systems achieve low latency and fault tolerance by replicating data across geographically distributed nodes.
To this end, they typically weaken consistency guarantees, allowing replicas to execute operations asynchronously and without coordination~\cite{eventualConsistency,Ahamad95,causal+Consistency,si,psi,localfirst}, permitting temporary divergence.
This execution model thus requires a mechanism to guarantee that all replicas eventually converge to the same state, given that communication is available.

Replicated data types (RDTs)~\cite{crdts,ecros,cloudTypes,kaki2019,pureop} have emerged as a principled approach that exposes programmers to an interface akin to that of a sequential data type, while incorporating mechanisms to keep data consistent across replicas without coordination.
Conflict-free replicated data types (CRDTs)~\cite{crdts} are a prominent class of RDTs that guarantee \emph{strong convergence}~\cite{strongConvergenceCRDTs}, i.e., replicas that have received the same updates reach equivalent states.
Despite their widespread adoption, designing new CRDTs remains complex.
Only when all operations commute (e.g., counters) can a CRDT be straightforwardly constructed, since the state is independent of the order in which operations are applied.
Otherwise, developers must identify which operations commute, decide how to resolve conflicts, and ensure the chosen policy preserves the expected semantics. This is subtle and error-prone, as it requires reasoning about all interleavings of concurrent operations and the interplay between conflict resolution and intended behavior.
As a result, programming highly available systems with convergence guarantees remains largely the domain of experts.

Prior work has explored the synthesis of correct-by-construction RDTs from sequential specifications~\cite{katara,ecros,hampaa,hamsaz}.
These works broadly fall into two categories, \emph{state-based} and \emph{operation-based}, reflecting the two primary mechanisms for achieving convergence in CRDTs~\cite{strongConvergenceCRDTs}.
Operation-based approaches, including ECROs~\cite{ecros}, HAMPA~\cite{hampaa}, and Hamsaz~\cite{hamsaz}, synthesize \emph{mixed-consist\-ency} RDTs that introduce synchronization when necessary to ensure convergence or preserve application invariants.
Katara~\cite{katara} synthesizes state-based CRDTs, but requires manual programmer intervention to specify the order of conflicting operations, preventing full automation.

This paper proposes a novel synthesis framework that automatically derives compact, coordina\-tion-free \emph{pure operation-based} CRDTs~\cite{pureop} from sequential data type specifications.
Pure op-based CRDTs are op-based CRDTs whose operations are broadcast as issued, with no pre-processing at the origin replica. The causal broadcast middleware supplies all causality information, so no operation-specific metadata is needed.
Only the concurrency semantics and compaction remain data-type-specific, making them easier to reason about and synthesize.
Given a sequential specification and a chosen conflict-resolution policy, our framework produces a compact pure op-based CRDT that, by construction, converges under weak consistency \emph{and} upholds sequential semantics.

The synthesized CRDT has two components: (1) an \emph{arbitration order} over non-commutative operations, which defines its concurrent semantics; and (2) \emph{compaction functions}, which allow it to discard operations, reducing space and computational overhead.
Given \emph{any} valid arbitration order, our framework derives the compaction functions by characterizing provably safe sufficient conditions for discarding an operation, based on three properties of the sequential specification---\emph{commutativity} (operations can be reordered), \emph{subsumption} (an operation renders an earlier one irrelevant), and \emph{constructiveness} (an operation affects the initial state)---plus an \emph{arbitration guard} ensuring that discarded operations are never needed for conflict resolution.

Our tool, \tool, implements the framework: it automates the analyses, enumerates all valid arbitration orders, and generates code for the variant the developer selects, shifting the burden of reasoning about concurrency and compaction to the synthesis procedure and making the design of correct, efficient CRDTs accessible to non-experts.
This paper makes the following contributions:
\begin{itemize}
\item A characterization of sufficient conditions, proven safe, for discarding operations, in terms of the semantic properties---commutativity, subsumption, and constructiveness, the latter two introduced here---plus an arbitration guard.
\item A synthesis framework built on a generic execution model that captures concurrency semantics through an explicit arbitration order, rather than ad-hoc conflict-resolution rules written for each CRDT; given the semantic properties and any valid arbitration order, it derives compaction functions yielding correct, compact pure op-based CRDTs.
\item Algorithms implementing the framework: a baseline for \emph{open-membership systems}, in which replicas may join or leave; a \emph{compact-state} model, with its algorithm, that absorbs operations into a compact state, removing them from the log; and, for \emph{closed-membership systems}, an optimization that exploits causal stability for more aggressive compaction.
\item Correctness proofs for all results in the paper, all mechanized in Rocq~9.2.
\item A full-fledged implementation of our framework, \tool, which takes sequential data types specified in VeriFx~\cite{verifx} and synthesizes pure op-based CRDTs in TypeScript, leveraging Flec~\cite{flec}. We show that \tool automatically generates a portfolio of compact pure op-based CRDTs as well as new application-specific designs, including a Splitwise-like application, a shopping basket, and a task manager.
Unlike Katara~\cite{katara}, the closest related synthesizer, \tool{} requires no programmer-defined conflict-resolution policy and reduces synthesis time from tens of minutes to seconds.
Our performance evaluation shows that the metadata used by the synthesized CRDTs is comparable to manually crafted designs or, in some cases, improved (e.g., RWSet).
\end{itemize}

\section{Background and Motivation}
\label{sec:background}
This section provides background on the pure operation-based (op-based) CRDT model~\cite{pureop} and motivates a novel synthesis process.
The state of a pure op-based CRDT can be derived by a partially ordered log of operations (\polog), similarly to how the state of a data type under strong consistency can be derived from a sequential log.
Replicas locally append operations to their \polog and announce them to other replicas using a \emph{reliable causal broadcast} middleware that delivers concurrent operations in an arbitrary order, and tags each operation with a causal timestamp~$t$, making concurrency explicit in the \polog.
Each replica keeps a version of the \polog that is updated as new operations, whether local or remote, are delivered.
Queries are answered by a data-type-specific \textsf{eval} function that interprets the \polog and encodes a policy for arbitrating between conflicting concurrent operations.
We illustrate this through a set CRDT. \Cref{fig:crdt-concurrency} (top) shows the \textsf{eval} function for the query \op{elems} of a remove-wins set (RWSet), which returns a value $v$ iff there exists an \op{add} of $v$ in the \polog such that all \op{rmv} of $v$ operations causally precede it.

To prevent unbounded memory growth, the \polog can be compacted through two mechanisms: \emph{causal redundancy} and \emph{causal stabilization}.
Causal redundancy discards operations that cannot affect the data type's state, encoded through two binary relations, \R and \Ru. Intuitively, \R determines whether a newly arriving operation is redundant and should not be stored, while \Ru determines whether the newly arriving operation renders existing log entries redundant. These relations are defined by the concrete CRDT implementation.
\Cref{fig:crdt-spec} (top) shows the compact RWSet from \citet{pureop}.
The \R relation classifies no operations as redundant, and the \Ru relation specifies that an arriving operation $o$ renders a stored operation $o'$ redundant iff $o'$ causally precedes $o$ (i.e., $t' \prec t$) and both refer to the same element.
Consequently, for each element, only the most recent causally ordered operation is retained, while concurrent operations on the same element coexist in the \polog.
The query operation \op{elems} returns a value $v$ if an \op{add}($v$) is present in the \polog and no \op{rmv}($v$) is.
Since \Ru discards every \op{rmv}($v$) causally followed by an operation on $v$, any remaining \op{rmv}($v$) is concurrent with or after the \op{add}($v$).
Causal stabilization applies once an operation becomes \emph{causally stable}, i.e., it is known that no concurrent operation can still be delivered.
Its causal information can then be removed from the log entry, and some CRDTs also discard operations that become redundant upon stabilization.

\paragraph{Motivation.}
While pure op-based CRDTs offer a structured model for building efficient CRDTs, developers still must encode the data type's semantics and compaction logic, a complex, error-prone process.
Even published designs contain oversights: the compact and non-compact variants of the RWSet converge but yield different results, i.e., exhibit different concurrency semantics.
\Cref{fig:rmv-wins-set-problem} shows an execution where \op{rmv}$(v)$ followed by \op{add}$(v)$ is concurrent with another \op{rmv}$(v)$ followed by \op{add}$(v)$.
In the non-compact variant (\cref{fig:crdt-concurrency}), since each \op{add}$(v)$ has a concurrent \op{rmv}$(v)$, the state is empty.
In the compact variant (\cref{fig:crdt-spec}), \Ru deems both \op{rmv}$(v)$ operations redundant and removes them from the \polog, leaving only the two \op{add}$(v)$ operations and yielding $\{v\}$.

\begin{figure}[t]
\centering
\begin{subfigure}[t]{0.38\textwidth}
\centering
{\footnotesize
\begin{align*}
&\textsf{eval}(\op{elems}, \mathit{polog}) \; \doteq \\
& \quad \{ v \mid (t, \op{add}(v)) \in \mathit{polog}\\
& \quad \land \; \forall (t',\op{rmv}(v)) \in \mathit{polog}. \; t' \prec t\}
\end{align*}
}
\vspace{2pt}
{\footnotesize
\begin{tikzpicture}[
  auto, thick,
  every node/.style={font=\tiny},
  op/.style={draw, circle, minimum size=9mm, inner sep=1pt, align=center},
  rnode/.style={draw, circle, minimum size=4.5mm, inner sep=0.8pt, align=center, opacity=0},
  hb/.style={->, thick}]
  \coordinate (C1) at (0,0);
  \coordinate (C2) at (2.4,0);
  \node[op] (rmv1) at ($(C1)+(0,0.7)$)   {$\op{rmv}(v)$\\$[1,0]$};
  \node[rnode]      at ($(rmv1.north east)+(0.05,0.05)$) {$R_{-}$};
  \node[op] (add1) at ($(C1)+(0,-0.45)$) {$\op{add}(v)$\\$[2,0]$};
  \draw[hb] (rmv1) -- (add1);
  \node[op] (rmv2) at ($(C2)+(0,0.7)$)   {$\op{rmv}(v)$\\$[0,1]$};
  \node[op] (add2) at ($(C2)+(0,-0.45)$) {$\op{add}(v)$\\$[0,2]$};
  \draw[hb] (rmv2) -- (add2);
  \node at ($(C1)!0.5!(C2)+(0,-1.1)$) {\textbf{eval}(\op{elems}) $= \{\}$};
\end{tikzpicture}
}
\caption{Non-compact RWSet: each $\op{add}(v)$ has a concurrent $\op{rmv}(v)$, so $v$ is excluded.}
\label{fig:crdt-concurrency}\label{fig:rwset-problem-orig}
\end{subfigure}
\hfill
\begin{subfigure}[t]{0.60\textwidth}
\centering
{\footnotesize
\begin{align*}
(t, o) \; \R \; \mathit{polog} \; \doteq \; & \mathrm{false} \\
(t', o') \; \Ru \; (t, o) \; \doteq \; & t' \prec t \; \land \; o.\mathrm{value} = o'.\mathrm{value} \\
\textsf{eval}(\op{elems}, \mathit{polog}) \; \doteq \; & \{ v \mid (\_, \op{add}(v)) \in \mathit{polog} \land (\_,\op{rmv}(v)) \notin \mathit{polog}\}
\end{align*}
}
\vspace{2pt}
{\footnotesize
\begin{tikzpicture}[
  auto, thick,
  every node/.style={font=\tiny},
  op/.style={draw, circle, minimum size=9mm, inner sep=1pt, align=center},
  rop/.style={draw=red, dashed, circle, minimum size=9mm, inner sep=1pt, align=center},
  rnode/.style={draw, text=red, circle, minimum size=4.5mm, inner sep=0.8pt, align=center, fill=white},
  arr/.style={->, thick}]
  \coordinate (C3) at (0,0);
  \coordinate (C4) at (2.4,0);
  \node[rop] (rmv3) at ($(C3)+(0,0.7)$)   {$\op{rmv}(v)$\\$[1,0]$};
  \node[rnode]      at ($(rmv3.north east)+(0.05,0.05)$) {$R_{-}$};
  \node[op]  (add3) at ($(C3)+(0,-0.45)$) {$\op{add}(v)$\\$[2,0]$};
  \draw[arr] (rmv3) -- (add3);
  \node[rop] (rmv4) at ($(C4)+(0,0.7)$)   {$\op{rmv}(v)$\\$[0,1]$};
  \node[rnode]      at ($(rmv4.north east)+(0.05,0.05)$) {$R_{-}$};
  \node[op]  (add4) at ($(C4)+(0,-0.45)$) {$\op{add}(v)$\\$[0,2]$};
  \draw[arr] (rmv4) -- (add4);
  \node at ($(C3)!0.5!(C4)+(0,-1.1)$) {\textbf{eval}(\op{elems}) $= \{v\}$};
\end{tikzpicture}
}
\caption{Compact RWSet: \Ru{} prunes each $\op{rmv}(v)$ once its causally later $\op{add}(v)$ is delivered, so $v$ is included.}
\label{fig:crdt-spec}\label{fig:rwset-problem-compact}
\end{subfigure}
\caption{RWSet CRDT (adapted from \citet{pureop}): specifications (top) and the same execution (bottom) under each design, yielding different states. We omit the \op{clear} operation, as it does not affect this mismatch.}
\label{fig:crdt}\label{fig:rmv-wins-set-problem}
\end{figure}

To ease the construction of \emph{correct} and \emph{efficient} CRDTs, we propose a synthesis framework, implemented in \tool, that automatically generates pure op-based CRDTs with \polog compaction from a sequential specification.
To our knowledge, this is the first fully automatic synthesis of CRDTs that are coordination-free under non-commutative concurrency \emph{and} compact by design.

\section{Overview}
This section provides an overview of our novel synthesis approach and illustrates the workflow from analyzing the sequential specification to synthesizing compacted pure op-based CRDTs.

\subsection{Synthesizing Concurrency Semantics and Log Compaction}
\label{subsection:overview-synthesizing}
Given a sequential data type specification, we automatically synthesize compact pure op-based CRDTs that preserve sequential semantics without coordination.
Since programmers reason about replicated data types through their sequential specification~\cite{sequentialSemanticsCRDTs,sequentialSemantics}, we take this as a minimal correctness contract: any execution without concurrency must produce exactly the state defined by the specification.
Designs whose sequential behavior contradicts the input specification are excluded. For instance, the Two-Phase Set~\cite{strongConvergenceCRDTs} (forbids reinsertion after removal) cannot be synthesized from the standard set specification.
Synthesizing a compact pure op-based CRDT requires establishing (1)~\emph{concurrency semantics} for resolving conflicts, and (2)~\emph{compaction functions} to bound log growth.

\paragraph{Concurrency Semantics}
To determine which operations require conflict resolution, we use a commutativity analysis (based on \citet{ecros}) that reports the conditions under which the operations commute.
For concurrent non-commutative operations, such as adding and removing an element from a set, we define \emph{concurrency semantics} by imposing an arbitration policy.
Different arbitration policies yield different CRDTs: e.g., \op{rmv} before \op{add} (add-wins) or vice versa (rmv-wins).
For conflicts between two different operation types, we generate a fixed-precedence arbitration order for the pair; for self-conflicting operations, the order is generated using a last-writer-wins policy based on a total-order oracle, such as a timestamp or replica identifier.
Operationally, when concurrent operations conflict, the runtime applies them in the arbitrated order to ensure convergence.
Causally ordered operations execute in program order to preserve sequential semantics.

\paragraph{Log Compaction}
To determine which operations can be removed from the log, we use two properties of the sequential data type: \emph{subsumption} and \emph{constructiveness}.

\emph{Subsumption} captures when a later operation renders an earlier one irrelevant (\cref{fig:adj-subsumption-prop,fig:supersedence-prop}): operation $o_1$ is subsumed by a later operation $o_2$ if executing $o_1$ followed by $o_2$ yields the same result as executing $o_2$ alone.
For example, an \op{add} followed by \op{rmv} of the same element yields the same state as \op{rmv} alone, since the \op{rmv} nullifies the effect of the \op{add}.
Our analysis identifies \emph{adjacent subsumption}, the special case where $o_1$ immediately precedes $o_2$ in the execution trace.
Subsumption is then derived from adjacent subsumption by ``sliding'' away
intervening operations that commute or are subsumed (formalized in \cref{sec:semantic-props}).
Subsumption extends to concurrent, conflicting operations, as arbitration imposes an ordering on each such pair.

\emph{Constructiveness} distinguishes \emph{constructive} operations, which affect the initial state (\cref{fig:const-prop}), from \emph{non-constructive} ones, which do not.
A non-constructive operation only affects the state after certain constructive operations have been executed.
For example, with an initially empty set, \op{rmv} is non-constructive and becomes effective only after an \op{add} of the same element.
A non-constructive operation is therefore redundant if the log contains no prior operations that enable its effect.

Subsumption and constructiveness define when an operation has no effect on the state, but redundancy also depends on conflict resolution to ensure consistent arbitration across replicas:
an operation that the arbitration policy may order \emph{after} another must be kept, even if subsumed or non-constructive, until all concurrent operations have been delivered.
Conversely, an operation that arbitration always orders \emph{before} its concurrent conflicting operations can safely be discarded, as no future delivery can change its arbitration outcome.

\subsection{\approach in a Nutshell} \label{approach-overview}

\begin{figure}[t]
\centering
\resizebox{\linewidth}{!}{%
\begin{tikzpicture}[
  node distance=1.5cm,
  box/.style={
    draw=gray!50, rectangle, rounded corners=4pt,
    minimum width=3.6cm, minimum height=1.0cm,
    align=center, font=\small, fill=gray!6, thick
  },
  boxRow2/.style={
    draw=gray!50, rectangle, rounded corners=4pt,
    minimum width=2.5cm, minimum height=1.0cm,
    align=center, font=\small, fill=gray!6, thick
  },
  inputbox/.style={
    draw=blue!40, rectangle, rounded corners=4pt,
    minimum width=2.6cm, minimum height=1.8cm,
    align=center, font=\small, fill=blue!6, thick
  },
  candidatebox/.style={
    draw=orange!50, rectangle, rounded corners=4pt,
    minimum width=2.4cm, minimum height=0.7cm,
    align=center, font=\small, fill=orange!8, thick
  },
  outbox/.style={
    draw=gray!50, rectangle, rounded corners=4pt,
    minimum width=2.6cm, minimum height=0.9cm,
    align=center, font=\small, thick
  },
  crdtoutbox/.style={
    draw=teal!50, rectangle, rounded corners=4pt,
    minimum width=2.4cm, minimum height=1.0cm,
    align=center, font=\small, fill=teal!6, thick
  },
  arrow/.style={->, thick, >=Stealth},
  darrow/.style={->, thick, >=Stealth, dashed},
  stepnum/.style={
    draw=none, circle, fill=teal!70!black, thick,
    minimum size=0.45cm, inner sep=1pt,
    font=\bfseries\footnotesize\color{white}
  },
]

\node[inputbox] (seq) {
  \textbf{Sequential}\\
  \textbf{Data Type}\\[1pt]
  {\footnotesize\textit{VeriFx format}}
};

\node[box, right=1.5cm of seq, minimum height=1.8cm] (analysis) {
  \textbf{Analysis}\\[2pt]
  \footnotesize{Commutativity}\\
  \footnotesize{Non-commutativity}\\
  \footnotesize{Subsumption}
};
\node[stepnum] at (analysis.north west) {1};
\draw[arrow] (seq) -- (analysis);

\node[box, right=1.5cm of analysis, minimum height=1.8cm] (arb) {
  \textbf{Synthesize}\\
  \textbf{Arbitration Policies}
};
\node[stepnum] at (arb.north west) {2};
\draw[arrow] (analysis) -- (arb);

\node[candidatebox, right=1.5cm of arb, yshift= 0.85cm] (crdt1) {Arbitration Policy$_1$};
\node[candidatebox, right=1.5cm of arb]                 (crdt2) {Arbitration Policy$_2$};
\node[candidatebox, right=1.5cm of arb, yshift=-0.85cm, fill=red!8, draw=red!40, dashed] (crdt3) {Arbitration Policy$_3$};

\node[above=-0.05cm of crdt1, font=\footnotesize\itshape, text=gray!55!black]
  (internallbl) {internal output};

\draw[arrow] (arb.east) -- ++(0.55,0) |- (crdt1.west);
\draw[arrow] (arb.east) --              (crdt2.west);
\draw[arrow] (arb.east) -- ++(0.55,0) |- (crdt3.west);

\node[below right=-0.12cm and -0.4cm of crdt3, font=\footnotesize\itshape, text=red!60!black] {cyclic};

\node[boxRow2, below=0.75cm of crdt3] (filter) {
  \textbf{Filter}\\
  \textbf{Cyclic Policies}
};
\node[stepnum] at (filter.north west) {3};

\draw[thick] (crdt1.south) -- (crdt2.north);
\draw[thick] (crdt2.south) -- (crdt3.north);
\draw[arrow] (crdt3.south) -- (filter.north);

\node[boxRow2, left=0.9cm of filter] (rank) {
  \textbf{Rank Policies}
};
\node[stepnum] at (rank.north west) {4};
\draw[arrow] (filter) -- (rank);

\node[outbox, left=1cm of rank, yshift= 0.52cm, fill=green!6, draw=green!40] (best) {
  Arbitration Policy$_1$\\[-1pt]{\footnotesize\color{green!50!black}\textbf{Recommended}}
};
\node[outbox, left=1cm of rank, yshift=-0.52cm, fill=red!6, draw=red!40] (bad) {
  Arbitration Policy$_2$\\[-1pt]{\footnotesize\color{red!60!black}\textbf{Not recommended}}
};

\coordinate (rankbus) at ($(rank.west)+(-0.40,0)$);
\draw[arrow] (rank.west) -- (rankbus) |- (best.east);
\draw[arrow] (rank.west) -- (rankbus) |- (bad.east);

\node[boxRow2, left=4.9cm of rank] (gen) {
  \textbf{CRDT}\\
  \textbf{Generation}
};
\node[stepnum] at (gen.north west) {5};

\coordinate (genbus) at ($(best.west)+(-0.6,0)$);
\draw[darrow] (best.west) -- (genbus) |- (gen.east);

\draw[arrow] (analysis.south) -- ++(0,-0.25) -| ([xshift=0.2cm]gen.north);
\draw[arrow] (seq.south) -- ++(0,-0.25) -| ([xshift=-0.2cm]gen.north);
\draw[arrow] (analysis.south) -- ++(0,-0.25) -| (rank.north);

\node[above=0.45cm of gen.east, xshift=0.9cm] (user){%
  \begin{tikzpicture}[scale=0.3]
  \definecolor{usercol}{RGB}{90,110,140}
  \draw[fill=usercol, draw=usercol!70!black, line width=0.4pt] (0,0.62) circle (0.34);
  \draw[fill=usercol, draw=usercol!70!black, line width=0.4pt]
    (-0.55,-0.5) -- (-0.55,-0.18)
    .. controls (-0.55,0.18) and (0.55,0.18) .. (0.55,-0.18)
    -- (0.55,-0.5) -- cycle;
\end{tikzpicture}%
};

\node[crdtoutbox, left=1.0cm of gen] (output) {
  \textbf{CRDT}\\
  \textbf{Implementation}
};
\draw[arrow] (gen) -- (output);

\end{tikzpicture}%
}
\caption{\approach overview.}
\label{fig:tool-overview}
\end{figure}

Before introducing the theoretical framework for CRDT synthesis and the algorithms that implement the synthesized CRDTs, we present the workflow for synthesizing compact pure op-based CRDTs using \approach, shown in \cref{fig:tool-overview}. Steps~1 and~5 rely on the synthesis framework of \cref{sec:framework}; steps~2--4 are \approach's exploration of the arbitration orders that the framework admits.

Developers provide a sequential data type specification in VeriFx and choose an arbitration policy among those \approach synthesizes. \approach derives everything else.
It first statically analyzes the specification to extract the commutativity, non-commutativity, and adjacent subsumption properties defined in \cref{sec:semantic-props}, and then derives the subsumption property from the adjacent subsumption and commutativity results (step~1).
Each non-commutative pair identified in step~1 requires an arbitration policy.
For each such conflict, \approach generates the possible arbitration choices: for operations of different types, a fixed precedence (``A before B'' or ``B before A''), or, for self-conflicting operations, a tie-breaker such as last-writer-wins based on an ordering key (e.g., timestamp or replica ID).
Combining one choice per conflict yields a \emph{candidate policy}.
\approach enumerates \emph{all} such candidates (step~2), and filters out those with a cyclic arbitration order (step~3), since such an order does not define how to order concurrent operations whose types lie on the cycle.
Step~3 thus retains only the acyclic valid policies.

Before presenting the valid policies to the programmer, \approach classifies each as \emph{recommended} or \emph{not recommended} (step~4):
a policy is recommended when \emph{semantically similar operations}, i.e., operations that commute and conflict with the same operations, follow a consistent pattern in the arbitration order.
For example, in a set, \op{rmv} and \op{clear} (which removes all elements) commute and both conflict with \op{add}. A policy in which a concurrent \op{add} wins over \op{rmv} but loses to \op{clear} treats them differently and is therefore not recommended.
Not-recommended policies may still suit specific use cases, so they are presented to the programmer.

The programmer then selects the CRDT variant whose policy best fits their application---in \cref{fig:tool-overview}, the dashed arrow indicates the choice of Arbitration Policy$_1$.
Unlike prior approaches, which require the programmer to specify the concurrency semantics~\cite{katara,redunt}, our approach asks only that the programmer choose among the synthesized variants.
To assist this choice, \approach generates examples illustrating each policy behavior.
Since all valid policies are precomputed, \approach could equally pick a default or generate a library with every variant. We leave this choice to developers rather than fixing a default, since the right concurrency semantics depends on the application.

Finally, \approach generates a concrete CRDT implementation from the selected policy, the analysis results from step~1, and the sequential specification (step~5).
Currently, \approach can generate annotated TypeScript code deployable in the Flec pure op-based CRDT framework~\cite{flec} and static Scala implementations.
Listing \ref{lst:rwset} (cf. \cref{sec:evaluation}) shows an example of the generated Flec code for a remove-clear-wins set: the operations from the sequential specification, annotated with the properties formally defined in \cref{sec:semantic-props}.
The output of the final step is thus an executable CRDT implementation.
Whereas steps~1--5 occur at synthesis time, the synthesized CRDT runs at deployment, using the compaction functions instantiated with the synthesized semantic properties.
The synthesized CRDT can additionally exploit causal stability to further compact the log, without requiring any changes to the synthesis process.

\begin{figure}[t]
\centering
\includegraphics[width=\textwidth]{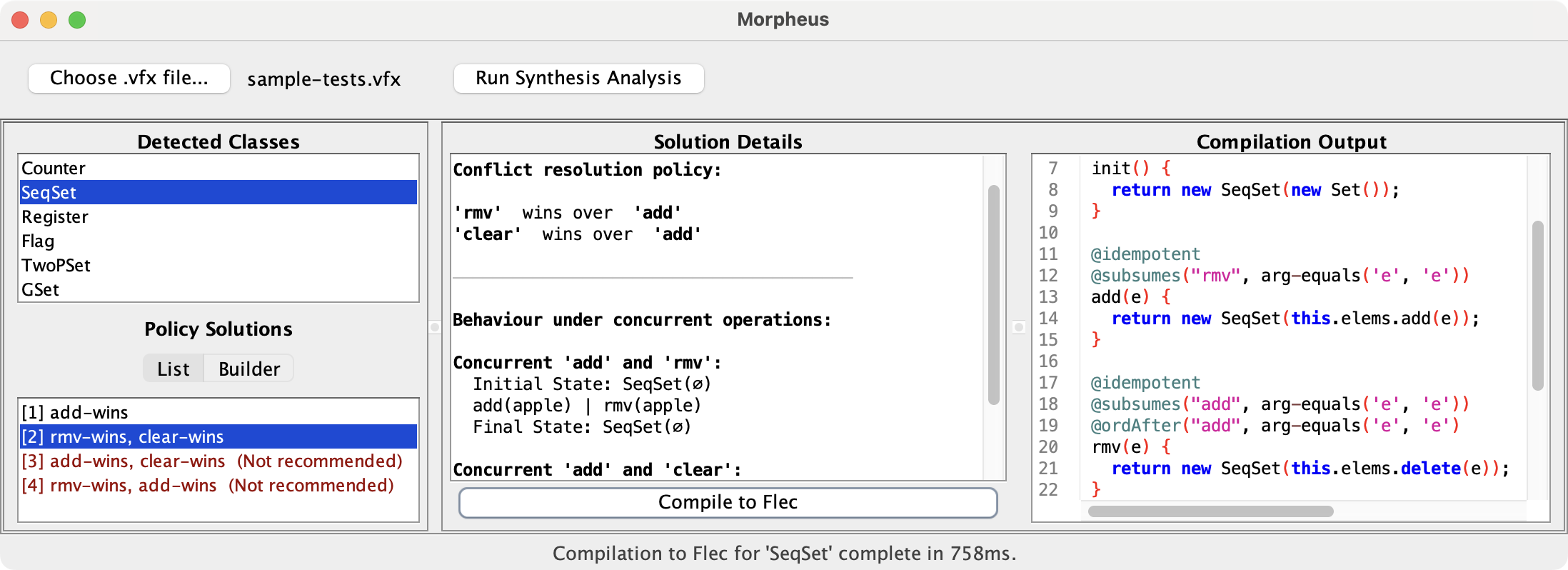}
\caption{\approach lightweight GUI.}
\label{fig:tool-ui}
\end{figure}

\approach features a lightweight GUI (shown in \cref{fig:tool-ui}) that allows users to load a VeriFx file containing sequential specifications and perform the analysis in a single step.
After selecting the data type to analyze, the GUI displays the valid arbitration policies discovered by \approach, each labeled as either recommended or not recommended (the output of step~4).
The GUI provides two different views for choosing the policy. The List view allows developers to view all generated policies and examine any of them in the Solution Details pane, which provides an overview of the policy along with generated examples illustrating its behavior under concurrency.
The Builder view lets the programmer define the policy incrementally, using the Solution Details pane to analyze how different policies behave for a given conflict and choose the policy for that conflict.
The chosen policy (highlighted in blue in \cref{fig:tool-ui}) can then be compiled directly into a TypeScript implementation deployable in Flec (shown in the Compilation Output pane).

\section{Theoretical Framework for CRDT Synthesis}
\label{sec:framework}
This section formalizes our synthesis framework, parameterized by an arbitration order over conflicting operations, and proves that, for any valid order, the execution model guarantees sequential semantics and strong convergence, and pruning preserves the materialized state.

\medskip\noindent\textit{Complete proofs for all results are in \cref{app:sec4-proofs}. The proof sketches below outline the key aspects.}

\subsection{Execution Model}
\label{sec:execution-model}

We formalize the execution model underlying our synthesis approach.

\smallskip

A sequential data type $\mathcal{S}$ is a tuple $(\Sigma,\sigma_0,\mathit{Op},\{\mathit{Arg_{op}}\}_{\mathit{op}\in \mathit{Op}},\mathit{Call},\delta)$ where:
\begin{itemize}[itemsep=0pt, topsep=2pt, parsep=0pt, partopsep=0pt,label=\textbullet,leftmargin=*]
\item $\Sigma$ is the set of states.
\item $\sigma_0\in\Sigma$ is the initial state.
\item $\mathit{Op}$ is the set of operation symbols (e.g., \op{add}, \op{rmv}).
\item $\mathit{Arg_{op}}$ is the argument domain of each $\mathit{op} \in \mathit{Op}$.
\item $\mathit{Call} \triangleq \bigcup_{\mathit{op\in Op}}\big(\{\mathit{op}\}\times \mathit{Arg_{op}}\big)$ is the set of operation calls (operation symbol with arguments).
\item $\delta:\Sigma\times \mathit{Call}\to\Sigma$ is the transition function mapping a state and call to the resulting state.
\end{itemize}
We lift $\delta$ to finite sequences of calls: $\delta^*(\sigma,\epsilon)=\sigma$ and $\delta^*(\sigma,\tau\cdot c)=\delta\big(\delta^*(\sigma,\tau),c\big)$, where $c \in \mathit{Call}$, $\tau$ is a sequence of calls, and $\epsilon$ denotes the empty sequence.
\smallskip

An abstract execution represents the complete set of delivered events, along with their ordering relationships, while abstracting away implementation-level details such as replicas.
Our definition builds on \citet{RDTsSpecDef,principlesEventualConsistency}, but replaces their total arbitration order with a relation $\ao$ that orders only concurrent conflicting events, as induced by the arbitration policy.

\begin{definition}[Abstract Execution]\label{def:abstractExec}
Fix a sequential data type and a countable set of identifiers $I$.
An abstract execution is a triple $A=(E,\hb,\ao)$ where:
\begin{itemize}[itemsep=0pt, topsep=2pt, parsep=0pt, partopsep=0pt,label=\textbullet,leftmargin=*]
\item $E\subseteq I\times \mathit{Call} \times \mathcal{P}(E)$ is a finite set of events, defined inductively over causal depth. Each event $e = (i, c, C)$ is a tuple containing a unique identifier $i$, a call $c$, and a context $C\subseteq E \setminus \{e\}$ of previously constructed events (those that causally precede $e$).
\item $\hb\subseteq E\times E$ is the happens-before relation,
defining a strict partial order on $E$ capturing causal dependencies between events.
\item $\ao\subseteq E\times E$ is the arbitration order. This relation orders concurrent conflicting events to ensure deterministic convergence and is not transitive.
\end{itemize}
\end{definition}

\noindent\textbf{Notation.}
For an event $e=(i,c,C)\in E$, write $\function{id}(e)=i$, $\function{call}(e)=c$, and $\function{ctx}(e)=C$.
Let $e_i$ denote the event with $\function{id}(e_i)=i$, and let $c_i=\function{call}(e_i)$.
For $e,e'\in E$, write $e \parallel e'$ iff $\neg(e \hb e') \land \neg(e' \hb e)$.
For a sequence of events $\tau = e_1 \cdots e_n$, $\function{call}(\tau) = c_1 \cdots c_n$.
For any relation $R \subseteq E \times E$, we write $e_1 \,R\, e_2$ for $(e_1,e_2)\in R$.
We write $A' = (E',\, \hb\mid_{E'},\, \ao\mid_{E'})$ for the sub-execution of $A$ induced by $E' \subseteq E$, where $\mid_{E'}$ denotes restrictions to $E'$.
\smallskip

The arbitration order $\ao$ is induced by the following arbitration policy on events.

\begin{definition}[Arbitration Policy]\label{def:arbPolicy}
An \emph{arbitration policy} is a pair $(\function{orderedAfterCall}, \Omega)$ where
\formula{
\function{orderedAfterCall} : \mathit{Call} \times \mathit{Call} \to \mathbb{B}
}
orders conflicting calls of different operation types, i.e., for all calls $c_1, c_2$ with $\neg\,\function{commutative}(c_1,c_2)$ and $c_1.\mathit{op} \neq c_2.\mathit{op}$, exactly one of $\function{orderedAfterCall}(c_1,c_2)$ and $\function{orderedAfterCall}(c_2,c_1)$ holds.
$\Omega$ is a deterministic total order on events, computable from finite event metadata (e.g., the lexicographic order on timestamps), used to resolve self-conflicting occurrences (where $c_1$ and $c_2$ share the same operation type).
The induced arbitration relation on events is defined as:
\formula{
\orderedAfter(e_1, e_2) \triangleq \neg\,\function{commutative}(c_1, c_2) \;\land\; \bigl(\function{orderedAfterCall}(c_1, c_2) \;\lor\; (c_1.\mathit{op} = c_2.\mathit{op} \;\land\; \Omega(e_1,e_2))\bigr).
}
We write $\neg\orderedAfter(e, \_)$ to mean $e$ is \emph{never} ordered after in any conflict, with any event that may ever be delivered, not only those currently in $E$.
A policy is \emph{valid} if the relation induced by \function{orderedAfterCall} on operation types is acyclic.\label{def:valid-policy}
\end{definition}

The system evolves by \emph{extending} the current abstract execution upon event delivery, updating $E$, $\hb$, and $\ao$ as defined in \cref{def:abstract-execution-extension}. We assume an event is added only after all its causal dependencies have been added.

\begin{definition}[Abstract Execution Extension]
\label{def:abstract-execution-extension}
Let $A = (E, \hb, \ao)$ be an abstract execution, with $E$ the set of events, and let $e\notin E$.
Define
\formula{A \cup^+ \{e\} \;\triangleq\; \big(E\cup\{e\},\,\hb^*, \ao^*),}
where
\begin{small}
\begin{align*}
\hb^* \;\triangleq\;& \hb \;\cup\; \{e' \hb e \mid e' \in \function{ctx}(e)\} \\
\ao^* \;\triangleq\;& \ao \;\cup\; \{e' \ao e \mid e' \notin \function{ctx}(e) \land \orderedAfter(e, e')\}
\;\cup\; \{e \ao e' \mid e' \notin \function{ctx}(e) \land \orderedAfter(e', e)\}.
\end{align*}
\end{small}
\end{definition}

According to this definition, an event takes effect after all preceding events.
Among concurrent events, it is placed before those ordered after it and after those ordered before it.
Consequently, the only events that remain unordered with respect to the new event are the concurrent events whose calls commute with it.
This motivates the following \emph{effective-before} relation.

\begin{definition}[Effective-Before]\label{def:effective-before}
For $A = (E, \hb, \ao)$, define the effective-before relation
\formula{
  \eb \;\triangleq\; \hb \,\cup\, \ao \;\subseteq\; E \times E.
}
That is, $e_i \eb e_j$ holds iff there is a direct ordering constraint between them: $e_i \hb e_j \lor e_i \ao e_j$.
\end{definition}

Although $\hb$ is a partial order and the policy is valid, $\eb$ may contain cycles.
For example, if $e_1 \hb e_2$ and $e_3$ is concurrent with both, with pairwise non-commuting calls, a valid policy may order $e_3$ after $e_2$ and $e_1$ after $e_3$, yielding $e_1 \eb e_2 \eb e_3 \eb e_1$.
Such cycles involve at least three events, as $\ao$ never relates $\hb$-ordered events.
We resolve them deterministically with \function{ensureAcyclic} (\cref{subsec:cycles}), which computes an acyclic subrelation of $\eb$: it first drops the orderings $e' \hb e$ whose calls commute, and then drops $\ao$-orderings only where needed to break the remaining cycles.
We still keep these orderings in $\eb$, as they can enable further pruning.

\begin{definition}[Linear Extension]\label{def:linear-extension}
A \emph{linear extension} of $A$ is any sequence $\tau$ of all elements of $E$ that respects $\eb$ if $\eb$ is acyclic, and otherwise respects
$\function{ensureAcyclic}(E, \eb) \subseteq \eb$.
We write $\delta^{*}\!\bigl(\sigma_0, \function{call}(\tau)\bigr)$ for the state obtained by applying the calls of $\tau$, in order, from the initial state $\sigma_0$.
\end{definition}

\subsection{Semantic Properties for CRDT Synthesis}
\label{sec:semantic-props}

We now establish the three semantic properties of the sequential specification, namely commutativity, subsumption, and constructiveness, that underpin both arbitration and redundancy.

\subsubsection{Commutativity}
\label{subsec:commutativity}
\begin{figure}[t]
  \centering

  \begin{subfigure}[t]{0.20\linewidth}
    \centering
    \begin{tikzpicture}[
      >=stealth,
      every node/.style={font=\small}
    ]
      \node (s0)  at (0,0)    {$\sigma$};
      \node (s1p) at (1.2,0)  {$\sigma'$};
      \node (s1)  at (2.4,0)  {$\sigma_1$};
      \draw[->] (s0) -- node[above] {$c_1$} (s1p);
      \draw[->] (s1p) -- node[above] {$c_2$} (s1);
      \node (t0)  at (0,-0.65)   {$\sigma$};
      \node (t1p) at (1.2,-0.65) {$\sigma''$};
      \node (t2)  at (2.4,-0.65) {$\sigma_2$};
      \draw[->] (t0) -- node[above] {$c_2$} (t1p);
      \draw[->] (t1p) -- node[above] {$c_1$} (t2);
      \node at (2.4,-0.32) {\rotatebox[origin=c]{90}{$=$}};
    \end{tikzpicture}
    \subcaption{Commutativity.}\label{fig:commutativity}
  \end{subfigure}\hfill
  \begin{subfigure}[t]{0.25\linewidth}
    \centering
    \begin{tikzpicture}[
      >=stealth,
      every node/.style={font=\small}
    ]
      \node (s0)  at (0,0)    {$\sigma$};
      \node (s1p) at (1.2,0)  {$\sigma'$};
      \node (s1)  at (2.4,0)  {$\sigma_1$};
      \draw[->] (s0) -- node[above] {$c_1$} (s1p);
      \draw[->] (s1p) -- node[above] {$c_2$} (s1);
      \node (t0) at (0,-0.65) {$\sigma$};
      \node (t2) at (2.4,-0.65) {$\sigma_2$};
      \draw[->] (t0) -- node[above] {$c_2$} (t2);
      \node at (2.4,-0.32) {\rotatebox[origin=c]{90}{$=$}};
    \end{tikzpicture}
    \subcaption{Adjacent subsumption.}\label{fig:adj-subsumption-prop}
  \end{subfigure}\hfill
  \begin{subfigure}[t]{0.28\linewidth}
    \centering
    \begin{tikzpicture}[
      >=stealth,
      every node/.style={font=\small}
    ]
      \node (s0)  at (0,0)    {$\sigma$};
      \node (s1p) at (1.2,0)  {$\sigma'$};
      \node (s2p) at (2.4,0)  {$\sigma''$};
      \node (s1)  at (3.6,0)  {$\sigma_1$};
      \draw[->] (s0) -- node[above] {$c_1$} (s1p);
      \draw[->] (s1p) -- node[above] {$\cdots$} (s2p);
      \draw[->] (s2p) -- node[above] {$c_2$} (s1);
      \node (t0)  at (0,-0.65) {$\sigma$};
      \node (t1p) at (1.8,-0.65) {$\sigma'''$};
      \node (t2)  at (3.6,-0.65) {$\sigma_2$};
      \draw[->] (t0) -- node[above] {$\cdots$} (t1p);
      \draw[->] (t1p) -- node[above] {$c_2$} (t2);
      \node at (3.6,-0.32) {\rotatebox[origin=c]{90}{$=$}};
    \end{tikzpicture}
    \subcaption{Subsumption.}\label{fig:supersedence-prop}
  \end{subfigure}\hfill
    \begin{subfigure}[t]{0.20\linewidth}
    \centering
    \begin{tikzpicture}[
      >=stealth,
      every node/.style={font=\small}
    ]
      \node (s0) at (0,0)   {$\sigma_0$};
      \node (s1) at (1.2,0) {$\sigma_1$};
      \draw[->] (s0) -- node[above] {$c_1$} (s1);
      \node at (0.6,-0.65) {$\sigma_0 \neq \sigma_1$};
    \end{tikzpicture}
    \subcaption{Constructiveness.}\label{fig:const-prop}
  \end{subfigure}

  \caption{Semantic properties.}
\end{figure}
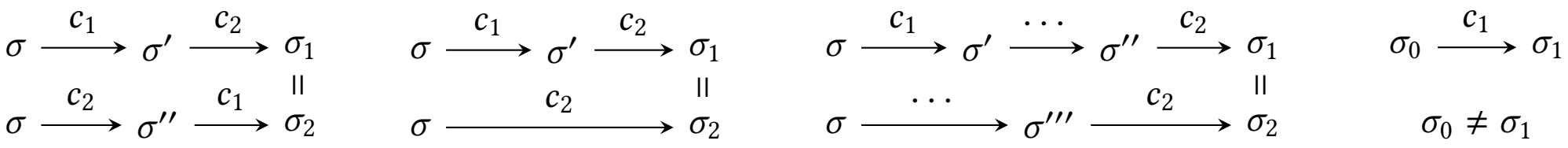

Commutativity characterizes whether two calls can be freely permuted without affecting the resulting state (see \cref{fig:commutativity}).
If two calls do not commute, concurrent executions may diverge unless the CRDT imposes a deterministic order between them.
Non-commuting pairs are thus the source of potential concurrency conflicts, and it is precisely these pairs that $\ao$ orders under the arbitration policy in \cref{def:arbPolicy}.

\begin{definition}[Commutativity]
Let $c_1$ and $c_2$ be two calls. We say $c_1$ and $c_2$ are \emph{commutative} if applying them in either order from any state $\sigma \in \Sigma$ yields equivalent states. Formally,
\formula{
\commutative(c_1, c_2) \;\triangleq\;
\forall \sigma \in \Sigma.\;
\delta^*(\sigma,\, c_1 \cdot c_2) \;=\; \delta^*(\sigma,\, c_2 \cdot c_1).
}
\end{definition}

\subsubsection{Subsumption}
Subsumption characterizes ordered pairs of calls $(c_1,c_2)$ such that, under the sequential semantics, executing $c_2$ after $c_1$ yields the same state as executing $c_2$ alone. In other words, the final state is entirely determined by $c_2$.
We first define adjacent subsumption (\cref{fig:adj-subsumption-prop}), then generalize it to allow other calls to appear between the two adjacent subsumed calls (\cref{fig:supersedence-prop}).

\begin{definition}[Adjacent Subsumption]
\label{def:adjSupersedence}
A call $c_1$ is \emph{adjacent subsumed} by $c_2$ if applying $c_1$ before $c_2$ has no effect, that is, for all $\sigma \in \Sigma$, the result equals that of applying $c_2$ alone.
Formally,
\formula{
\function{adjacentSubsumed}(c_1, c_2) \; \triangleq \;
\forall \sigma\in\Sigma.\;
\delta^*(\sigma,\,c_1\cdot c_2)\;=\;\delta^*(\sigma,\, c_2).
}
\end{definition}

The notion of adjacent subsumption only considers pairs of \emph{adjacent} calls.
However, the effect of an earlier call may be subsumed by a later call even when other calls occur in between.
We generalize adjacent subsumption to a notion of subsumption that allows other calls to appear between the two calls we analyze.
The next lemma formalizes the resulting ``sliding'' behavior: when $c_1$ or $c_2$ can slide past every other call (either by commutativity or adjacent subsumption), the two calls can become adjacent without changing the resulting state, allowing $c_1$ to be eliminated.

\begin{restatable}[Subsumption Sliding]{lemma}{Sliding}
\label{lem:sliding}
Let $c_1$ and $c_2$ be two calls with $\function{adjacentSubsumed}(c_1, c_2)$.
Suppose that either
\begin{itemize}[itemsep=0pt,topsep=2pt,parsep=0pt,partopsep=0pt,label=\textbullet,leftmargin=*]
  \item \emph{(right-sliding)} \hspace{2pt} $\forall c_j \in \mathit{Call}.\; \commutative(c_1, c_j) \lor \function{adjacentSubsumed}(c_1, c_j)$, or
  \item \emph{(left-sliding)} \hspace{9pt} $\forall c_j \in \mathit{Call}.\; \commutative(c_j, c_2) \lor \function{adjacentSubsumed}(c_j, c_2)$.
\end{itemize}
Then, for every state $\sigma \in \Sigma$ and every finite sequence $\gamma$ of calls,
\(
\delta^*(\sigma,\, c_1 \cdot \gamma \cdot c_2)
\;=\;
\delta^*(\sigma,\, \gamma \cdot c_2).
\)
\end{restatable}
\begin{proof}
By induction on the length of $\gamma$. The base case follows from adjacent subsumption. For the inductive step of left-sliding, each intervening call $c_j$ either commutes with $c_2$ (swap and apply induction) or is adjacent-subsumed by $c_2$ (apply adjacent subsumption, then induction). The right-sliding argument is similar, with $c_1$ instead of $c_2$, and $c_1$ being adjacent-subsumed by $c_j$.
\end{proof}

\begin{definition}[Subsumption]
\label{def:supersedence}
Let $c_1$ and $c_2$ be two calls. We say $c_1$ is \emph{subsumed} by $c_2$ iff
for every state $\sigma \in \Sigma$ and every finite sequence $\gamma$ of calls,
\(
\delta^*(\sigma,\, c_1 \cdot \gamma \cdot c_2)
\;=\;
\delta^*(\sigma,\, \gamma \cdot c_2).
\) Formally,
\formula{
\function{subsumed}(c_1, c_2) \; \triangleq \;
\forall \gamma\, \forall \sigma\in\Sigma.\;
\delta^*(\sigma,\,c_1\cdot \gamma \cdot c_2)\;=\;\delta^*(\sigma,\, \gamma \cdot c_2).
}

\end{definition}

\begin{property}[Idempotence]\label{rem:idempotence}
Idempotence is the property that repeating a call has no additional effect beyond its first application.
Idempotence is the special case of subsumption obtained by instantiating it with two identical calls.
By \cref{def:supersedence}, $\function{subsumed}(c,c)$ implies that, for every $\sigma$ and every $\gamma$, $\delta^*(\sigma,\, c \cdot \gamma \cdot c)=\delta^*(\sigma,\, \gamma \cdot c),$
and in particular (taking $\gamma=\epsilon$) we get $\delta^*(\sigma,\, c\cdot c)=\delta^*(\sigma,\, c),$ which corresponds to adjacent idempotence.
In the set example, \op{add} is an idempotent call.
\end{property}

\subsubsection{Constructiveness}
Constructiveness characterizes calls that can contribute a net effect to the state when applied to the initial state (see \cref{fig:const-prop}).

\begin{definition}[Constructiveness]
\label{def:constructiveness}
Let $\sigma_0$ be the initial state. A call $\mathit{c}$ is said to be \emph{constructive} iff,
applying the call in $\sigma_0$ generates a different result than $\sigma_0$.
Formally,
\formula{
\constructive(c) \; \triangleq \;
\delta^*(\sigma_0, c)\neq\sigma_0.
}
\end{definition}

For a set that is initially empty, \op{add} is constructive whereas \op{rmv} is not.
Non-constructive calls can nevertheless affect the state by interacting with constructive calls: \op{rmv} does not affect the initial state, yet changes the state when following an \op{add} of the same element.

\subsection{Compact Designs through Redundancy} \label{sec:synthesis}
We now formalize the identification of redundant events using the semantic properties established above.
\Cref{sec:state-effective} defines \emph{state-effective} and \emph{state-ineffective} events based on constructiveness and subsumption.
\Cref{sec:redundant-events} shows that state-ineffectiveness alone is insufficient as a redundancy criterion and refines it into a notion of \emph{redundant events} by adding an arbitration guard.
\Cref{sec:redundancy-rules} simplifies \texttt{redundantEvents} into two local rules~\eqref{rule:R1} and~\eqref{rule:R2} and
\cref{sec:redundancy-relations} lifts these rules into the binary relations \redundantBy and \selfRedundant used by the algorithm.

\subsubsection{State-Effective and State-Ineffective Events}
\label{sec:state-effective}

We define \emph{state-effective events} as those that are either (1) constructive and not subsumed by any later event, or (2) non-constructive and non-commutative with some event that is effective-before them.
Formally, given $A=(E,\hb,\ao)$,
\begin{small}
\begin{align*}
\texttt{stateEffective} \;=\; &\big\{ \, e_i \in E \mid\constructive(c_i) \;\land\; \nexists e_j \in E.\;\big(\, e_i \eb e_j \; \land \;
\subsumed(c_i,c_j)\, \big)
 \, \big\}  \; \cup \\
& \big\{\, e_i \in E \mid \neg\texttt{constructive}(c_i) \land \exists e_j \in E.\, (e_j \eb e_i \land \neg\texttt{commutative}(c_i, c_j)\big)\, \big\}
\end{align*}
\end{small}

The \emph{state-ineffective events} are the complement.
For constructive events, state-ineffectiveness means their effect \emph{is} subsumed: they are effective-before an event that subsumes them.
For non-constructive events, a sufficient criterion is that they commute with every event effective-before them. Therefore, they can be moved to the front of any linearization, where they have no effect:
\begin{small}
\begin{flalign*}
\texttt{stateIneffective} \;=\; & \big\{\, e_i \in E \mid \constructive(c_i)\;\land\; \exists e_j \in E.\ \big(\,e_i \eb e_j \;\land\; \subsumed(c_i,c_j)\,\big) \,\big\} \; \cup \\
& \big\{ \, e_i \in E \mid \neg\constructive(c_i)\;\land\; \forall e_j \in E.\ \big(\,e_j \eb e_i \! \implies \! \commutative(c_i,c_j)\,\big) \big\}
\end{flalign*}
\end{small}

\subsubsection{Redundant Events}
\label{sec:redundant-events}

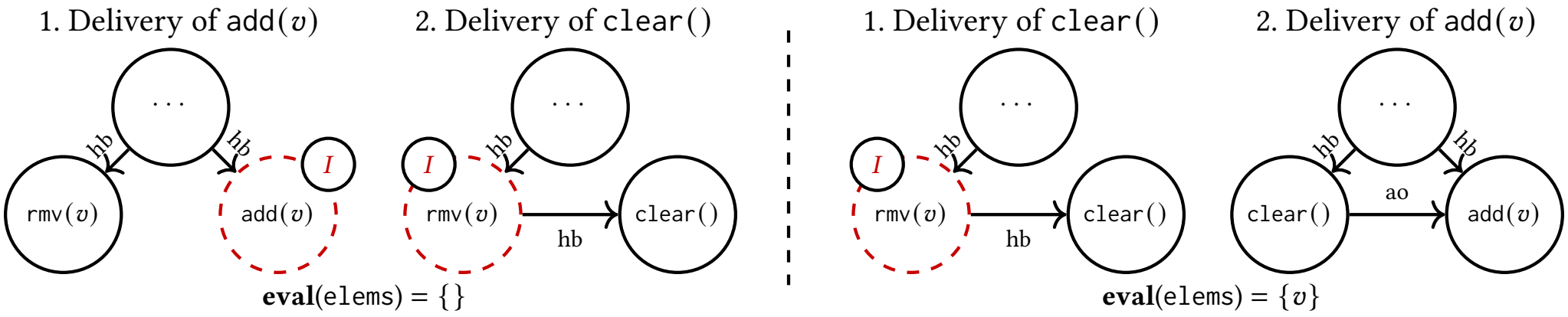
\begin{figure}[t]
\centering
\tikzset{
  f7/.style={thick, every node/.style={font=\tiny}},
  op/.style={draw, circle, minimum size=10mm, inner sep=1pt, align=center},
  rop/.style={draw=red, dashed, circle, minimum size=10mm, inner sep=1pt, align=center},
  rtag/.style={draw, text=red, circle, minimum size=4.5mm, inner sep=0.8pt, align=center, fill=white},
  arr/.style={->, thick}
}

\begin{minipage}[t]{0.45\linewidth}
\centering
\begin{minipage}[t]{0.49\linewidth}
\centering
{\footnotesize 1. Delivery of $\op{add}(v)$\par}
\vspace{0.5mm}
\begin{tikzpicture}[baseline, f7]
  \node[op] (top) {$\cdots$};
  \node[op,  below left=2mm and 2mm of top] (rmv) {$\op{rmv}(v)$};
  \node[rop, below right=2mm and 2mm of top] (add) {$\op{add}(v)$};
  \node[rtag] at ($(add.north east)+(2pt,2pt)$) {$I$};
  \draw[arr] (top) -- node[sloped,above] {hb} (rmv);
  \draw[arr] (top) -- node[sloped,above] {hb} (add);
\end{tikzpicture}
\end{minipage}\hfill
\begin{minipage}[t]{0.45\linewidth}
\centering
{\footnotesize 2. Delivery of $\op{clear}()$\par}
\vspace{0.5mm}
\begin{tikzpicture}[baseline, f7]
  \node[op] (top) {$\cdots$};
  \node[rop, below left=2mm and 2mm of top] (rmv) {$\op{rmv}(v)$};
  \node[op,  below right=2mm and 2mm of top] (clr) {$\op{clear}()$};
  \node[rtag] at ($(rmv.north west)+(2pt,2pt)$) {$I$};
  \draw[arr] (top) -- node[sloped,above] {hb} (rmv);
  \draw[arr] (rmv) -- node[below] {hb} (clr);
\end{tikzpicture}
\end{minipage}

\par\vspace{0.5mm}
{\scriptsize{\textbf{eval}(\op{elems}) $= \{\}$}}
\end{minipage}
\hspace{0.8em}
\begin{minipage}[t]{0.01\linewidth}
\centering
\raisebox{0pt}[0pt][0pt]{%
  \begin{tikzpicture}[baseline]
    \draw[dashed, thick] (0,0) -- (0,-2.2);
  \end{tikzpicture}%
}
\end{minipage}
\hspace{0.8em}
\begin{minipage}[t]{0.45\linewidth}
\centering
\begin{minipage}[t]{0.45\linewidth}
\centering
{\footnotesize 1. Delivery of $\op{clear}()$\par}
\vspace{0.5mm}
\begin{tikzpicture}[baseline, f7]
  \node[op] (top) {$\cdots$};
  \node[rop, below left=2mm and 2mm of top] (rmv) {$\op{rmv}(v)$};
  \node[op,  below right=2mm and 2mm of top] (clr) {$\op{clear}()$};
  \node[rtag] at ($(rmv.north west)+(2pt,2pt)$) {$I$};
  \draw[arr] (top) -- node[sloped,above] {hb} (rmv);
  \draw[arr] (rmv) -- node[below] {hb} (clr);
\end{tikzpicture}
\end{minipage}\hfill
\begin{minipage}[t]{0.49\linewidth}
\centering
{\footnotesize 2. Delivery of $\op{add}(v)$\par}
\vspace{0.5mm}
\begin{tikzpicture}[baseline, f7]
  \node[op] (top) {$\cdots$};
  \node[op, below left=2mm and 2mm of top] (clr) {$\op{clear}()$};
  \node[op, below right=2mm and 2mm of top] (add) {$\op{add}(v)$};
  \draw[arr] (top) -- node[sloped,above] {hb} (clr);
  \draw[arr] (top) -- node[sloped,above] {hb} (add);
  \draw[arr] (clr) -- node[sloped,above] {ao} (add);
\end{tikzpicture}
\end{minipage}

\par\vspace{0.5mm}
{\scriptsize{\textbf{eval}(\op{elems}) $= \{v\}$}}
\end{minipage}
\caption{The same abstract execution extended in two delivery orders. Removing the state-ineffective events yields a different state in each delivery order, so state-ineffectiveness is not enough for redundancy.}
\label{fig:abstract-vs-partial}
\end{figure}

\texttt{stateIneffective} does not yet capture redundancy.
Since concurrent events may arrive later, an event that appears state-ineffective in the current prefix may still be needed to resolve future conflicts and guarantee convergence.
Consider a set extended with \op{clear}, which removes all elements, under a (not-recommended) policy that orders \op{add} before \op{rmv} and \op{clear} before \op{add}.
\Cref{fig:abstract-vs-partial} shows two extension orders for an abstract execution in which $\op{rmv}(v)$ has been delivered, with \op{clear}$()$ causally after it and \op{add}$(v)$ concurrent with both, assuming that state-ineffective events are removed as soon as they become state-ineffective.
In the \textbf{left extension}, \op{add}$(v)$ is delivered before \op{clear}$()$ and is state-ineffective, as the concurrent \op{rmv}$(v)$ is ordered after it and subsumes it.
When \op{clear}$()$ arrives, it subsumes \op{rmv}$(v)$, making it also state-ineffective, and resulting in the empty set.
In the \textbf{right extension}, \op{clear}$()$ arrives first and subsumes \op{rmv}$(v)$. When \op{add}$(v)$ arrives, \op{rmv}$(v)$ is no longer in the abstract execution, so \op{add} takes effect and the state contains $v$.
Both extensions respect causal delivery, yet diverge, because \texttt{stateIneffective} depends on which concurrent events are visible at decision time, so it is sensitive to delivery order.

To define redundancy correctly, we exclude from \texttt{stateIneffective} any event that may affect arbitration.
Therefore, an event is redundant only if it is \emph{never} needed for conflict resolution, that is, only if the arbitration policy never orders it after a concurrent conflicting event. Formally:

\begin{small}
\begin{flalign*}
\texttt{redundantEvents} \;= &\\[-2pt]
& \hspace{-50pt} \big\{ \,e_i \in E \;\mid \constructive(c_i) \land \neg\orderedAfter(e_i, \_)  \land \exists e_j \in E.\; \big(\, e_i \eb e_j \land
\subsumed(c_i,c_j) \, \big) \, \big\} \; \cup \\
& \hspace{-50pt}\big\{\,e_i \in E \;\mid \neg \constructive(c_i) \land \neg\orderedAfter(e_i, \_) \land
\forall e_j \in E.\; \big(\,e_j \eb e_i \! \implies \! \commutative(c_i,c_j)\, \big) \, \big\}
\end{flalign*}
\end{small}

Redundant events are the state-ineffective events that can be safely removed without affecting arbitration; the others must be retained for consistent conflict resolution. In \cref{fig:abstract-vs-partial}, neither \op{rmv}$(v)$ nor \op{add}$(v)$ is redundant, as each may be ordered after a concurrent conflicting event (\op{rmv} after \op{add}, and \op{add} after \op{clear}), so both are retained under either delivery order. In contrast, \op{clear}$()$ is never ordered after any conflicting event and is non-constructive, so it is redundant only if every event effective-before it commutes with it (i.e., if all preceding events are \op{rmv}s).

\subsubsection{Redundancy Rules}
\label{sec:redundancy-rules}
We now extract \emph{redundancy rules} that can be evaluated incrementally upon delivery.
They express the two cases of \texttt{redundantEvents} as a condition on a pair $(e_r, e_i)$,
where $e_r$ is the candidate redundant event, and $e_i$ (if any) is the event that \emph{makes} it redundant.

The $\constructive(c_r)$ guard in the first case of \texttt{redundantEvents} is unnecessary, as subsumption alone makes $c_r$ irrelevant to the state, as the following lemma shows.

\begin{restatable}[Constructive Elimination under Subsumption]{lemma}{ConstructiveElimination}
\label{lem:drop-constructive}
Let $\subsumed(c_r, c_i)$. Then, whether or not $c_r$ is constructive, for every state $\sigma$ and all sequences of calls $\alpha$, $\gamma$, $\beta$,
\formula{
\delta^*(\sigma,\, \alpha \cdot c_r \cdot \gamma \cdot c_i \cdot \beta)
\;=\;
\delta^*(\sigma,\, \alpha \cdot \gamma \cdot c_i \cdot \beta).
}
\end{restatable}
\begin{proof}
By the definition of subsumption, executing $c_r \cdot \gamma \cdot c_i$
yields the same state as $\gamma \cdot c_i$ for any $\gamma$ and any state~$\sigma$; applying this from the state $\delta^*(\sigma, \alpha)$ and then executing $\beta$ gives the claim.
Thus, the effect is independent of whether $c_r$ is constructive.
\end{proof}

Applying \cref{lem:drop-constructive} to the first case gives the two redundancy rules:
\begin{small}
\begin{align}
& e_r \eb e_i \; \land \; \subsumed(c_r, c_i) \; \land \; \neg\orderedAfter(e_r, \_) \tag{R1}\label{rule:R1} \\
& \neg \constructive(c_r) \; \land \; \neg\orderedAfter(e_r, \_)\; \land \; \forall e_j \in E.\; e_j \eb e_r \implies \commutative(c_r,c_j) \tag{R2}\label{rule:R2}
\end{align}
\end{small}
An event $e_r$ is redundant iff it satisfies \eqref{rule:R1} or \eqref{rule:R2}.
Note that $\constructive(c_r)$ is dropped from \eqref{rule:R1} (by~\cref{lem:drop-constructive}) but retained in \eqref{rule:R2} ($\neg \constructive(c_r)$).
\eqref{rule:R1} derives redundancy from a \emph{subsequent} subsuming event, making constructiveness of $e_r$ irrelevant.
\eqref{rule:R2} requires non-constructiveness, as a constructive event commuting with all predecessors still affects the state.

\subsubsection{Redundancy Relations}
\label{sec:redundancy-relations}
From the redundancy rules \eqref{rule:R1} and \eqref{rule:R2}, we derive the two binary \emph{redundancy relations} for pure op-based CRDTs. These relations are the compaction functions of the baseline model.
\eqref{rule:R1} relates a pair $(e_r,e_i)$: $e_r$ is redundant because of $e_i$.
Unlike the original \Ru relation of \citet{pureop}, which only captures redundancy in existing log entries caused by a newly delivered event, \eqref{rule:R1} also captures the case where the newly delivered event is itself made redundant by an existing entry in the abstract execution.

\begin{definition}[Redundancy Relation \redundantBy]
\label{def:redundancy}
Let $e_r$ and $e_i$ be two events.
We write $\redundantBy(e_r,e_i)$,
meaning that $e_r$ is made redundant by $e_i$ iff $e_r \eb e_i$, $c_i$ subsumes $c_r$, and $e_r$ is never ordered after any conflicting event.
Formally,
\begin{small}
\begin{align*}
\redundantBy(e_r,e_i) \; \triangleq \; & \;e_r \eb e_i \; \land \; \subsumed(c_r, c_i) \; \land \; \neg\orderedAfter(e_r, \_).
\end{align*}
\end{small}
\end{definition}

In rule~\eqref{rule:R2} redundancy follows solely from $e_r$'s own properties relative to the \emph{entire} current abstract execution. This plays the role of the \R relation of \citet{pureop}, by determining whether a newly delivered event is redundant and must not be added in the abstract execution.
\begin{definition}[Redundancy Relation \selfRedundant]
\label{def:rRelation}
Let $e_r$ be an event.
We say that $e_r$ is \emph{self-redundant}, written $\selfRedundant(e_r, E)$, iff $c_r$ is non-constructive, $e_r$ is never ordered after any conflicting event, and $c_r$ commutes with the call of every event effective-before $e_r$ in $E$.
Formally,
\begin{small}
\begin{align*}
\selfRedundant(e_r,E) \; \triangleq \;
& \neg \constructive(c_r) \; \land \; \neg\orderedAfter(e_r, \_) \; \land \\
&\forall e_i \in E. \; e_i \eb e_r \implies \commutative(c_r,c_i).
\end{align*}
\end{small}
\end{definition}

\subsubsection{Event Delivery} \label{par:eventDelivery}
When a new event is delivered, we first prune from the abstract execution all events made redundant by the newly delivered event, according to \redundantBy.
We then determine whether the newly delivered event is redundant, either by \redundantBy or \selfRedundant.
Events already in the abstract execution need not be tested for self-redundancy, since an event that is not self-redundant when it is delivered never becomes self-redundant: every predecessor $e_i$ of the event $e_j$ whose call does not commute with it satisfies $\orderedAfter(e_i, e_j)$, so $e_j$ is never redundant and is never pruned (\cref{lem:selfred-arrival} in \cref{app:sec4-proofs}).
If the new event is not redundant, it is logged, extending the abstract execution. Otherwise, it is discarded.
The full algorithm that implements this execution model is given in \cref{sec:open-membership-algorithm}.

\subsection{Semantics Correctness}
\label{sec:correctness}

We now sketch the correctness of our abstract execution model, covering redundancy safety, sequential soundness, and strong convergence. Full proofs, all mechanized in Rocq, are in \cref{app:sec4-proofs}.

\begin{restatable}[Linear Extension Equivalence]{lemma}{LinearExtension}
\label{lemma:equivalentLinearExtensions}
Let $A = (E, \hb, \ao)$ be an abstract execution.
Then, for any two linear extensions $\tau_1$ and $\tau_2$ of $A$ and any state $\sigma$, executing their calls (in the respective induced orders) yields equivalent final states. Formally,
\formula{
\delta^{*}\!\bigl(\sigma,\; \function{call}(\tau_1)\bigr)
\;=\;
\delta^{*}\!\bigl(\sigma,\; \function{call}(\tau_2)\bigr).
}
\end{restatable}
\begin{proof}
Any two linear extensions differ by adjacent swaps of commutative events; therefore, each swap preserves the final state.
\end{proof}

This lemma shows that, for an abstract execution $A$, the final state is independent of the chosen linearization.
Thus, for properties that depend only on the final state, it suffices to consider an arbitrary linear extension.
Henceforth, we fix some $\tau$,
without loss of generality by \cref{lemma:equivalentLinearExtensions}.

We now establish redundancy safety via the \redundantBy and \selfRedundant relations.

\begin{restatable}[Single Event Redundancy Safety]{lemma}{SingleEventRedundancy}
\label{lem:safety-single-op}
Let $\sigma_0$ be the initial state and $A=(E,\hb,\ao)$ an acyclic abstract execution containing $e_r$.
Say $e_r$ is \emph{redundant} in $A$ if either (1) there exists $e_i \in E$ with $\redundantBy(e_r, e_i)$, or (2) $\selfRedundant(e_r, E)$.
If $e_r$ is redundant, its removal is \emph{safe}: for every linear extension $\tau$ of $A$ consistent with $\eb$, letting $\tau'$ be the subsequence obtained by deleting $e_r$,
\formula{
\delta^{*}\!\bigl(\sigma_0,\, \function{call}(\tau)\bigr)
\;=\;
\delta^{*}\!\bigl(\sigma_0,\, \function{call}(\tau')\bigr).
}
\end{restatable}
\begin{proof}
Case 1 (\texttt{redundantBy}): By subsumption, removing $e_r$ from any linearization preserves the state. Case 2 (\texttt{selfRedundant}): Non-constructive operations that commute with all predecessors can be moved to the initial state, where they have no effect.
\end{proof}

\begin{restatable}[Redundancy Preservation under Pruning]{lemma}{RedundancyPruning}
\label{lem:persistence-redundancy-pruning}
Let $A = (E, \hb, \ao)$ be an abstract execution and let $e_r \in E$ be a redundant
event in $A$.
Let $R \subseteq E \setminus \{e_r\}$ be a set of redundant events such that $e \hb e_r$ or $e \parallel e_r$ for every $e \in R$.
If $E' \subseteq E$ satisfies $E \setminus E' \subseteq R$, then $e_r$ is redundant in the pruned execution $A' = (E',\, \hb\mid_{E'},\, \ao\mid_{E'})$.
\end{restatable}
\begin{proof}
Case 1 (\redundantBy):
Redundancy depends on event-level properties and the $\eb$~relation. Events that witness redundancy in $A$ remain in $E'$.
Case 2 (\selfRedundant):
Redundancy depends on event-level properties and on a monotone condition with respect to pruning.
\end{proof}

\begin{restatable}[Redundancy Pruning Safety]{theorem}{RedundancyPruningSafe}
\label{thm:safety-redundancy-pruning}
Let $\sigma_0$ be the initial state, $A = (E, \hb, \ao)$ an acyclic abstract execution, and $\tau$ a linear extension of $A$ consistent with $\eb$.
Let $R \subseteq E$ be a finite set of events, each redundant in $A$.
Write $\tau \setminus R$ for the sequence obtained from $\tau$ by deleting all events in $R$ while preserving the relative order of the remaining events. Then, pruning $R$ preserves the materialized state:
\formula{
\delta^*\big(\sigma_0,\function{call}(\tau)\big)
\;=\;
\delta^*\big(\sigma_0,\function{call}(\tau \setminus R)\big).
}
\end{restatable}
\begin{proof}
By induction on $|R|$.
Base case is trivial. For the inductive step, pick a $\hb$-minimal event $e \in R$, apply \cref{lem:safety-single-op} to safely remove it, then apply \cref{lem:persistence-redundancy-pruning} to show remaining events in $R \setminus \{e\}$ stay redundant, and conclude by induction hypothesis.
\end{proof}

While the previous proof assumes an acyclic abstract execution, our execution model allows for cyclic execution.
In \cref{app:extensionToCycles}, we extend safety to this setting by showing that after a delivery step, the pruned execution yields the same state as some acyclic weakening of the unpruned execution (\cref{thm:model-safety}).

\begin{restatable}[Sequential Soundness]{theorem}{SequentialSoundness}
\label{thm:sequential-soundness}
For any purely sequential execution, the execution model yields the same final state as the data type's sequential specification.
\end{restatable}
\begin{proof}
In sequential executions, $\hb$ totally orders events and $\ao = \emptyset$, so $A$ is acyclic with a unique linearization $\tau$ matching program order. The unpruned execution at each delivery is acyclic, so by \cref{thm:safety-redundancy-pruning} pruning preserves the state at every step, hence across the whole execution.
\end{proof}

\begin{restatable}[Strong Convergence]{theorem}{StrongConvergence}
\label{thm:convergence}
Let $\sigma_0$ be the initial state and let $E$ be a finite set of events.
Let $A_1$ and $A_2$ be the abstract executions obtained by delivering every event in $E$ exactly once, respecting causal delivery, under two possibly different delivery orders.
Then:
\begin{enumerate}
  \item \textbf{Execution convergence.} $A_1$ and $A_2$ contain the same set of non-redundant events with the same ordering constraints.
    \item \textbf{State convergence.} For any linear extensions $\tau_1$ of $A_1$ and $\tau_2$ of $A_2$,
    \formula{
    \delta^*\!\bigl(\sigma_0,\, \function{call}(\tau_1)\bigr) \;=\; \delta^*\!\bigl(\sigma_0,\, \function{call}(\tau_2)\bigr).
    }
\end{enumerate}
\end{restatable}
\begin{proof}

\textbf{(1)}
Any two causality-respecting delivery orders of $E$ are related by a finite sequence of swaps of adjacent concurrent events. By \cref{lem:swap}, each swap preserves the resulting abstract execution, so both orders yield the same one.
\textbf{(2)} Follows from \cref{lemma:equivalentLinearExtensions}, since $A_1$ and $A_2$ admit the same linear extensions.
\end{proof}

\section{Algorithm for Systems with Open Membership}\label{sec:open-membership-algorithm}

This section describes the generic algorithmic structure underlying the synthesized pure op-based CRDTs in \emph{open-membership} settings, where replicas may join at any time.
We present a baseline algorithm that implements the execution model of our synthesis framework, discuss how it handles cycles in the log, and establish correctness.

\subsection{Algorithm}

\Cref{alg:pureopbased-framework} presents the baseline algorithm.
Each replica $i$ maintains a local state comprising (1) a log\footnote{
This log extends the \polog of \citet{pureop}, which is ordered by causality alone, by also recording the arbitration order. As $\eb$ may be cyclic, it is not a partial order, so we refer to it simply as the \emph{log}.} $(E_i, \eb)$, where $E_i$ is the set of events delivered at $i$ and $\eb$ captures their ordering constraints, and (2) the data type's initial state $\sigma_0$.
The log is a concrete representation of the replica's current abstract execution, kept compact by pruning redundant events as new events are delivered.

\begin{algorithm}[t]
\caption{Baseline algorithm for systems with open membership.}
\label{alg:pureopbased-framework}
\begin{algorithmic}[1]

\State \textbf{replica state:}
\State \quad $\mathit{log}_i: (E_i, \eb)$ \Comment{log of replica $i$}
\State \quad $\sigma_0 : \Sigma $ \Comment{initial state}

\On{\textsf{operation}$_i(c)$}{}
	\State broadcast$_i(c)$
\EndOn

\On{\textsf{deliver$_i(e)$}}{}
\State $E_i \,\gets\,\big\{\, e' \in E_i \mid \neg\,\redundantBy(e', e) \,\big\}$ \Comment{filter the events made redundant by $e$}\label{line:redBy}

\State $\mathit{log}_i \gets (E_i, \eb \mid_{E_i})$

\If{$\big(\,\neg\exists\, e' \in E_i \cdot \redundantBy(e, e')\,\big) \land \neg\,\selfRedundant(e,E_i)$} \label{line:check}
	\State $\mathit{log_i} \gets \mathit{log}_i \cup^+ \{ e \}$ \Comment{inserts the new event} \label{line:ensurePO}
\EndIf

\EndOn

\On{eval$_i(q)$}{}
  \State $\mathit{acyclic} \gets \function{ensureAcyclic}(\mathit{log_i})$ \Comment{resolve cycles in $\eb$ to obtain an acyclic log}
  \State $\tau \gets \mathtt{linearExtension}(\mathit{acyclic})$ \Comment{returns a linearization of the effective events}
\State $s \gets \delta^*(\sigma_0,\function{call}(\tau))$ \Comment{materializes the state by replaying the calls of $\tau$}
\State \Return $q(s)$ \Comment{evaluates the query operation on the materialized state}
\EndOn
\end{algorithmic}
\end{algorithm}

When a user invokes a call $c$ on replica $i$ ($\mathsf{operation}_i$), the \emph{prepare phase} begins on that replica.
Following the pure op-based model, the prepare phase does not affect the state and simply broadcasts $c$ to all replicas via reliable causal broadcast.
We hence assume \emph{causal delivery}: causally related events are delivered in causal order at all replicas, while concurrent events may be delivered in different orders.
The pure op-based model tags the call with its timestamp, generating an event.

When an event $e$ is delivered to a replica, $\mathsf{deliver}_i$ is triggered, initiating the \emph{effect phase} (explained informally in \cref{par:eventDelivery} and formally defined in lines~\ref{line:redBy}--\ref{line:ensurePO}).
Since $e$ is only inserted into the log at the end of this phase, the $\eb$ relation used in evaluating \function{redundantBy} and \function{selfRedundant} is computed over the hypothetical extension $\mathit{log}\cup^+\{e\}$, i.e., as if $e$ were already in the log.
The phase proceeds in two steps.
First, we prune the log of all events made redundant by $e$ (line~\ref{line:redBy}).
Second, the algorithm checks whether the newly delivered event is itself redundant (line~\ref{line:check}).
If it is not, it is inserted into the log in an order consistent with both $\hb$ and $\ao$, according to the extension rules for abstract executions $\cup^+$ (cf. \cref{def:abstract-execution-extension}).
If the newly delivered event is redundant, we do not add it, and the final log is the pruned log from the previous step.

Read-only operations invoke $\mathsf{eval}_i$, which materializes the state by calling $\function{ensureAcyclic}$ to remove any cycles from $\eb$, guaranteeing that a linear extension $\tau$ of the log exists. It then replays $\tau$ from $\sigma_0$.
The read-only query is evaluated on this materialized state.

\subsection{Cycles} \label{subsec:cycles}
As noted in \cref{sec:execution-model}, $\eb$ may contain cycles, involving at least three events.
These cycles reflect a tension between causal order and the arbitration policy.
As cycles are policy-dependent, some CRDTs never exhibit them because redundancy pruning preempts their formation.

When the log contains a cycle, $\mathsf{eval}$ linearizes an acyclic subrelation of it using Function~\ref{func:ensureAcyclic}.
Concretely, the function defines a procedure that turns a possibly cyclic relation $\prec^\circlearrowleft$ into an acyclic one.
Given a log $(E,\prec^\circlearrowleft)$, \function{ensureAcyclic} starts from the subrelation containing only the $\hb$-edges of $\prec^\circlearrowleft$ between non-commuting calls. $\hb$-edges between commuting calls are not retained.
This initial relation is acyclic, as $\hb$ is a partial order.
Then, the $\ao$-edges are processed in a fixed total order $<_{\mathit{edge}}$ (e.g., the lexicographic order on $(\mathit{id}(\mathrm{source}), \mathit{id}(\mathrm{target}))$ pairs).
At each iteration, the algorithm selects the next candidate edge as the $<_{\mathit{edge}}$-minimum of the pending set, denoted $\min\nolimits_{<_{\mathit{edge}}} \mathit{pending}$.
For each candidate edge $(e_i, e_j)$, the function checks whether the currently retained set already contains a directed path from $e_j$ back to $e_i$. In that case, adding $(e_i, e_j)$ would close a cycle and the edge is discarded; otherwise, the edge is added to the retained set.
The procedure terminates when every $\ao$-edge has been considered, and returns $(E,\mathit{edges})$, where $\mathit{edges}$ is acyclic by construction.

{
\floatname{algorithm}{Function}%
\setcounter{algorithm}{0}
\begin{algorithm}[t]
\caption{Cycle breaking function for a log.}
\label{func:ensureAcyclic}
\begin{algorithmic}[1]

\Function{ensureAcyclic}{$(E, \prec^\circlearrowleft)$} \Comment{makes $\prec^\circlearrowleft$ acyclic}
    \State $\mathit{edges} \gets \{\, (e_i, e_j) \in \prec^\circlearrowleft \mid e_i \hb e_j \,\land\, \neg\,\commutative(c_i, c_j) \,\}$ \Comment{keep non-commuting $\hb$-edges}
    \State $\mathit{pending} \gets \{\, (e_i, e_j) \in \prec^\circlearrowleft \mid e_i \ao e_j \,\}$
    \While{$\mathit{pending} \neq \emptyset$}
        \State $(e_i, e_j) \gets \min\nolimits_{<_{\mathit{edge}}} \mathit{pending}$ \Comment{pick the minimum pending edge}
        \State $\mathit{pending} \gets \mathit{pending} \setminus \{(e_i, e_j)\}$
        \If{$\neg\, \exists\, \function{path}(e_j, e_i, E, \mathit{edges})$} \Comment{retaining $(e_i, e_j)$ closes no cycle}
            \State $\mathit{edges} \gets \mathit{edges} \cup \{(e_i, e_j)\}$
        \EndIf
    \EndWhile
    \State \Return $(E, \mathit{edges})$ \Comment{$\mathit{edges}$ is acyclic}
\EndFunction
\end{algorithmic}
\end{algorithm}
}

\begin{restatable}[Acyclicity of the Log]{lemma}{AcyclicityPOLog}
\label{lem:acyclic-polog}
For any log $\mathit{log}_i$, $\function{ensureAcyclic}(\mathit{log}_i)$ returns an acyclic log.
\end{restatable}
\begin{proof}
\function{ensureAcyclic} starts from the $\hb$-edges between non-commuting calls, which form an acyclic relation since $\hb$ is a strict partial order, and adds each $\ao$-edge only if it does not close a cycle. The returned relation is thus acyclic upon termination. Full proof in \cref{app:ensurePO}.
\end{proof}

The procedure respects the arbitration policy on all pairs outside cycles (\cref{lem:arbitration-scope}) and retains enough $\ao$-edges to order all non-commuting concurrent operations (\cref{cor:non-commuting-ordering}). It is also deterministic, i.e., the same log always yields the same acyclic subrelation (\cref{lem:deterministic-cycle-breaking}). Replicas that have delivered different events may temporarily ignore different edges, but once they have delivered the same events they hold identical logs, and hence break cycles identically.

\subsection{Correctness}\label{sec:baselineAlgCorrectness}
We now establish the correctness of \cref{alg:pureopbased-framework}.
First, we show that the algorithm faithfully implements the execution model (\cref{thm:alg-model-equivalence}), allowing the safety guarantees established at the model level to carry over to the algorithm (full proof in \cref{app:proofsSec5}).
Then, we show that the synthesized CRDTs satisfy safe pruning, sequential soundness, and strong convergence (\cref{cor:synth-crdt-correct}).

\begin{restatable}[Algorithm--Model Equivalence]{theorem}{AlgorithmModelEquivalence}
\label{thm:alg-model-equivalence}
Let $e_1, \dots, e_n$ be a sequence of events delivered in causal order.
For each $k \in \{0, \dots, n\}$, let $A^k = (E^k, \hb^k, \ao^k)$ be the abstract execution after the $k$-th delivery step of the execution model, with $A^0 = (\emptyset, \emptyset, \emptyset)$.
Let $\mathit{log}_i^k$ be the log at replica $i$ after delivering $e_1, \dots, e_k$ using \cref{alg:pureopbased-framework}, and let $\mathit{log}_{\mathrm{model}}^k$ be the log of the abstract execution $A^k$.
Then, for every replica $i$ and every $k \in \{0, \dots, n\}$,
\formula{
  \mathit{log}_i^k \;=\; \mathit{log}_{\mathrm{model}}^k.
}
\end{restatable}

\begin{proof}
By induction on $k$. Base case is immediate.
In the inductive step, both the model and algorithm apply identical redundancy rules to $e_{k+1}$ and extend the log with the same complete relation (\cref{def:abstract-execution-extension}).
Hence $\mathit{log}_i^{k+1}=\mathit{log}_{\mathrm{model}}^{k+1}$.
\end{proof}

By \cref{thm:alg-model-equivalence}, all model-level correctness guarantees carry over to the algorithm. To state them for the synthesized CRDTs, we first define what it means for a pure op-based CRDT to be correct.

\begin{definition}[Correctness of a Pure Op-Based CRDT]
\label{def:crdt-correct}
Let $\mathcal{S}$ be a sequential data type and $\mathcal{C}$ a pure op-based CRDT for $\mathcal{S}$. We say $\mathcal{C}$ is \emph{correct with respect to $\mathcal{S}$} if it satisfies:
\begin{enumerate}
  \item \textbf{Safe pruning.}
  At each delivery step of every replica $i$, some acyclic subrelation of the unpruned execution's $\eb$, over the same events, has the materialized state of replica~$i$.

  \item \textbf{Sequential soundness.}
  Purely sequential executions (i.e., no concurrency) yield the same final state as the sequential specification.

  \item \textbf{Strong convergence.}
  For any two replicas $i, j$ that have delivered the same set of events, with linear extensions $\tau_i, \tau_j$ of $\mathit{log}_i, \mathit{log}_j$ and their states $\sigma_i, \sigma_j$,
\formula{
\delta^*(\sigma_i, \function{call}(\tau_i)) \;=\; \delta^*(\sigma_j, \function{call}(\tau_j)).
}
\end{enumerate}
\end{definition}

The materialized state of replica $i$ is that of $\mathit{log}_i$ replayed from its state $\sigma_i$, which is $\sigma_0$ in the base model. The unpruned execution of a delivery step delivering $e$ is $\mathit{log}_i \cup^+ \{e\}$, i.e., the log extended with $e$ before any pruning.
This general form accommodates the compact-state model (\cref{sec:flushable}).

\begin{corollary}[Correctness of the Synthesized CRDTs]
\label{cor:synth-crdt-correct}
Let $\mathcal{S}$ be a sequential data type and $\mathcal{C}$ be a synthesized pure op-based CRDT for $\mathcal{S}$. Then $\mathcal{C}$ is correct with respect to $\mathcal{S}$ in the sense of \cref{def:crdt-correct}.
\end{corollary}

\begin{proof}
By \cref{thm:alg-model-equivalence}, the algorithm produces the same log as the execution model, so all model-level guarantees transfer directly.
Safe pruning follows from \cref{thm:model-safety}, sequential soundness from \cref{thm:sequential-soundness}, and strong convergence from \cref{thm:convergence}.
\end{proof}

\section{Optimizations}\label{sec:optimisations}
This section presents two optimizations that reduce the size of the log maintained at each replica. The first, applicable to both open- and closed-membership systems, introduces a compact state that absorbs the effect of certain calls, allowing them to be removed from the log (\cref{sec:flushable}).
The second exploits causal stability, available in closed-membership systems, to further compact the log by absorbing causally stable events into the compact state (\cref{sec:closed-membership}).

\subsection{Compact-State Model} \label{sec:flushable}

The baseline model presented in \cref{sec:framework} retains all non-redundant events in the abstract execution. We now introduce a \emph{compact-state} model that incorporates the effect of certain calls directly into a compact state, thereby allowing their events to be removed from the abstract execution.

To this end, we introduce a new \emph{flushable} relation characterizing when a call can be safely absorbed into the compact state.
Intuitively, a call is flushable when absorbing it into the compact state cannot alter the outcome of any subsequently delivered call, which requires that the call is never ordered after any concurrent conflicting event (i.e., $\neg \orderedAfter$). Additionally, since calls must be absorbed into the compact state in an order consistent with~$\eb$, a call can only be flushed once all events effective-before it commute with it.

\begin{definition}[Flushable Relation]
\label{def:flushable}
Let $A = (E, \hb, \ao)$ be an abstract execution and $e_f$ an event.
We say that $e_f$ is \emph{flushable}, written $\flushable(e_f, E)$,
iff $e_f$ is never ordered after any conflicting event and $c_f$ commutes with every effective-before event in $E$.
Formally,
\formula{
\flushable(e_f,E) \triangleq \neg\orderedAfter(e_f, \_) \; \land \; \forall e_i \in E \; \mid \; e_i \eb e_f \implies \commutative(c_f,c_i)
}
\end{definition}

The \flushable relation extends self-redundancy to capture constructive calls as well.
Unlike self-redundant calls, which are simply discarded, flushable calls are applied to the compact state before being removed from the abstract execution.
This allows constructive calls to be eliminated from the abstract execution without information loss, as demonstrated in \cref{thm:model-equivalence}.

A flushed event may subsequently be affected by a later delivery, but this causes no problem.
If the later event remains in the log or becomes flushable, it is applied on top of the compact state, reflecting its interaction with the flushed call.
If that later event is made redundant, the subsuming event nullifies its effect on any state, including one where the flushed call has already been applied.

Depending on the delivery order, an event may be flushed on some replicas and discarded as redundant on others. Since both actions remove the event from the abstract execution, the abstract executions converge after delivering the same set of events.
The compact state may nonetheless differ, as only flushed events are applied to it.
When an event is both flushable and redundant, flushing it and discarding it yield the same materialized state, since flushability allows moving its call to the front of the sequence, where its effect is absorbed by the subsuming event as if removed via redundancy. This is a special case of \cref{lem:flushed-or-discarded} in \cref{app:proofSec6}.

\subsubsection{Algorithm} \label{sec:deliverWithFlush}

\Cref{alg:pureopbased-compact-state} shows the updated \textsf{deliver} for the compact-state model.
Each replica maintains a \emph{compact state}~$\sigma_i \in \Sigma$, initially equal to~$\sigma_0$, representing the cumulative effect of all events flushed from the log.
The materialized state of a replica, used during \textsf{eval}, is obtained by applying the remaining log entries to~$\sigma_i$ rather than to~$\sigma_0$. As in \cref{alg:pureopbased-framework}, if the log is cyclic, it is first made acyclic by \function{ensureAcyclic}.

When \textsf{deliver}$_i$ is triggered upon the arrival of an event $e$ to replica $i$, the effect phase first prunes the events made redundant by the newly delivered event (line~\ref{line:redByOpt}).
It then determines if the newly delivered event is itself redundant or flushable: if neither, the event is added to the log; if redundant, it is discarded; if flushable, it is applied to the compact state, even if it is also redundant.
Events already in the log are not tested for flushability, as an event that is not flushable when it is delivered never becomes flushable (\cref{lem:flush-arrival} in \cref{app:proofSec6}).

\begin{algorithm}[t]
\setcounter{algorithm}{1}
\caption{Optimized algorithm for the compact-state model.}
\label{alg:pureopbased-compact-state}
\begin{algorithmic}[1]

\State \textbf{replica local state:}
\State \quad $\mathit{log}_i : (E_i, \eb)$ \Comment{log of replica $i$}
\State \quad $\sigma_i : \Sigma $ \Comment{compact state of replica $i$}

\On{\textsf{deliver$_i(e)$}}{}
\State $E_i \gets\big\{\, e' \in E_i \mid \neg\,\redundantBy(e', e) \,\big\}$ \Comment{filter the events made redundant by $e$} \label{line:redByOpt}

\State $\mathit{log}_i \gets (E_i, \eb \mid_{E_i})$\label{line:flush5}

\If{$\big(\,\neg\exists\, e' \in E_i \cdot \redundantBy(e, e')\,\big) \land \neg\,\flushable(e,E_i)$}
	\State $\mathit{log}_i \gets \mathit{log}_i \cup^+ \{ e \}$ \Comment{inserts the new event}
\EndIf

\If{$\flushable(e,E_i)$}
	\State  $\sigma_i \gets \delta^*\big(\sigma_i, \function{call}(e)\big)$ \Comment{applies the newly delivered call into the compact state (if flushable)}
\EndIf
\EndOn

\end{algorithmic}
\end{algorithm}

\Cref{app:proofSec6} proves that the synthesized CRDTs running \cref{alg:pureopbased-compact-state} are correct (\cref{cor:synth-crdt-correct-opt}), with \cref{def:crdt-correct} read as follows: $\sigma_i$ is the compact state of replica~$i$, and the unpruned execution of a delivery step also includes the events already absorbed into $\sigma_i$.

\subsection{Systems with Closed Membership} \label{sec:closed-membership}

For closed-membership systems, we further extend the compact-state model by exploiting causal stability to proactively absorb events.
Recall from \cref{sec:background} that a call~$c$ is causally stable at replica~$i$ once replica~$i$ can no longer receive any calls concurrent with~$c$.
Once causally stable, $c$ no longer participates in arbitration, as no new concurrent events will arrive

A causally stable event can be absorbed into the compact state as soon as it commutes with every event effective-before it. This ensures, as for flushing, that calls are absorbed in an order consistent with~$\eb$.
Unlike flushing, the event need not satisfy $\neg\orderedAfter$, since no concurrent events can still arrive and hence no later event can be ordered before it.
A later event may still subsume an absorbed event; this is harmless, since later events are causally after it and are either applied on top of the compact state or removed via \redundantBy, which is safe from any state.

\begin{definition}[Stabilization of Causally Stable Events] \label{def:causalStability}
Let $A = (E, \hb, \ao)$ be an abstract execution. A causally stable event $e_s \in E$ with call $c_s$ can be absorbed iff all events effective-before it commute with it. Formally,
\formula{
\function{stabilize}(e_s, E) \; \triangleq \; \forall e_i \in E.\ e_i \eb e_s \implies \commutative(c_s, c_i).
}
\end{definition}

We assume a \textsf{stable} handler, triggered by the RCB layer when a timestamp becomes stable, which executes \function{stabilize} for every event that has become stable.
A stabilized event is removed from the log and absorbed into the compact state.
Absorbing an event may enable further absorptions: an event blocked only by a non-commuting event effective-before it can be absorbed once that event has been absorbed, by stabilization if it is stable, or by flushing if it is never ordered after any event.
The handler thus repeats \function{stabilize} and \function{flushable} until no further event can be absorbed.

As a further optimization, which we do not apply, stable events that cannot be stabilized could still have their causal information removed, as in the original pure op-based model~\cite{pureop}. Removing it would be safe as a stable event happens before every event delivered after it, so its causal information is no longer needed to order new events.

Stabilization preserves the materialized state (\cref{thm:stabilization-equivalence}, \cref{app:proofSec6}).
Furthermore, the synthesized CRDTs running \cref{alg:pureopbased-compact-state} extended with the \textsf{stable} handler are correct (\cref{cor:synth-crdt-correct-stab}, \cref{app:proofSec6}), with \cref{def:crdt-correct} read as follows: $\sigma_i$ is the compact state of replica~$i$, and the unpruned execution of a delivery step also includes the events absorbed into $\sigma_i$, whether flushed or stabilized.

\section{\approach' Evaluation}
\label{sec:evaluation}

We implemented our framework in \tool, a Scala-based tool that synthesizes pure op-based CRDTs from sequential data type specifications written in VeriFx~\cite{verifx}.
\tool builds directly on the analytic capabilities present in VeriFx.
Currently, we support two backends:  annotated TypeScript implementations for the Flec pure op-based framework~\cite{flec}, and static Scala implementations.
The evaluation focuses on the Flec backend and addresses the following research questions:

\textbf{RQ1:} Can \tool synthesize usable CRDTs from sequential specifications derived from the literature and new application-specific designs, and how does it compare to the state-of-the-art?

\textbf{RQ2:} What is the cost of the synthesis analysis compared to other approaches?

\textbf{RQ3:} How effective is the compaction achieved by the synthesized CRDTs compared to non-compacted pure op-based CRDTs?

\subsection{RQ1: Synthesizing CRDT Implementations}
\begin{wrapfigure}{r}{0.45\textwidth}
\texttt{\scriptsize{Input VeriFx Program:}}
\begin{lstlisting}[xleftmargin=1em]
class SeqSet[V](elems: Set[V]) {
  def init() = new SeqSet(new Set[V]())
  def add(e: V) = new SeqSet(this.elems.add(e))
  def rmv(e: V) = new SeqSet(this.elems.remove(e))
  def clear() = new SeqSet(new Set[V]())
}
\end{lstlisting}
\texttt{\scriptsize{Output Flec Program:}}
\begin{lstlisting}[xleftmargin=1em]
class RCWSeqSet extends PureAnnotationCRDT<SeqSet> {
  constructor(elems) { this.elems = elems; }
  init() { return new SeqSet(new Set()); }

  @idempotent
  @subsumes("rmv", arg-equals('e', 'e'))
  add(e) { 
    return new SeqSet(this.elems.add(e)); 
  }
  @idempotent
  @subsumes("add", arg-equals('e', 'e'))
  @ordAfter("add", arg-equals('e', 'e'))
  rmv(e) { 
    return new SeqSet(this.elems.delete(e));}

  @idempotent
  @subsumes("add")
  @subsumes("rmv")
  @ordAfter("add")
  clear() { return new SeqSet(new Set()); }
}
\end{lstlisting}
\captionof{lstlisting}{Input VeriFx code and generated Flec code for a remove-clear-wins set.}
\label{lst:rwset}
\end{wrapfigure}
\noindent We applied \tool to the data types summarized in \cref{tbl:synthesis-time}, including classical data types from \citet{crdts} (counters, sets, registers, flags, maps, and graphs), and application-specific ones (a Splitwise application, a shopping basket, and a task manager).
The portfolio covers both commutative and non-commutative designs, as well as realistic use cases.
Splitwise exercises all semantic properties in the paper, whereas the task manager serves as a scalability stress test:
it has substantially more conflicting operation pairs than the others, which correspondingly slows its analysis.
Nevertheless, \tool synthesizes it in under 3 seconds, showing that the analysis remains practical for conflict-heavy specifications, though such a data type may not be an ideal candidate for replication in practice.

For inherently commutative data types (e.g., counter, grow-only set, and two-phase set\footnote{Grow-only and two-phase sets are sequential set variants with operation restrictions that make them naturally commute.}),
the analysis determines that all operations commute and produces a single implementation.
For data types with conflicting operations, multiple valid arbitration policies may exist, corresponding to different concurrency semantics.
For example, the set specification  yields four valid policies:
\op{add} wins over both (AWSet), \op{rmv} and \op{clear} win over \op{add} (RCWSet), \op{add} wins over \op{rmv} but \op{clear} wins over \op{add} (ACWSet), and \op{rmv} wins over \op{add} but \op{add} wins over \op{clear} (RAWSet), of which ACWSet and RAWSet are not recommended.
Interestingly, the original compact remove-wins set~\cite{pureop} uses a not-recommended policy.
The synthesized compact version adheres to the original concurrency semantics (\cref{fig:rwset-problem-orig}); \cref{app:ref-redundancy} discusses an alternative policy that provides the same semantics of \cref{fig:rwset-problem-compact}.

Listing~\ref{lst:rwset} shows the generated code for a remove-clear-wins set: a pure op-based CRDT implementation as annotated TypeScript code deployable in Flec.
Update operations carry annotations inferred by the analysis: \texttt{@idempotent} denotes idempotent behavior, \texttt{@subsumes} encodes subsumption relations, and \texttt{@ordAfter} specifies arbitration between conflicting operations.
An additional annotation, \texttt{@lww}, is used for self-conflicting operations (not present in the listing) to indicate that an external oracle (e.g., timestamps) is required to impose an order.
Flec's runtime interprets these annotations to enforce the convergence semantics derived by \tool and to compact the log.

\approach enumerates all combinations of policies in which self-conflicting operations are resolved via a last-writer-wins policy and inter-type conflicts are arbitrated by one type before the other.
Policies with a cyclic arbitration order are filtered out (cf. step~3 in \cref{fig:tool-overview}).
Since at least one valid arbitration order always exists (\cref{lem:acyclic-arbitration-exists}), \approach can synthesize a CRDT for any data type expressible in VeriFx, producing all valid variants induced by these policies. Extending \tool with additional conflict-resolution policies, such as first-writer-wins and total-order resolution for inter-type conflicts, would further broaden the synthesizable design space.

\subsubsection{Comparison to state-of-the-art}

We now compare \tool to Katara~\cite{katara}, the closest related work on CRDT synthesis.
Katara generates functional state-based CRDT designs from a sequential specification together with an operation-ordering policy that the programmer must supply.
This policy encodes the conflict-resolution strategy, which demands domain knowledge: the programmer must already understand which operations conflict and how to resolve them before Katara can synthesize a design.
In contrast, \tool requires no programmer-provided arbitration and autonomously explores a broader solution space, uncovering designs that Katara cannot reach without additional user intervention.
While the extra designs may not always be recommended (e.g., two extra solutions for sets), their discovery illustrates that \tool expands what is findable, reducing the domain knowledge required from the programmer.
A detailed comparison with examples of the required input for both approaches can be found in \cref{sec:app-Katara-comparison}.

\begin{table}[t]
\caption{\tool{} analysis results by category (commutative, non-commutative,
application-specific). Ops: update operations; LoC: specification size;
\#: valid synthesized solutions; Solutions: synthesized CRDTs names;
NR: not recommended solutions;
Analysis/Comp.: analysis and per-solution compilation times, in seconds.}
\label{tbl:synthesis-time}
\centering
\footnotesize
\renewcommand{\arraystretch}{0.85}
\setlength{\tabcolsep}{4pt}
\begin{tabular}{@{}c l r r r l r c c@{}}
\toprule
& \textbf{Data Type} & \textbf{Ops} & \textbf{LoC} & \textbf{\#} & \textbf{Solutions}
  & \textbf{NR} & \textbf{Analysis} & \textbf{Comp.} \\ \midrule
\multirow{3}{*}{\rotatebox[origin=c]{90}{\scriptsize\emph{Comm.}}}
  & Counter        & 2 & 5  & 1 & Naturally commutative & 0 & 0.2s & <0.1s \\
  & Grow-Only Set  & 1 & 5  & 1 & Naturally commutative & 0 & 0.2s & <0.1s \\
  & Two-Phase Set  & 2 & 6  & 1 & Naturally commutative & 0 & 0.2s & <0.1s \\
\cmidrule(ll){2-9}
\multirow{5}{*}{\rotatebox[origin=c]{90}{\scriptsize\emph{Non-Comm.}}}
  & Register       & 1 & 4  & 1 & LWW & 0 & 0.2s & <0.1s \\
  & Flag           & 2 & 5  & 2 & EWFlag, DWFlag & 0 & 0.2s & <0.1s \\
  & Set            & 3 & 8  & 4 & AWSet, RCWSet, ACWSet, RAWSet & 2 & 0.2s & <0.1s \\
  & Map            & 2 & 5  & 2 & AWMap, RWMap & 0 & 0.3s & <0.1s \\
  & Graph          & 4 & 20 & 8 & aVaE-Wins, aVrE-Wins, rVaE-Wins, \dots & 0 & 0.6s & <0.1s \\
\cmidrule(ll){2-9}
\multirow{3}{*}{\rotatebox[origin=c]{90}{\scriptsize\emph{App-Spec.}}}
  & Shopping Basket & 4  & 10 & 6    & New designs (unnamed) & 2 & 0.3s  & <0.1s \\
  & Splitwise       & 4  & 35 & 12   & New designs (unnamed) & 0 & 0.5s  & <0.1s \\
  & Task Manager    & 11 & 92 & 1024 & New designs (unnamed) & 768 & 2.2s & <0.1s \\
\bottomrule
\end{tabular}
\end{table}

\subsection{RQ2: Analysis Cost}

We evaluate the synthesis cost by measuring the analysis time per data type in our portfolio, as well as the compilation time to generate TypeScript code deployable in Flec.
The experiments were conducted on a MacBook Pro with an Apple M4 processor and 16\,GiB RAM running macOS~15.7.2 with OpenJDK~23.0.1.
Each measurement is the average of 5 runs, rounded to one decimal place.

The results in \cref{tbl:synthesis-time} show that the synthesis analysis completes in under 1 second for all evaluated data types, except for the task manager stress test, which takes 2.2 seconds.
The analysis cost is therefore generally negligible and suitable for interactive use in a compilation pipeline.
Compilation times, measured as the average time required to compile a single solution to TypeScript, are extremely fast as they do not need to perform additional analysis.
On our machine all compilation times were under 100ms.

\subsubsection{Comparison to state-of-the-art}

\begin{figure}[t]
\centering
\begin{minipage}[t]{0.55\linewidth}
    \includegraphics[width=\linewidth]{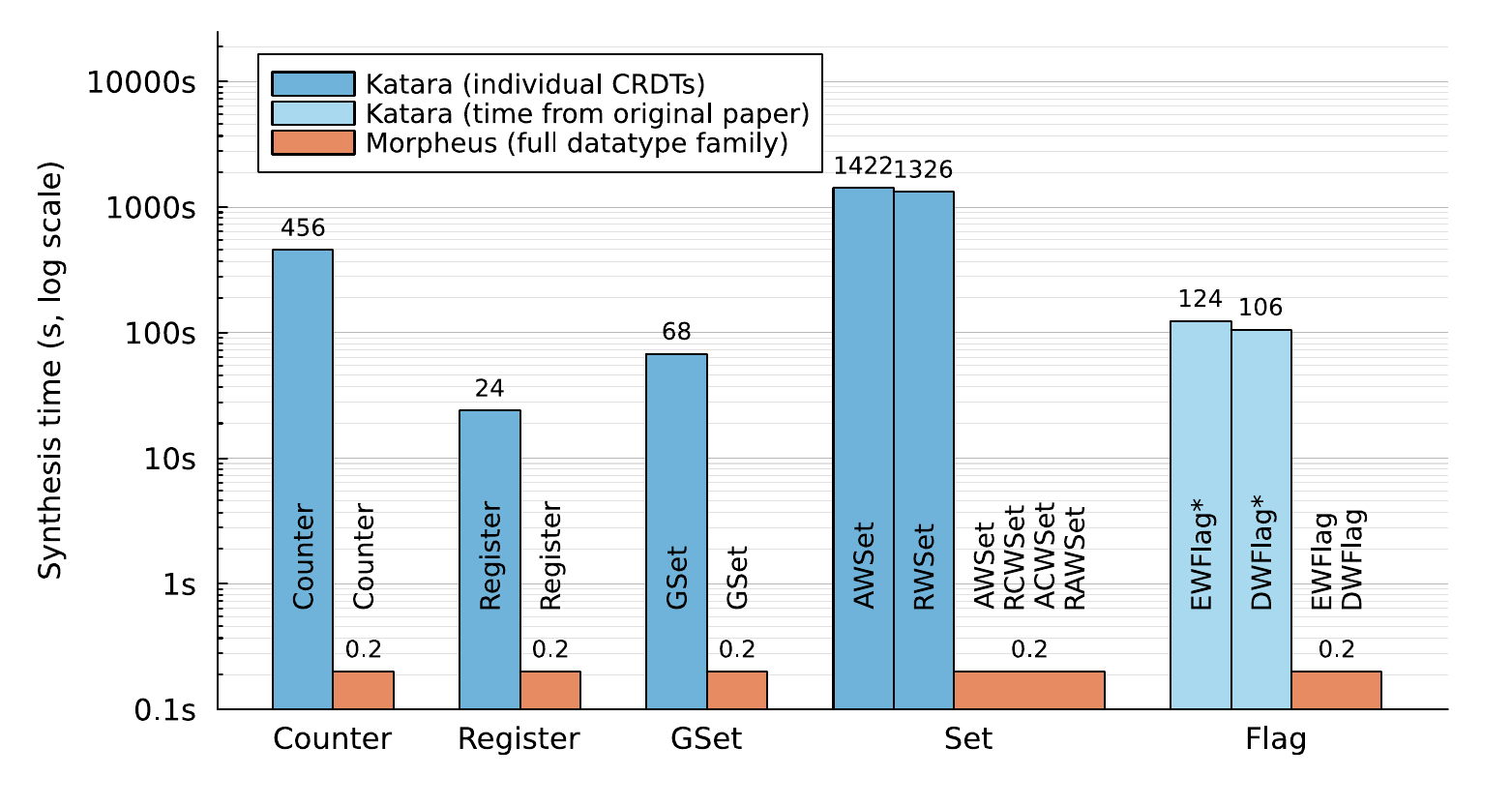}%
    \captionof{figure}{Synthesis time comparison with Katara.}
   \label{fig:analysis-time-comparison}
\end{minipage}
\hfill
\begin{minipage}[t]{0.44\linewidth}
       \includegraphics[width=\linewidth]{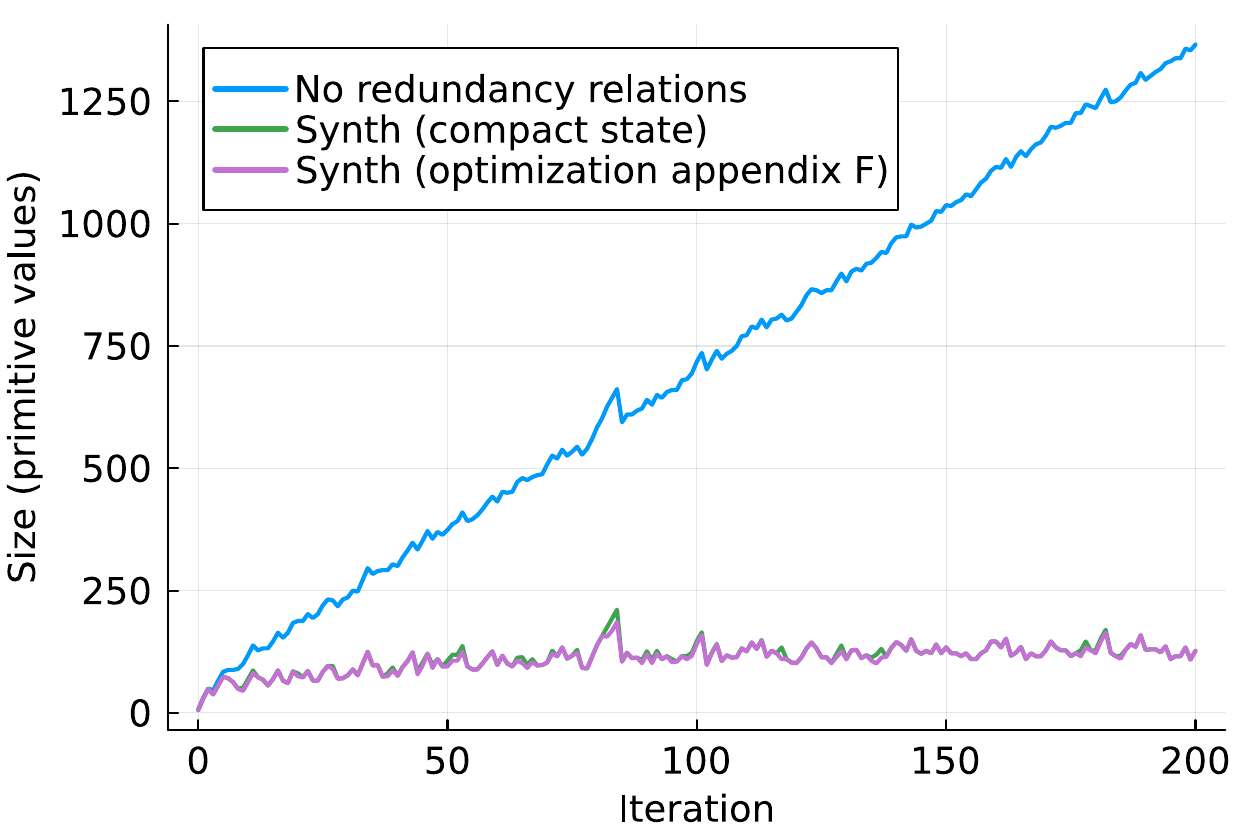}%
       \caption{Splitwise metadata usage.}
       \label{fig:splitwise-comparison}
\end{minipage}
\end{figure}

\Cref{fig:analysis-time-comparison} compares the analysis time of Katara~\cite{katara} and \tool.
Since Katara synthesizes individual CRDT solutions, we report its analysis time per solution;
\tool, by contrast, synthesizes all solutions in a single run, so each \tool bar therefore lists all solutions discovered in that run.
We used the same system configuration as before and ran Katara directly on the machine without a VM for a fair comparison, with the dependency versions recommended in Katara's artifact guide: CVC5 1.0.0, Clang/LLVM 11.1.0, and Python 3.8.

\tool outperforms Katara across all categories, with analysis times two to several orders of magnitude lower.
We were unable to run Katara for the two flag variants: the analysis either failed to terminate or exhausted the maximum number of open files, even after increasing the limit.
So, we report the original Katara paper's numbers instead (ran on a higher-specification machine: AMD Ryzen 9 3900X, 12 cores, 24 threads, 48 GiB RAM).
Even against those reported numbers, \tool is approximately 500$\times$ faster.

\begin{figure}[t]
    \begin{subfigure}[t]{0.44\linewidth}
        \includegraphics[width=\linewidth]{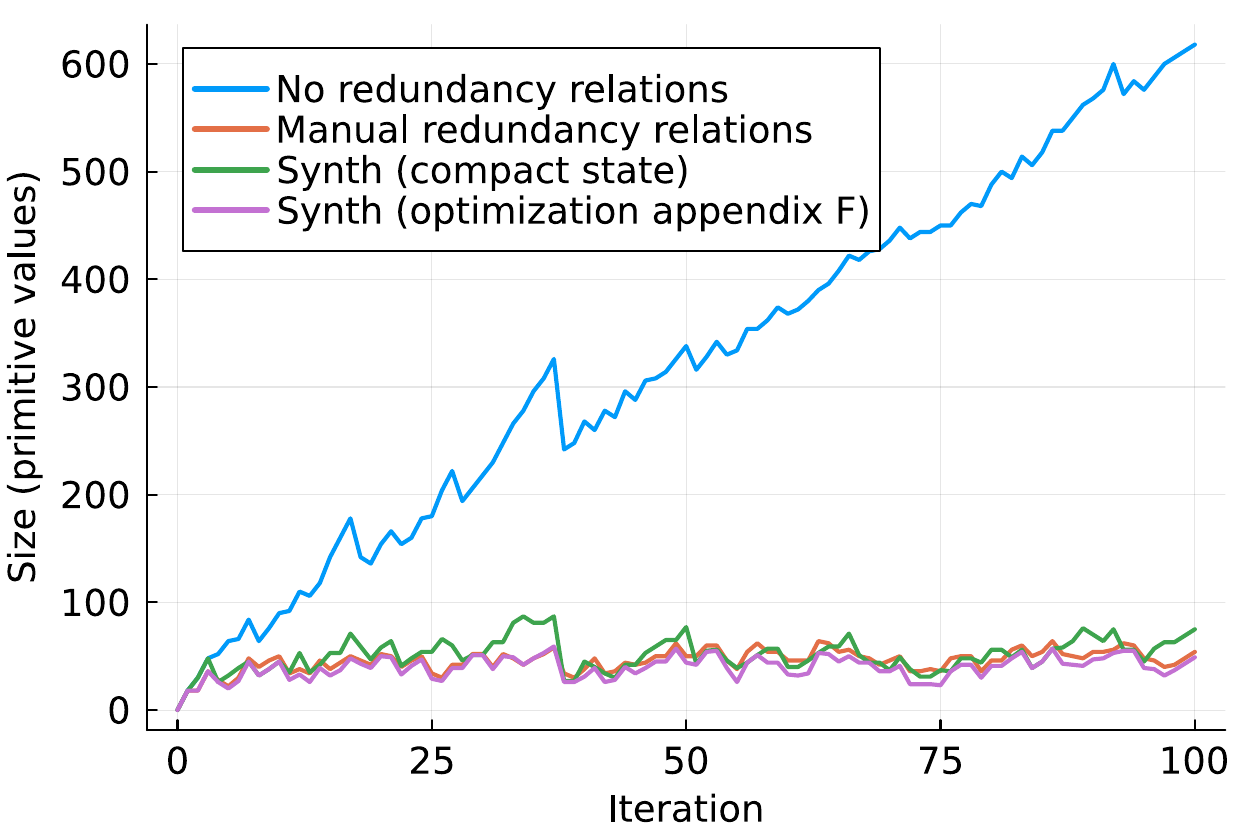}\vspace{-5pt}
        \caption{AWSet metadata usage.}
        \label{fig:awset-metadata}
    \end{subfigure}
    \hfill
    \begin{subfigure}[t]{0.44\linewidth}
        \includegraphics[width=\linewidth]{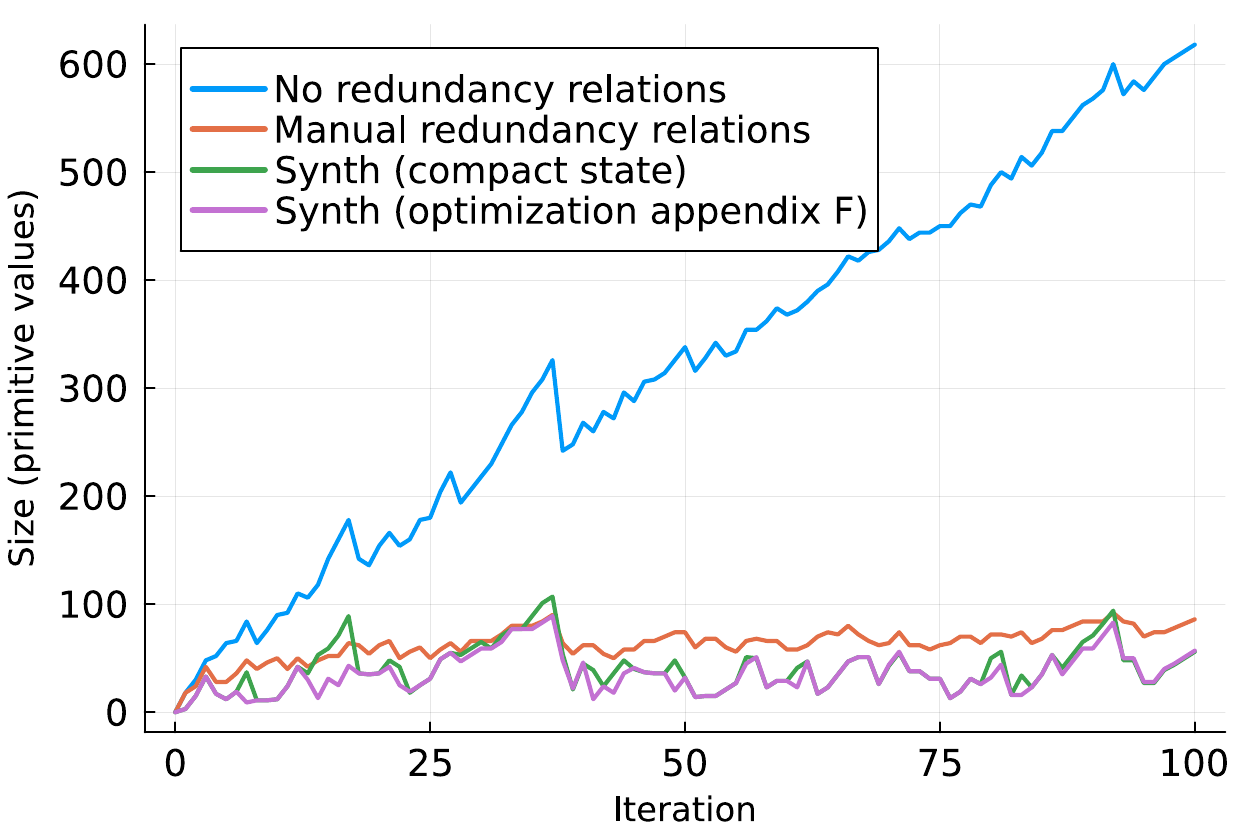}%
        \caption{RWSet metadata usage.}
        \label{fig:rwset-metadata}
    \end{subfigure}
    \caption{Metadata usage comparison across implementations.}
    \label{fig:metadata-comparison}
\end{figure}

\subsection{RQ3: Compaction Effectiveness}

To evaluate compaction effectiveness, we measure metadata usage for the AWSet, RWSet, and Splitwise CRDTs, which exhibit complementary compaction behaviors: AWSet and RWSet reflect add/remove conflict semantics, while Splitwise represents a more complex application-specific workload.
For the AWSet and RWSet, we compare four implementations: the pure op-based implementation without redundancy relations, the implementation with the manually defined redundancy relations from \citet{pureop}, the synthesized compact-state design (\cref{alg:pureopbased-compact-state}), and an additional synthesized variant with further refined redundancy relations (as defined in \cref{app:optimisations-redundancy-relation}).
For Splitwise, which has no manual baseline, we compare the pure op-based implementation without compaction against the two synthesized designs.
All compact implementations exploit causal stability to reduce metadata overhead.

All evaluations use a deterministic concurrent workload over 5 nodes.
For the AWSet and RWSet, we run 100 iterations with each node executing an operation with probability 0.6 per iteration. The workload consists of 70\% add and 30\% remove operations, with items drawn from a Zipf(1.0) distribution over 25 distinct values to model skewed access patterns and contention on hot elements.
Splitwise has operations that target adding/removal of friends and transactions between them. We performed a similar experiment, where we run 200 iterations with operation probability 0.7, following the following distribution: 10\% \op{addFriend}, 5\% \op{rmvFriend}, 75\% \op{insTxn}, and 10\% \op{settle}; friend identifiers are drawn from a Zipf(1.0) distribution over 100 friends, and transaction amounts are capped at 100. This models a transaction-heavy application with skewed access patterns and contention on hot friends.
We evaluate all implementations on identical operation traces, measuring metadata as the number of primitive values representing the CRDT's internal state at a single node.

\Cref{fig:splitwise-comparison} shows metadata usage for Splitwise, and \cref{fig:metadata-comparison} for the AWSet and RWSet.
Across all data types, the synthesized compact implementations use substantially less metadata than the pure op-based baseline without redundancy relations.
For types with existing manually tuned designs, we see that the results are similar or better.
For example, the RWSet synthesized design performs better as it can flush stable operation.
In the manual RWSet design, a remove (say \op{rmv}$_1$) must be retained in the log as long as there exists a non-stabilized add and no causally later remove (i.e., \op{rmv}$_2$) follows \op{rmv}$_1$ in the log; adds are only made redundant by subsequent operations.
In the synthesized designs, both adds and removes can be moved to the compact state, explaining the performance gap.
This gap persists when removes cannot be stabilized due to concurrent non-stabilized adds, and narrows in workloads with more removes or fewer add/remove conflicts.
For Splitwise, the synthesized compact-state and refined-redundancy variants perform similarly, and neither suffers from unbounded metadata growth.
This confirms that the synthesis approach extends beyond simple set abstractions, producing effective compaction for application-specific CRDTs with multiple interacting operation types.

\section{Related Work} \label{sec:rel-work}

This section first discusses works that synthesize replicated data types from sequential specifications, sharing our goal of shifting the burden of correctness from the programmer to the synthesis tool.
We then discuss related synthesis approaches.
We omit works that focus solely on static analysis to identify conflicting operations~\cite{por,indigo,cise,redblue,q9,ipa,lore}, as this is not the focus of this paper.

\paragraph{State-based approaches.}
Katara~\cite{katara} targets state-based designs, transforming annotated C/C++ sequential implementations into verified CRDTs.
To reduce the search space and improve synthesis performance, Katara introduces specialized types for annotating sequential data, at the cost of full automation and requiring manual effort.
Unlike Katara, \approach's synthesis is fully automatic, only synthesizes designs that preserve sequential semantics, explicitly derives compaction functions to prune the state, and requires no conflict-resolution logic from the programmer, who need only select among the synthesized variants.
Mergeable Data Types (MRDTs)~\cite{kaki2019,certifiedmrdts} are a family of state-based RDTs closely related to CRDTs.
Prior work introduces a synthesis framework for deriving MRDT merge functions, together with \textit{Quark}, a tool that automates this derivation.
However, since \textit{Quark} is not available in a functional published form, we were unable to compare it with \tool in terms of synthesis time for specific data types.
Moreover, the MRDT framework does not guarantee convergence of the resulting data type~\cite{kaki2022}.

\paragraph{Operation-based approaches.}
Hamsaz~\cite{hamsaz} and HAMPA~\cite{hampaa} automatically synthesize replicated objects by coordinating unsafe operations. ECROs~\cite{ecros} derive RDTs from sequential data types based on a distributed specification, where application semantics are expressed through invariants over the replicated state. All three approaches synthesize mixed-consistent RDTs, enabling coordination-free execution when safe while introducing synchronization when required. However, the role of coordination differs across them. ECROs coordinate only those operations whose concurrent execution could violate invariants, using synchronization solely to preserve safety. In contrast, Hamsaz and HAMPA also coordinate non-commutative operations to guarantee convergence, as well as when invariant preservation demands it.
Compared with the three approaches, \approach does not support enforcing application-level invariants.
Nevertheless, even when invariants are ignored, Hamsaz and HAMPA still rely on coordination to ensure convergence, while \approach achieves convergence without coordination.
ECROs are also coordination-free when considering convergence alone, but ECROs remove operations from the log only once they become causally stable, whereas \approach uses compaction functions.

\paragraph{Related synthesis approaches.}

Beyond approaches that fully synthesize CRDTs, ReDunT~\cite{redunt} synthesizes compaction functions for pure op-based CRDTs from a programmer-defined concurrency semantics, and produces a specification of the compact CRDT rather than an implementation.
\approach, in contrast, starts from a sequential data type specification, enumerates all valid arbitration orders---which encode the concurrency semantics---and instantiates the compaction functions, yielding the full set of CRDT variants induced by different conflict-resolution policies.
The programmer then simply selects the variant that best matches their needs rather than defining the policy by hand.
The two approaches also embody an explicit trade-off between optimality and automation.
ReDunT synthesizes more aggressive redundancy relations, but only because the programmer supplies the conflict-resolution policy upfront.
\approach is fully automatic, enumerating arbitration orders and deriving compaction functions from the sequential specification, but with less aggressive redundancy relations.
The refinements in \cref{app:optimisations-redundancy-relation} narrow this gap, bringing \approach's redundancy relations close to ReDunT's, albeit with slightly altered concurrency semantics for some policies.
Hambazi~\cite{Hambazi} synthesizes protocols by solving domain-specific constraints to identify (action) conflicts and compiling them into a specialized, credit-based distributed protocol that leverages well-organized replicated data types.
While \tool currently focuses only on RDT synthesis, integrating techniques from Hambazi could broaden its scope.

\paragraph{Mechanized verification of CRDTs.}
Existing CRDTs have also been mechanically verified: an Isabelle/HOL framework~\cite{10.1145/3133933}  establishes strong eventual consistency for op-based CRDTs, a separation logic framework in Iris/Coq~\cite{10.1145/3563351} verifies executable op-based implementations, and automated parameterized verification~\cite{DBLP:conf/cav/NagarJ19} checks convergence under weak consistency. These efforts verify handwritten designs post hoc, whereas our mechanization certifies the synthesis framework itself for every valid arbitration order, so every CRDT it admits is correct by construction.

\section{Conclusion} \label{sec:conclusion}

This paper introduces a synthesis framework for deriving pure op-based CRDTs from sequential specifications.
Given a sequential data type and any valid arbitration order over its conflicting operations, the framework derives compaction functions for log pruning.
We formally verify that the generated CRDTs converge, preserve sequential semantics, and guarantee safe log compaction.
We present two algorithms: a baseline that directly implements the execution model, and an optimized variant adopting a compact-state model for more aggressive log compaction, with further optimizations for closed-membership systems via causal stability.

We implemented the framework in \approach, a tool that enumerates the valid arbitration orders to synthesize multiple valid CRDT variants from a single sequential specification. Compared to the state of the art, \tool autonomously explores all valid conflict-resolution policies within seconds, making correct and efficient CRDT design accessible to non-experts.

\begin{acks}
This work is supported by PRT/BD/154519/2022, awarded by the EUTOPIA European University Alliance; by the FWO project EVEREST (grant number G093424N); and by UID/04516/NOVA LINCS, with the financial support of FCT.IP.
\end{acks}

\bibliographystyle{ACM-Reference-Format}
\bibliography{sample-base}

\newpage
\appendix
\crefalias{section}{appendix}
\crefalias{subsection}{appendix}
\crefalias{subsubsection}{appendix}

\setcounter{figure}{0}

\section{Arbitration Policies}\label{app:policies}

\tool discards the candidate policies that are not valid (\cref{def:arbPolicy}; step~3 in \cref{fig:tool-overview}). The following lemma shows that at least one valid policy always remains.

\begin{restatable}[Existence of a Valid Arbitration Policy]{lemma}{AcyclicArbitrationExists}
\label{lem:acyclic-arbitration-exists}
For every sequential data type $\mathcal{S}$, there exists a valid arbitration policy $(\function{orderedAfterCall}, \Omega)$, i.e., one where the relation induced by $\function{orderedAfterCall}$ on the operation types of $\mathcal{S}$ is acyclic.
\end{restatable}

\begin{proof}

Fix any strict total order $<$ on the operation types of $\mathcal{S}$ (e.g., the lexicographic order on operation names) and any $\Omega$ as in \cref{def:arbPolicy}. Define
\formula{
\function{orderedAfterCall}(c_1, c_2) \triangleq \neg\,\function{commutative}(c_1, c_2) \;\land\; c_2.\mathit{op} < c_1.\mathit{op}.
}
Since $<$ is strict and total, for all calls $c_1, c_2$ with $\neg\,\function{commutative}(c_1,c_2)$ and $c_1.\mathit{op} \neq c_2.\mathit{op}$, exactly one of $\function{orderedAfterCall}(c_1,c_2)$ and $\function{orderedAfterCall}(c_2,c_1)$ holds, so $(\function{orderedAfterCall}, \Omega)$ is an arbitration policy. Every edge of the relation induced by $\function{orderedAfterCall}$ on operation types goes from a $<$-larger to a $<$-smaller type, so every path strictly decreases in $<$ and the relation is acyclic. Hence, the policy is valid.
\end{proof}

Validity constrains only $\function{orderedAfterCall}$. No condition is needed on $\Omega$, since it is a total order on events and hence acyclic by assumption.

\section{Proofs for Section \ref{sec:framework}}
\label{app:sec4-proofs}

This section presents the complete proofs of all results stated in \cref{sec:framework}, expanding on the proof sketches given in the main body. The results build on one another to establish the main safety and soundness guarantees. \Cref{fig:proofs-diagram-sec4} summarizes this dependency structure.
All results in the appendices, except those of \cref{app:optimisations-redundancy-relation}, are also mechanized in Rocq~9.2. We treat causal delivery and causal stability as hypotheses on the delivered events rather than implement them through timestamps.
An axiom audit run on every build shows that each headline theorem depends only on classical logic and choice, with no admitted proofs.

\begin{lemma}[Reordering Unordered Commuting Events]
\label{lem:commuting-reordering}
Let $E$ be a finite set of events and let ${\prec} \subseteq E \times E$ be a relation such that any two distinct events unordered by $\prec$ (i.e., $e \not\prec e'$ and $e' \not\prec e$) have commuting calls.
Then, for any two sequences $\tau_1$ and $\tau_2$ of the events of $E$ that both respect $\prec$, and every state $\sigma \in \Sigma$,
\formula{
\delta^{*}\!\bigl(\sigma,\; \function{call}(\tau_1)\bigr)
\;=\;
\delta^{*}\!\bigl(\sigma,\; \function{call}(\tau_2)\bigr).
}
\end{lemma}

\begin{proof}
We proceed by induction on the length of $\tau_1$.
If $\tau_1$ is empty, so is $\tau_2$, and the claim is trivial.
Otherwise, write $\tau_1 = e_1 \cdot \tau_1'$ with $e_1 = (\_, c_1)$.
Since $e_1$ occurs in $\tau_2$, write $\tau_2 = \pi \cdot e_1 \cdot \pi'$.
For every $a \in \pi$ we have $e_1 \not\prec a$, because $\tau_2$ respects $\prec$ and $a$ precedes $e_1$ in $\tau_2$, and $a \not\prec e_1$, because $\tau_1$ respects $\prec$ and $e_1$ precedes $a$ in $\tau_1$.
Hence $e_1$ and each $a \in \pi$ are unordered by $\prec$, so their calls commute, and moving $e_1$ to the front of $\tau_2$ by $|\pi|$ swaps of adjacent commuting calls preserves the final state:
\formula{
\delta^{*}\!\bigl(\sigma,\; \function{call}(\tau_2)\bigr)
\;=\;
\delta^{*}\!\bigl(\sigma,\; \function{call}(e_1 \cdot \pi \cdot \pi')\bigr).
}
Likewise, $\delta^{*}(\sigma, \function{call}(\tau_1)) = \delta^{*}(\sigma, \function{call}(e_1 \cdot \tau_1'))$.
Now $\tau_1'$ and $\pi \cdot \pi'$ are sequences of the same set $E \setminus \{e_1\}$, and both respect the restriction of $\prec$ to $E \setminus \{e_1\}$, since removing an event from a sequence cannot introduce a violation; this restriction satisfies the premise, since events unordered by it are unordered by $\prec$.
The induction hypothesis, applied from the state $\delta(\sigma, c_1)$, yields the equality.
\end{proof}

\begin{figure}[t]
\centering
\includegraphics[width=\textwidth]{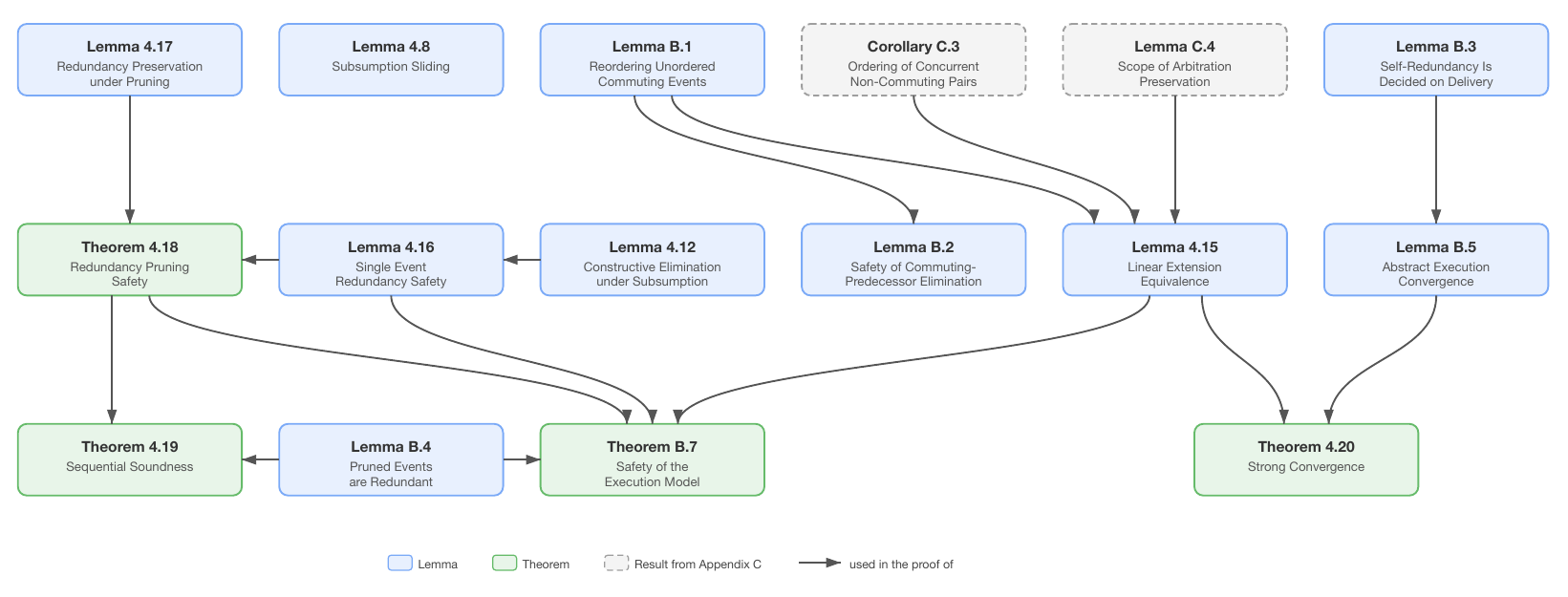}
\caption{Proof dependency structure for the correctness results of the framework (\cref{sec:framework}) and their proofs in this appendix. An arrow from $X$ to $Y$ indicates that $X$ is used in the proof of $Y$. Dashed nodes are results from \cref{app:ensurePO}.}
\label{fig:proofs-diagram-sec4}
\end{figure}

\begin{lemma}[Safety of Commuting-Predecessor Elimination]
\label{lem:commEdgeElimination}
Let $E$ be a finite set of events and let ${\prec} \subseteq E \times E$ be an ordering relation such that any two distinct events unordered by $\prec$ (i.e., $e \not\prec e'$ and $e' \not\prec e$) have commuting calls.
Let ${\prec_{\mathsf{ref}}} \subseteq {\prec}$ be obtained from $\prec$ by dropping only pairs whose calls commute, i.e., every $(e', e) \in {\prec} \setminus {\prec_{\mathsf{ref}}}$ with $e' = (\_, c')$ and $e = (\_, c)$ satisfies $\commutative(c', c)$.
Then, for every sequence $\tau$ of the events of $E$ that respects $\prec$, every sequence $\tau_{\mathsf{ref}}$ of the events of $E$ that respects $\prec_{\mathsf{ref}}$, and every state $\sigma \in \Sigma$,
\formula{
\delta^{*}\!\bigl(\sigma,\; \function{call}(\tau)\bigr)
\;=\;
\delta^{*}\!\bigl(\sigma,\; \function{call}(\tau_{\mathsf{ref}})\bigr).
}
\end{lemma}

\begin{proof}
Every pair of distinct events unordered by $\prec_{\mathsf{ref}}$ has commuting calls: either the pair is also unordered by $\prec$, and commutes by the premise, or it is one of the dropped pairs, which commute by construction.
Moreover, since ${\prec_{\mathsf{ref}}} \subseteq {\prec}$, the sequence $\tau$ also respects $\prec_{\mathsf{ref}}$.
The equality follows by \cref{lem:commuting-reordering} applied to $\prec_{\mathsf{ref}}$ and the sequences $\tau$ and $\tau_{\mathsf{ref}}$.
\end{proof}

\Cref{sec:execution-model} states that the $\hb$ relation can be refined by omitting the pairs $(e', e)$ with $e' \hb e$ and $\commutative(c', c)$, since such events may be applied in either order.
\Cref{lem:commEdgeElimination} justifies this refinement. Let $A = (E, \hb, \ao)$ be an abstract execution, let ${\prec} = {\eb}$, and let $\prec_{\mathsf{ref}}$ be obtained from $\eb$ by omitting these pairs.
Then $\eb$ satisfies the premise of the lemma: two distinct events unordered by $\eb$ are concurrent and not ordered by $\ao$, and hence have commuting calls (\cref{def:arbPolicy}).
The lemma therefore shows that applying the calls in an order that respects $\prec_{\mathsf{ref}}$ yields the same materialized state as applying them in an order that respects $\eb$.

\Sliding*
\begin{proof}
Both directions are proved by induction on the length of $\gamma$, where the base case follows immediately from $\function{adjacentSubsumed}(c_1, c_2)$ and the inductive step splits on whether commutativity or adjacent subsumption applies to each intermediate call $c_j$ between $c_1$ and $c_2$.

\begin{description}
\item[Right-sliding.]
We proceed by induction on the length of the sequence $\gamma$.

\textbf{Base case.}
If $\gamma = \epsilon$, then by $\function{adjacentSubsumed}(c_1,c_2)$, \formula{
\delta^*(\sigma,\, c_1 \cdot c_2)
\;=\;
\delta^*(\sigma, c_2).
}
Thus, the statement holds for $|\gamma| = 0$.

\smallskip
\textbf{Inductive step.}
Let $\gamma = c_j \cdot \gamma'$, and assume as induction hypothesis that
for every state $\sigma \in \Sigma$,
\formula{
\delta^*(\sigma,\, c_1 \cdot \gamma' \cdot c_2)
\;=\;
\delta^*(\sigma,\, \gamma' \cdot c_2).
}
We must show that for every state $\sigma \in \Sigma$,
\formula{
\delta^*(\sigma,\, c_1 \cdot c_j \cdot \gamma' \cdot c_2)
\;=\;
\delta^*(\sigma,\, c_j \cdot \gamma' \cdot c_2).
}

By the lemma's premise, we have
$\commutative(c_1, c_j)$ or $\function{adjacentSubsumed}(c_1, c_j)$.
We reason by cases.

\medskip
\noindent\textbf{Case (1).} $\commutative(c_1, c_j)$.
By commutativity of $c_1$ and $c_j$,
\formula{
\delta^*(\sigma,\, c_1 \cdot c_j \cdot \gamma' \cdot c_2)
\;=\;
\delta^*(\sigma,\, c_j \cdot c_1 \cdot \gamma' \cdot c_2).
}
By the induction hypothesis,
\formula{
\delta^*(\sigma,\, c_1 \cdot \gamma' \cdot c_2)
\;=\;
\delta^*(\sigma,\, \gamma' \cdot c_2),
}
so
\formula{
\delta^*(\sigma,\, c_j \cdot c_1 \cdot \gamma' \cdot c_2)
\;=\;
\delta^*(\sigma,\, c_j \cdot \gamma' \cdot c_2).
}
Thus, the required equality holds in this case.

\medskip
\noindent\textbf{Case (2).} $\function{adjacentSubsumed}(c_1, c_j)$.
By adjacent subsumption, for every state $\sigma \in \Sigma$,
\formula{
\delta^*(\sigma,\, c_1 \cdot c_j)
\;=\;
\delta^*(\sigma, c_j).
}
Therefore,
\formula{
\delta^*(\sigma,\, c_1 \cdot c_j \cdot \gamma' \cdot c_2)
\;=\;
\delta^*(\sigma,\, c_j \cdot \gamma' \cdot c_2).
}
Thus, the required equality holds in this case.

\medskip
In both cases, we have shown that if the statement holds for $\gamma'$, it also holds for $\gamma = c_j \cdot \gamma'$.
Since $\gamma$ was arbitrary, the lemma follows by induction on $|\gamma|$.

\bigskip
\item[Left-sliding.]
We proceed by induction on the length of the sequence $\gamma$.

\medskip
\textbf{Base case.}
If $\gamma = \epsilon$, then by $\function{adjacentSubsumed}(c_1,c_2)$,
\formula{
\delta^*(\sigma,\, c_1 \cdot c_2)
\;=\; \delta^*(\sigma, c_2).
}
Thus, the statement holds for $|\gamma| = 0$.

\smallskip
\textbf{Inductive step.}
Let $\gamma = \gamma' \cdot c_j$, and assume as induction hypothesis that
for every state $\sigma \in \Sigma$,
\formula{
\delta^*(\sigma,\, c_1 \cdot \gamma' \cdot c_2)
\;=\;
\delta^*(\sigma,\, \gamma' \cdot c_2).
}
We must show that, for every state $\sigma \in \Sigma$,
\formula{
\delta^*(\sigma,\, c_1 \cdot \gamma' \cdot c_j \cdot c_2)
\;=\;
\delta^*(\sigma,\, \gamma' \cdot c_j \cdot c_2).
}

By the lemma's premise, we have
$\commutative(c_j, c_2)$ or $\function{adjacentSubsumed}(c_j, c_2)$.
We reason by cases.

\medskip
\noindent\textbf{Case (1).} $\commutative(c_j, c_2)$.
By commutativity of $c_j$ and $c_2$,
\formula{
\delta^*(\sigma,\, c_1 \cdot \gamma' \cdot c_j \cdot c_2)
\;=\;
\delta^*(\sigma,\, c_1 \cdot \gamma' \cdot c_2 \cdot c_j).
}
By the induction hypothesis,
\formula{
\delta^*(\sigma,\, c_1 \cdot \gamma' \cdot c_2)
\;=\;
\delta^*(\sigma,\, \gamma' \cdot c_2),
}
so
\formula{
\delta^*(\sigma,\, c_1 \cdot \gamma' \cdot c_j \cdot c_2)
\;=\;
\delta^*(\sigma,\, \gamma' \cdot c_2 \cdot c_j).
}
Applying commutativity once more,
\formula{
\delta^*(\sigma,\, \gamma' \cdot c_2 \cdot c_j)
\;=\;
\delta^*(\sigma,\, \gamma' \cdot c_j \cdot c_2).
}
Thus, the required equality holds in this case.

\medskip
\noindent\textbf{Case (2).} $\function{adjacentSubsumed}(c_j, c_2)$.
By adjacent subsumption, for every state $\sigma' \in \Sigma$,
\formula{
\delta^*(\sigma',\, c_j \cdot c_2)
\;=\;
\delta^*(\sigma', c_2).
}
In particular, taking
$\sigma' = \delta^*(\sigma,\, c_1 \cdot \gamma')$,
\formula{
\delta^*(\sigma,\, c_1 \cdot \gamma' \cdot c_j \cdot c_2)
\;=\;
\delta^*(\sigma,\, c_1 \cdot \gamma' \cdot c_2).
}
Applying the induction hypothesis to $\gamma'$,
\formula{
\delta^*(\sigma,\, c_1 \cdot \gamma' \cdot c_2)
\;=\;
\delta^*(\sigma,\, \gamma' \cdot c_2).
}
Combining these two equalities,
\formula{
\delta^*(\sigma,\, c_1 \cdot \gamma' \cdot c_j \cdot c_2)
\;=\;
\delta^*(\sigma,\, \gamma' \cdot c_2).
}
On the other hand, applying $\function{adjacentSubsumed}(c_j, c_2)$
with $\sigma'' = \delta^*(\sigma,\, \gamma')$,
\formula{
\delta^*(\sigma,\, \gamma' \cdot c_j \cdot c_2)
\;=\;
\delta^*(\sigma,\, \gamma' \cdot c_2).
}
Therefore, both expressions equal $\delta^*(\sigma,\, \gamma' \cdot c_2)$,
and hence
\formula{
\delta^*(\sigma,\, c_1 \cdot \gamma' \cdot c_j \cdot c_2)
\;=\;
\delta^*(\sigma,\, \gamma' \cdot c_j \cdot c_2).
}

\medskip
In both cases, we have shown that if the statement holds for $\gamma'$, it also holds for $\gamma = \gamma' \cdot c_j$.
Since $\gamma$ was arbitrary, the lemma follows by induction on $|\gamma|$.

\end{description}
\end{proof}

\begin{lemma}[Self-Redundancy Is Decided on Delivery]
\label{lem:selfred-arrival}
Let $A$ be an abstract execution reached by the execution model, let $A'$ be reached from $A$ by further delivery steps, and let $e$ be an event that is not self-redundant in~$A$.
Then $e$ is not self-redundant in~$A'$, nor in the execution obtained from $A'$ by the \redundantBy filter of a delivery step.
\end{lemma}
\begin{proof}
If the call $c$ of $e$ is constructive or $e$ is ordered after some event, $e$ is never self-redundant.
Otherwise, some event $x$ of $A$ that is effective-before $e$ does not commute with it.
By \cref{def:arbPolicy}, one of $x$ and $e$ is ordered after the other, and since $e$ is never ordered after any event, $\orderedAfter(x, e)$.
Hence $x$ is never redundant, as both \redundantBy and \selfRedundant require $\neg\orderedAfter(x, \_)$, so no delivery step removes $x$.
Thus $x$ remains in $A'$ and in every execution obtained from it by a \redundantBy filter, where it is still effective-before $e$ and keeps $e$ from being self-redundant.
\end{proof}

\begin{lemma}[Pruned Events are Redundant]
\label{lem:pruned-redundant}
Let $A_{\mathrm{prev}}$ be the abstract execution before a delivery step, which may be cyclic, let $e$ be the newly delivered event, and let $R$ be the set of events pruned by the delivery step.
Then every event of $R$ is redundant in the unpruned execution $B = A_{\mathrm{prev}} \cup^{+} \{e\}$.
\end{lemma}
\begin{proof}
The delivery step prunes two kinds of events:
(1) the events the \redundantBy filter removes, which are made redundant by the newly delivered event~$e$ and hence are \redundantBy in $B$ with witness~$e$;
and (2) $e$ itself, if it is redundant in the pruned abstract execution.
In both cases, the pruned event $r$ satisfies $\neg\orderedAfter(r, \_)$, as required by both \redundantBy and \selfRedundant.
Consequently, the events of $R$ pairwise commute. By \cref{def:arbPolicy}, whenever two distinct events have non-commuting calls, one of them is ordered after the other (by \function{orderedAfterCall} if their operation types differ, and by $\Omega$ otherwise), which cannot happen for two events of $R$.
Events of kind~(1) are redundant in $B$, as shown above. It remains to consider $e$, when it is pruned. Let $A'$ be the pruned abstract execution, i.e., $B$ without the events of kind~(1).
If $\redundantBy(e, w)$ holds in $A'$, it also holds in $B$, since $w \in A' \subseteq B$ and the two executions order $e$ and $w$ in the same way.
If $e$ is self-redundant in $A'$, it is also self-redundant in $B$. The conditions $\neg\constructive(c_e)$ and $\neg\orderedAfter(e, \_)$ do not depend on the execution, and every $\eb$-predecessor $x$ of $e$ in $B$ commutes with $e$: either $x \in A'$, and $x$ commutes with $e$ because $e$ is self-redundant in $A'$, or $x$ is an event of kind~(1), and $x$ commutes with $e$ because both belong to $R$.
\end{proof}

\LinearExtension*
\begin{proof}
Let $\prec$ be the transitive closure of $\eb$ if $\eb$ is acyclic, and otherwise of the relation returned by \function{ensureAcyclic} (\cref{def:linear-extension}).
Every linear extension of $A$ respects $\prec$, since a sequence that respects a relation also respects its transitive closure.
We show that any two distinct events $e = (\_, c)$ and $e' = (\_, c')$ unordered by $\prec$ have commuting calls; the claim then follows by \cref{lem:commuting-reordering}.
If $\eb$ is acyclic, $e$ and $e'$ are related neither by $\hb$ nor by $\ao$, so they are concurrent and unordered by arbitration, which by \cref{def:arbPolicy} implies $\commutative(c, c')$.
Otherwise, \function{ensureAcyclic} retains every $\hb$-edge between non-commuting calls (\cref{lem:arbitration-scope}), so if $e$ and $e'$ are causally related, their calls commute; and if they are concurrent with non-commuting calls, \cref{cor:non-commuting-ordering} yields a path between them in the retained relation, contradicting that they are unordered by $\prec$.

\end{proof}

\SingleEventRedundancy*
\begin{proof}
By cases on the definitions of \redundantBy and \selfRedundant.
\begin{description}
\item[Case (1).]
$e_r \eb e_i \; \land \; \subsumed(c_r, c_i) \; \land \; \neg\orderedAfter(e_r, \_)$.

Given that $e_r \eb e_i$, every linear extension $\tau$ of $A$ consistent
with $\eb$ places $e_r$ before $e_i$. Therefore, we can factor the calls in
$\tau$ as
\formula{
\function{call}(\tau) \;=\; \alpha \cdot c_r \cdot \gamma \cdot c_i \cdot \beta,
}
for some possibly empty finite call sequences $\alpha$, $\beta$, and $\gamma$.
As $\tau'$ is be obtained from $\tau$ by deleting $e_r$, $\function{call}(\tau') = \alpha \cdot \gamma \cdot c_i \cdot \beta$.
Since $\subsumed(c_r, c_i)$, \cref{lem:drop-constructive} gives
\formula{
\delta^*\!\bigl(\sigma_0,\, \function{call}(\tau)\bigr)
\;=\;
\delta^*(\sigma_0,\, \alpha \cdot c_r \cdot \gamma \cdot c_i \cdot \beta)
\;=\;
\delta^*(\sigma_0,\, \alpha \cdot \gamma \cdot c_i \cdot \beta)
\;=\;
\delta^*\!\bigl(\sigma_0,\, \function{call}(\tau')\bigr),
}
so deleting $e_r$ preserves the materialized state.

\item[Case (2).]
$\neg \constructive(c_r) \;\land\; \neg\orderedAfter(e_r, \_) \;\land\;
 \forall e_j \in E.\; e_j \eb e_r \implies \commutative(c_r, c_j)$.

Factor the call sequence of $\tau$ as
\formula{
\function{call}(\tau) \;=\; \alpha \cdot c_r \cdot \beta,
}
where $\alpha$ lists the calls of the events preceding $e_r$ in $\tau$,
and $\beta$ lists the calls of the events following it.

\textbf{Step 1 (commutation with the prefix).}
We show that $c_r$ commutes with every call in $\alpha$.
Let $e_j = (\_, c_j)$ be an event preceding $e_r$ in $\tau$.
Since $\tau$ respects $\eb$, we have $\neg(e_r \eb e_j)$.
Two cases arise.
\begin{itemize}
\item If $e_j \eb e_r$, then $\commutative(c_r, c_j)$ holds directly by the premise.
\item Otherwise, $e_j$ and $e_r$ are incomparable under $\eb$.
Then neither $e_j \hb e_r$ nor $e_r \hb e_j$ holds, so $e_j \parallel e_r$;
moreover, neither $e_j \ao e_r$ nor $e_r \ao e_j$ holds.
By the definition
of $\ao$, concurrent events can be left unordered by arbitration only when
their calls commute, and hence $\commutative(c_r, c_j)$.
\end{itemize}
Thus $c_r$ commutes with every call in $\alpha$. Since commutativity of calls
preserves the state from every $\sigma \in \Sigma$, repeatedly swapping $c_r$
with the adjacent call to its left yields
\formula{
\delta^*\!\bigl(\sigma_0,\, \alpha \cdot c_r \cdot \beta\bigr)
\;=\;
\delta^*\!\bigl(\sigma_0,\, c_r \cdot \alpha \cdot \beta\bigr).
}

\textbf{Step 2 (no effect of $c_r$ at the front).}
Since $c_r$ is non-constructive, $\delta^*(\sigma_0, c_r) = \sigma_0$, and therefore
\formula{
\delta^*\!\bigl(\sigma_0,\, c_r \cdot \alpha \cdot \beta\bigr)
\;=\;
\delta^*\!\bigl(\sigma_0,\, \alpha \cdot \beta\bigr).
}

\medskip
Combining the two steps,
\formula{
\delta^*\!\bigl(\sigma_0,\, \function{call}(\tau)\bigr)
\;=\;
\delta^*\!\bigl(\sigma_0,\, \alpha \cdot c_r \cdot \beta\bigr)
\;=\;
\delta^*\!\bigl(\sigma_0,\, \alpha \cdot \beta\bigr).
}
Letting $\tau'$ be the linear extension obtained from $\tau$ by removing $e_r$,
we have $\function{call}(\tau') = \alpha \cdot \beta$, and therefore
\formula{
\delta^*\!\bigl(\sigma_0,\, \function{call}(\tau)\bigr)
\;=\;
\delta^*\!\bigl(\sigma_0,\, \function{call}(\tau')\bigr).
}
\end{description}
\end{proof}

\RedundancyPruning*
\begin{proof}
By definition of redundancy, either there exists $e_i \in E$ such that $\redundantBy(e_r,e_i)$ holds, or $e_r$ is self-redundant.
We consider each case in turn.

\begin{description}
\item[Case (1).]
$e_r \eb e_i \;\land\; \subsumed(c_r, c_i) \;\land\; \neg\orderedAfter(e_r, \_)$.

The predicate $\subsumed$ is a property of calls and $\orderedAfter$ a property of events: for any calls $c, c'$ and events $e, e'$, the truth of $\subsumed(c,c')$ and $\orderedAfter(e,e')$ is fixed independently of the current execution.
Moreover, pruning from $A$ to $A'$ does not change the $\eb$-relation between events that remain.
It follows that, whenever $\redundantBy(e_r,e_i)$ holds in $A$ and both $e_r$ and $e_i$ are in $E'$, it also holds in $A'$.
By assumption $e_r \in E'$, so it remains to show that $e_i \in E'$.

By the definition of $\redundantBy$, we distinguish two subcases.

\textbf{Case (1.1).}
If $e_r \hb e_i$, then, since every event in $R$ either happens before $e_r$ or is concurrent with it, we must have $e_i \notin R$, and therefore $e_i \in E'$.

\textbf{Case (1.2).}
If $e_i \parallel e_r$, then by the definition of $\eb$, $\orderedAfter(e_i, e_r)$ holds.
Hence $e_i$ cannot be redundant, since the condition $\neg\orderedAfter(e_i, \_)$
is violated by $\orderedAfter(e_i, e_r)$. Thus $e_i \notin R$, and again $e_i \in E'$.

\medskip
Since both $e_r$ and $e_i$ are in $E'$, and the conditions of $\redundantBy(e_r,e_i)$ are preserved under pruning, $e_r$ remains redundant in $A'$.

\item[Case (2).]
$\neg \constructive(c_r) \;\land\; \neg\orderedAfter(e_r, \_) \;\land\;
 \forall e_i \in E.\; e_i \eb e_r \implies \commutative(c_r, c_i)$.

The predicates $\constructive$ and $\orderedAfter$ are fixed and are unaffected by pruning.
For the commutativity condition, observe that in $A'$ the universal quantification ranges over the smaller set $E' \subseteq E$:
\formula{
\forall e_i \in E'.\; e_i \eb e_r \implies \commutative(c_r, c_i).
}
This condition is monotone with respect to pruning: restricting a universally quantified implication to a subset of its domain cannot make it false.
Thus, if $e_r$ is self-redundant in $A$ and $e_r \in E'$, then $e_r$ is also self-redundant in $A'$.
\end{description}

Thus, any event that is redundant in $A$ and remains in $E'$ is also redundant in $A'$.
\end{proof}

\RedundancyPruningSafe*
\begin{proof}
By induction on $|R|$.

\textbf{Base Case.} $R$ is empty, so $\tau=\tau\setminus R$. The claim is immediate.

\smallskip
\textbf{Inductive step.}
Let $e \in R$ be $\hb$-minimal in $R$, i.e., no $e' \in R$ satisfies $e' \hb e$,
and let $R' = R \setminus \{e\}$.
Since $\hb$ is acyclic and $R$ is finite, at least one such $\hb$-minimal event exists.

Let $\tau'$ be obtained from $\tau$ by removing $e$.
By \cref{lem:safety-single-op},
\formula{
\delta^*\big(\sigma_0,\function{call}(\tau)\big) \;=\; \delta^*\big(\sigma_0,\function{call}(\tau')\big).
}

Since $e$ is $\hb$-minimal in $R$, for every $e' \in R'$ the event $e$ is either before or concurrent with $e'$.
Thus, the hypothesis of \cref{lem:persistence-redundancy-pruning} holds for $e_r = e'$ and $R = \{e\}$, so every $e' \in R'$ remains redundant after removing $e$.
By the induction hypothesis applied to $R'$ and $\tau'$,
\formula{
\delta^*\big(\sigma_0,\function{call}(\tau')\big)
\;=\;
\delta^*\big(\sigma_0,\function{call}(\tau \setminus R)\big).
}
Transitivity yields $\delta^*\big(\sigma_0,\function{call}(\tau)\big)=\delta^*\big(\sigma_0,\function{call}(\tau\setminus R)\big)$, completing the proof.
\end{proof}

\SequentialSoundness*
\begin{proof}
In a purely sequential execution, $\hb$ totally orders the events according to program order, so no two events are concurrent and $\ao = \emptyset$.
Let $e_1, \ldots, e_n$ be the events in program order, with calls $c_1, \ldots, c_n$; since delivery respects causality, every replica delivers them in this order.
Let $A_k$ be the abstract execution after the delivery step of $e_k$, with $A_0$ empty, and let $B_k = A_{k-1} \cup^{+} \{e_k\}$ be the unpruned execution of that step.
Each of these executions is acyclic, since its $\ao$ is empty, and its unique linear extension follows program order. Write $\tau_k$ for that of $A_k$, so that $\tau_{k-1} \cdot e_k$ is that of $B_k$.

We show by induction on $k$ that $\delta^*(\sigma_0, \function{call}(\tau_k)) = \delta^*(\sigma_0, c_1 \cdots c_k)$. The base case $k = 0$ is trivial.
For the inductive step, let $R_k$ be the set of events pruned by the delivery of $e_k$, so that $\tau_k = (\tau_{k-1} \cdot e_k) \setminus R_k$.
By \cref{lem:pruned-redundant}, every event of $R_k$ is redundant in $B_k$, so \cref{thm:safety-redundancy-pruning} and the induction hypothesis give
\formula{
\delta^*\!\bigl(\sigma_0, \function{call}(\tau_k)\bigr)
\;=\;
\delta^*\!\bigl(\sigma_0, \function{call}(\tau_{k-1} \cdot e_k)\bigr)
\;=\;
\delta^*(\sigma_0, c_1 \cdots c_k).
}
For $k = n$, the materialized state is $\delta^*(\sigma_0, c_1 \cdots c_n)$, the state given by the sequential specification.

\end{proof}

\begin{lemma}[Abstract Execution Convergence]
\label{lem:swap}
Let $A_0$ be the abstract execution reached after some number of delivery steps, and let $e_1$ and $e_2$ be two concurrent events, not yet delivered, that can both be delivered next under causal delivery.
Then delivering $e_1$ and then $e_2$, or $e_2$ and then $e_1$, each with the delivery step of \cref{par:eventDelivery}, yields the same abstract execution, i.e., the same set of events with the same ordering constraints.
\end{lemma}

\begin{proof}
Consider the two runs
\[
\textbf{Run A: }
A_0 \xrightarrow{e_1} A_1 \xrightarrow{e_2} A_2,
\qquad
\textbf{Run B: }
A_0 \xrightarrow{e_2} \tilde A_1 \xrightarrow{e_1} \tilde A_2,
\]
where each arrow denotes a delivery step. We show that $A_2$ and $\tilde A_2$ contain the same events, and then that they order them in the same way.
Throughout, we use two facts.
(i)~An event $x$ with $\orderedAfter(x, y)$ for some event $y$ is never redundant, since both \redundantBy and \selfRedundant require $\neg\orderedAfter(x, \_)$; hence it is never pruned.
(ii)~If $x \ao y$, then $\orderedAfter(y, x)$ (\cref{def:abstract-execution-extension}); in particular, since $e_1 \parallel e_2$, any ordering between them is an $\ao$-edge.

\emph{Events of $A_0$.}
Let $x \in A_0$. In both runs, $x$ is removed iff $\redundantBy(x, e_1)$ or $\redundantBy(x, e_2)$: the \redundantBy filter is applied at every delivery, whether or not the delivered event is inserted, and it relates $x$ to the delivered event alone.

\emph{The event $e_1$.}
We distinguish whether $e_1$ is redundant in its delivery step in Run~A, after $A_0$, and in Run~B, after $\tilde A_1$.
\begin{description}
\item[Case (1).] $e_1$ is redundant after $A_0$. We show that it is also redundant after $\tilde A_1$, so it is discarded in both runs.
If $\redundantBy(e_1, w)$ for some $w \in A_0$, then $e_1 \eb w$ is an $\ao$-edge, since $w$ was delivered before $e_1$, so $\orderedAfter(w, e_1)$ by~(ii). By~(i), $w$ is never pruned, so it is still present after $\tilde A_1$, where $\redundantBy(e_1, w)$ still holds.
If $e_1$ is self-redundant, then $\neg\orderedAfter(e_1, \_)$. After $\tilde A_1$, the $\eb$-predecessors of $e_1$ are events of $A_0$ that are also present after $A_0$, which commute with $e_1$ by assumption, and possibly $e_2$. But $e_2 \eb e_1$ would give $\orderedAfter(e_1, e_2)$ by~(ii), a contradiction. Hence $e_1$ is still self-redundant.

\item[Case (2).] $e_1$ is redundant after $\tilde A_1$ but not after $A_0$.
By \cref{lem:selfred-arrival}, $e_1$ is not self-redundant after $\tilde A_1$. Also, no $w \in A_0$ witnesses $\redundantBy(e_1, w)$ there, as such a $w$ would be present after $A_0$ too (by~(i) and~(ii), as in Case~(1)). Hence $\redundantBy(e_1, e_2)$, so $\orderedAfter(e_2, e_1)$ by~(ii), and $e_2$ is never pruned by~(i).
In Run~B, $e_1$ is therefore discarded when it is delivered. In Run~A, $e_1$ is inserted at the first step and removed by the \redundantBy filter at the second. Thus $e_1$ is absent from both runs.

\item[Case (3).] $e_1$ is redundant neither after $A_0$ nor after $\tilde A_1$.
In Run~B, $e_1$ is inserted at the second step. In Run~A, it is inserted at the first step and is not removed at the second: $\redundantBy(e_1, e_2)$ would imply, as in Case~(2), that $e_2$ is in $\tilde A_1$ and makes $e_1$ redundant after $\tilde A_1$. Thus $e_1$ is present in both runs.
\end{description}

\emph{The event $e_2$.} The same argument, with the roles of the two runs swapped, shows that $e_2$ is either present in both runs or absent from both.

Hence $A_2$ and $\tilde A_2$ contain the same events.

\smallskip
It remains to show that they order them in the same way.
For causally related events, $\eb$ coincides with the causal order carried by the events themselves. For concurrent events, $\ao$-edges are determined pointwise by the static arbitration policy (\cref{def:arbPolicy}). Since the log retains the complete relation---no ordering is dropped at delivery time---$\eb$ is a function of the surviving event set alone, and convergence of the event sets implies convergence of $\eb$.
\end{proof}

\StrongConvergence*
\begin{proof}
We prove each property in turn.

\begin{description}
\item[1. Execution convergence.]

Let $\alpha_1$ and $\alpha_2$ be two causality-respecting delivery orders of $E$.
As long as they differ, $\alpha_1$ contains two adjacent events that appear in the opposite order in $\alpha_2$. Neither happens-before the other, since both orders respect $\hb$, so they are concurrent, and swapping them yields an order that still respects causality and is closer to $\alpha_2$. Hence $\alpha_1$ can be transformed into $\alpha_2$ by a finite sequence of swaps of adjacent concurrent events.
Consider one such swap, of $e$ and $e'$, and let $A_0$ be the abstract execution reached after the events that precede them. Both $e$ and $e'$ can be delivered next from $A_0$, so by \cref{lem:swap}, delivering $e$ then $e'$ or $e'$ then $e$ yields the same abstract execution. Since a delivery step depends only on the current abstract execution and the delivered event, the remaining deliveries then yield the same abstract execution as well.
Hence every swap preserves the final abstract execution, and $\alpha_1$ and $\alpha_2$ yield the same abstract execution.

\item[2. State convergence.]
Follows from \cref{lemma:equivalentLinearExtensions}, since $A_1$ and $A_2$ admit the same linear extensions.
\end{description}
\end{proof}

\subsection{Extending Safety to Cyclic Abstract Executions} \label{app:extensionToCycles}
This section lifts the safety guarantees to the cyclic setting. The idea is that, since pruned events are never ordered after any event, every cycle through a pruned event can be broken by dropping an ordering into it, without affecting the non-pruned events or the orderings that witness redundancy. \Cref{thm:model-safety} shows that the execution model remains safe after a delivery step that may introduce cycles: any linear extension of the pruned execution $A^\circlearrowleft$, which may still be cyclic, yields the same materialized state as any linear extension of an acyclic weakening of the unpruned possibly cyclic execution $B^{\circlearrowleft}$.

\begin{definition}[Execution weakening]
  For abstract executions $A$ and $B$ over the same event set $E$, write
  $B \sqsubseteq A$ when $\hb^{B} \subseteq \hb^{A}$ and $\ao^{B} \subseteq \ao^{A}$.
\end{definition}

\noindent\textbf{Notation.}
Throughout this section, $A$ denotes an acyclic abstract execution
and $A^{\circlearrowleft}$ denotes an abstract execution that may contain
cycles in $\prec_{\mathrm{hb}} \cup \prec_{\mathrm{ao}}$.

\begin{theorem}[Safety of the Execution Model]
\label{thm:model-safety}
Let $A^\circlearrowleft_{\mathrm{prev}}$ be the possibly cyclic abstract execution before a delivery step, and let $e$ be the newly delivered event.
Define:
\begin{enumerate}
  \item $B^\circlearrowleft = A^\circlearrowleft_{\mathrm{prev}} \cup^{+} \{e\}$, the \emph{unpruned execution}, with event set $E \cup R$, where $R$ is the set of redundant events pruned by the delivery step and $E \cap R = \emptyset$;
  \item $A^\circlearrowleft = B^\circlearrowleft\!\mid_E$, the abstract execution after the delivery step, which may also be cyclic; if so, its linear extensions respect the acyclic relation computed by \function{ensureAcyclic} (\cref{def:linear-extension}).
\end{enumerate}
Then there exists an acyclic abstract execution $C \sqsubseteq B^{\circlearrowleft}$ such that, for any linear extensions $\tau_C$ of $C$ and $\tau_A$ of $A^\circlearrowleft$,
\formula{
  \delta^*\!\big(\sigma_0,\, \function{call}(\tau_C)\big) \;=\; \delta^*\!\big(\sigma_0,\, \function{call}(\tau_A)\big).
}
\end{theorem}
\begin{proof}
If $A^\circlearrowleft$ is acyclic, let $D = \emptyset$; otherwise, let $D$ be the set of orderings that \function{ensureAcyclic} ignores on $A^\circlearrowleft$.
Let $\hat{B}^{\circlearrowleft}$ be obtained from $B^{\circlearrowleft}$ by ignoring the orderings in~$D$.
Then $A = \hat{B}^{\circlearrowleft}\!\mid_E$ is acyclic, and its linear extensions are exactly those of $A^\circlearrowleft$ (by \cref{def:linear-extension}).
By \cref{lem:pruned-redundant}, every event of $R$ is redundant in $B^\circlearrowleft$.

Since $\hat{B}^\circlearrowleft\!\mid_E = A$ is acyclic, every cycle of $\hat{B}^\circlearrowleft$ passes through an event of $R$.
We break these cycles by constructing an acyclic $C$ from $\hat{B}^\circlearrowleft$, and then show that deleting the events of $R$ from any linear extension of $C$ preserves the state; what remains is a linear extension of $A^\circlearrowleft$.

\emph{Construction of $C$.}
Let $C$ be obtained from $\hat{B}^\circlearrowleft$ by dropping every ordering from an event of $E$ into an event of $R$.
We show below that these orderings suffice to break every cycle (\emph{$C$ is acyclic}), and that pruning $R$ uses only orderings that leave $R$, which $C$ retains (\emph{Pruning $R$ from $C$}).
Then $C \sqsubseteq \hat{B}^\circlearrowleft \sqsubseteq B^\circlearrowleft$, and $C\!\mid_E = A$, since no ordering between events of $E$ is dropped beyond those in $D$.
Moreover, every ordering of $B^\circlearrowleft$ leaving an event of $R$ is retained in $C$: the orderings in $D$ relate events of $E$ only, and those dropped in this step enter $R$ from $E$.

\emph{$C$ is acyclic.}
Every $r \in R$ satisfies $\neg\orderedAfter(r, \_)$, so no $\ao$-ordering of $B^\circlearrowleft$ enters an event of $R$.
Hence, in $C$, the only orderings into an event of $R$ are $\hb$-orderings from other events of $R$.
A cycle of $C$ cannot lie within $E$, as $C\!\mid_E = A$ is acyclic, so it visits an event of $R$; since it can enter $R$ only from $R$, it lies entirely within $R$ and consists of $\hb$-orderings, contradicting the acyclicity of $\hb$.

\emph{Pruning $R$ from $C$.}
Let $\tau_C$ be any linear extension of $C$ and $\tau_A$ any linear extension of $A^\circlearrowleft$.
We delete the events of $R$ from $\tau_C$ one at a time, an $\hb$-minimal one first, as in the proof of \cref{thm:safety-redundancy-pruning}, and show that each deletion preserves the state, as in \cref{lem:safety-single-op}.
We cannot apply \cref{lem:safety-single-op} to $C$ directly: its self-redundant case uses that events left unordered have commuting calls, which holds in $B^\circlearrowleft$ but not necessarily in $C$, since $C$ ignores some orderings of $B^\circlearrowleft$. We therefore reason about how events are related in $B^\circlearrowleft$.
Let $r \in R$.
If $r$ is \redundantBy in $B^\circlearrowleft$ with witness $w$, the ordering from $r$ to $w$ is retained in $C$, so $r$ precedes $w$ in $\tau_C$. Moreover, $r \ao w$ would give $\orderedAfter(w, r)$, so either $w \notin R$ or $r \hb w$, and in both cases $w$ is still present when $r$ is deleted. Since $\subsumed(c_r, c_w)$, deleting $r$ preserves the state.
If $r$ is \selfRedundant in $B^\circlearrowleft$, we show that $c_r$ commutes with the call of every event $x$ that precedes $r$ in $\tau_C$, by considering how $x$ and $r$ are related in $B^\circlearrowleft$.
If $x \eb r$, their calls commute by self-redundancy.
If $x$ and $r$ are unordered, they are concurrent and not ordered by $\ao$, so their calls commute (\cref{def:arbPolicy}).
Otherwise, $r \eb x$ without $x \eb r$, which cannot occur: $C$ drops only orderings into events of $R$, so it retains this ordering out of $r$, which places $x$ after $r$ in $\tau_C$.
Hence $c_r$ can be moved to the front of the sequence, where it has no effect, as it is non-constructive.
We conclude that
\formula{
  \delta^*\!\big(\sigma_0,\,\function{call}(\tau_C)\big)
  \;=\;
  \delta^*\!\big(\sigma_0,\,\function{call}(\tau_C \setminus R)\big).
}
The subsequence $\tau_C \setminus R$ is a linear extension of $C\!\mid_{E} = A$, and hence of $A^\circlearrowleft$.
By \cref{lemma:equivalentLinearExtensions}, any two linear extensions of $A^\circlearrowleft$
yield the same final state, and therefore
\formula{
  \delta^*\!\big(\sigma_0,\,\function{call}(\tau_C \setminus R)\big)
  \;=\;
  \delta^*\!\big(\sigma_0,\,\function{call}(\tau_A)\big).
}
By transitivity,
\formula{
  \delta^*\!\big(\sigma_0,\,\function{call}(\tau_C)\big)
  \;=\;
  \delta^*\!\big(\sigma_0,\,\function{call}(\tau_A)\big).
}
\end{proof}

\begin{remark}\label{rem:model-safety-general}
The proof of \cref{thm:model-safety} uses the delivery step only to establish, via \cref{lem:pruned-redundant}, that every event of $R$ is redundant in $B^\circlearrowleft$. Hence the theorem holds for any $R$ with $E \cap R = \emptyset$ whose events are all redundant in $B^\circlearrowleft$.
\end{remark}

\begin{remark}
In cyclic executions, \cref{thm:model-safety} does not guarantee that pruning preserves the state obtained by applying \function{ensureAcyclic} to the unpruned execution, but only the state of \emph{some} acyclic weakening of it.
This is because, to break a cycle through a pruned event and its witness, $C$ may need to ignore an ordering from $E$ into the pruned event, even an $\hb$-edge between non-commuting calls.
In acyclic executions, no ordering needs to be ignored, and the two states coincide (\cref{thm:safety-redundancy-pruning}).
\end{remark}

\section{Proofs for Section \ref{subsec:cycles}}\label{app:ensurePO}

This section contains the full proof for our deterministic cycle breaking approach as defined in \cref{subsec:cycles}.

\AcyclicityPOLog*
\begin{proof}
Since $\prec^\circlearrowleft$ is finite and each $\ao$-edge is processed at most once, the procedure terminates.

It remains to show that the retained set is acyclic upon termination. We maintain the invariant that the retained set is acyclic at every iteration. The invariant holds initially since the initial retained set is a subset of $\hb$, which is acyclic by assumption. At each iteration, a candidate edge $(e_i, e_j)$ is added only if no directed path from $e_j$ to $e_i$ exists in the current retained set; any cycle through $(e_i, e_j)$ would require exactly such a path, so the invariant is preserved. Hence the retained set $\prec$ is acyclic upon termination, and $(E, \prec)$ is acyclic.
\end{proof}

\begin{lemma}[Deterministic Cycle Breaking]
\label{lem:deterministic-cycle-breaking}
Let $(E,\prec^\circlearrowleft)$ be a log, and assume event identifiers are globally unique and totally ordered.
Then \function{ensureAcyclic} is deterministic, that is, any two executions of
\function{ensureAcyclic} on input $(E,\prec^\circlearrowleft)$ return the same acyclic subrelation of $\prec^\circlearrowleft$.
\end{lemma}

\begin{proof}
The function constructs two sequences of edge sets: the retained set $\mathit{edges}_0, \mathit{edges}_1, \dots$ and the pending set $\mathit{pending}_0, \mathit{pending}_1, \dots$, where $\mathit{edges}_0$ contains exactly the $\hb$-edges of $\prec^\circlearrowleft$ between non-commuting calls and $\mathit{pending}_0$ contains exactly the $\ao$-edges of $\prec^\circlearrowleft$.
We prove by induction on $k$ that every execution of the algorithm on input $(E, \prec^\circlearrowleft)$ computes the same pair $(\mathit{edges}_k, \mathit{pending}_k)$.

\textbf{Base Case.}
Immediate, since all executions start from the same initial pair $(\mathit{edges}_0, \mathit{pending}_0)$, which depends only on $\prec^\circlearrowleft$, the calls of its events, and the fixed distinction between $\hb$-edges and $\ao$-edges.
\smallskip

\textbf{Inductive Step.}
Assume all executions have reached the same pair $(\mathit{edges}_k, \mathit{pending}_k)$.
If $\mathit{pending}_k$ is empty, all executions terminate and return the same retained set $\mathit{edges}_k$.
Otherwise, the algorithm selects the edge
\formula{
(e_i, e_j) \;=\; \min\nolimits_{<_{\mathit{edge}}} \mathit{pending}_k,
}
where $<_{\mathit{edge}}$ is the fixed total order on $\ao$-edges. Since $\mathit{pending}_k$ and $<_{\mathit{edge}}$ are the same across all executions, so is $(e_i, e_j)$.
The algorithm then removes $(e_i, e_j)$ from $\mathit{pending}_k$ and checks whether a directed path from $e_j$ back to $e_i$ exists in $\mathit{edges}_k$. This check depends only on $E$, $e_i$, $e_j$, and $\mathit{edges}_k$, all of which are identical across executions, so the outcome is the same.
Consequently:
\begin{itemize}
    \item $\mathit{pending}_{k+1} = \mathit{pending}_k \setminus \{(e_i, e_j)\}$ is the same for all executions;
    \item $\mathit{edges}_{k+1}$ equals either $\mathit{edges}_k \cup \{(e_i, e_j)\}$ (when no reverse path exists) or $\mathit{edges}_k$ (when it does), and this choice is the same for all executions.
\end{itemize}
Therefore, all executions compute the same next pair $(\mathit{edges}_{k+1}, \mathit{pending}_{k+1})$.

\smallskip
By induction, all executions compute the same sequence of pairs and, upon termination, return the same acyclic subrelation of $\prec^\circlearrowleft$.
\end{proof}

\begin{lemma}[Connectivity Preservation]
\label{lem:connectivity-preservation}
Let $(E, \prec^\circlearrowleft)$ be a log and let $(E, \prec)$ be the result of $\function{ensureAcyclic}(E, {\prec^\circlearrowleft})$.
For every edge $(e_i, e_j) \in \prec^\circlearrowleft$ with $\neg\,\commutative(c_i, c_j)$, the output relation $\prec$ contains a directed path connecting $e_i$ and $e_j$: either a path from $e_i$ to $e_j$ or a path from $e_j$ to $e_i$.
\end{lemma}

\begin{proof}
Let $(e_i, e_j) \in \prec^\circlearrowleft$ with $\neg\,\commutative(c_i, c_j)$. We consider two cases according to whether $(e_i, e_j)$ is an $\hb$-edge or an $\ao$-edge.

\begin{description}
\item[Case (1).]
$e_i \hb e_j$.

By construction, every $\hb$-edge of $\prec^\circlearrowleft$ between non-commuting calls is placed in the initial retained set and never removed. Hence $(e_i, e_j) \in \prec$, which is a directed path from $e_i$ to $e_j$ of length one.

\item[Case (2).]
$e_i \ao e_j$.

The edge $(e_i, e_j)$ is placed in $\mathit{pending}$ and considered at some iteration $k$. At that iteration, the algorithm checks whether a directed path from $e_j$ to $e_i$ exists in the current retained set $\mathit{edges}_k$.
\begin{itemize}
    \item If no such path exists, $(e_i, e_j)$ is added to the retained set. Since edges are never removed, $(e_i, e_j) \in \prec$, which is a directed path from $e_i$ to $e_j$ of length one.
    \item If such a path exists, $(e_i, e_j)$ is discarded. However, that path from $e_j$ to $e_i$ lies entirely in $\mathit{edges}_k \subseteq \prec$ (monotonicity: retained edges are never removed). Hence $\prec$ contains a directed path from $e_j$ to $e_i$.
\end{itemize}
In either subcase, $\prec$ contains a directed path connecting $e_i$ and $e_j$.

\end{description}
\end{proof}

\begin{corollary}[Ordering of Concurrent Non-Commuting Pairs]
\label{cor:non-commuting-ordering}
Let $(E, \prec^\circlearrowleft)$ be a log and let $(E, \prec) = \function{ensureAcyclic}(E, \prec^\circlearrowleft)$.
For every pair of events $e_i, e_j \in E$ that are concurrent under $\hb$ and satisfy $\neg\, \function{commutative}(c_i, c_j)$, the output relation $\prec$ contains a directed path between $e_i$ and $e_j$.
\end{corollary}

\begin{proof}
Since $e_i$ and $e_j$ are concurrent under $\hb$ and $c_i$ and $c_j$ do not commute, they are directly ordered by $\ao$ in $\prec^\circlearrowleft$: either $(e_i, e_j) \in \prec^\circlearrowleft$ with $e_i \ao e_j$, or $(e_j, e_i) \in \prec^\circlearrowleft$ with $e_j \ao e_i$.
Applying \cref{lem:connectivity-preservation} to this edge yields a directed path between $e_i$ and $e_j$ in $\prec$.
\end{proof}

\begin{lemma}[Scope of Arbitration Preservation]
\label{lem:arbitration-scope}
Let $(E, \prec^\circlearrowleft)$ be a possibly cyclic log and let $(E, \prec) = \function{ensureAcyclic}(E, \prec^\circlearrowleft)$.
\begin{enumerate}
\item \textbf{Causality is preserved.} Every $\hb$-edge of $\prec^\circlearrowleft$ between non-commuting calls is retained in $\prec$. In particular, no arbitration decision overrides a causal ordering between non-commuting calls.
\item \textbf{Arbitration is preserved outside cycles.} Every $\ao$-edge $(e_i, e_j) \in \prec^\circlearrowleft$ that does not participate in any cycle in $\prec^\circlearrowleft$ is retained in $\prec$.
\end{enumerate}
\end{lemma}

\begin{proof}
\begin{description}
\item[(1)] By construction, $\function{ensureAcyclic}$ initializes the retained set with all $\hb$-edges of $\prec^\circlearrowleft$ between non-commuting calls and never removes them.
\item[(2)] Let $(e_i, e_j)$ be an $\ao$-edge that lies on no cycle in $\prec^\circlearrowleft$. When the algorithm considers $(e_i, e_j)$, a directed path from $e_j$ to $e_i$ in the current retained set would imply a cycle in $\prec^\circlearrowleft$, contradicting the hypothesis. Hence $(e_i, e_j)$ is added to $\prec$.
\end{description}
\end{proof}

\section{Proof for Section \ref{sec:baselineAlgCorrectness}}\label{app:proofsSec5}

This appendix contains the complete proof of \cref{thm:alg-model-equivalence}, stated in \cref{sec:open-membership-algorithm}.

\AlgorithmModelEquivalence*
\begin{proof}
By induction on $k$.

\textbf{Base Case.}
No events have been delivered ($k=0$). Both the execution model and the algorithm start from an empty log, so
$\mathit{log}_i^0=(\emptyset, \emptyset)=\mathit{log}_{\mathrm{model}}^0$.

\smallskip
\textbf{Inductive step.}
Assume $\mathit{log}_i^k = \mathit{log}_{\mathrm{model}}^{k}$ for some $k < n$.
Let $e = e_{k+1}$. We compare the delivery step of the model (\cref{par:eventDelivery}) with the handler $\mathsf{deliver}_i(e)$ of \cref{alg:pureopbased-framework}, which by the induction hypothesis start from the same log.
In both, the ordering $\eb$ used to evaluate \redundantBy and \selfRedundant is that of the log extended with $e$ (\cref{def:abstract-execution-extension}).
\begin{description}
\item[(1) Pruning.] The model removes every event $e'$ with $\redundantBy(e', e)$. Line~\ref{line:redBy} removes exactly these events from $E_i$, and $\mathit{log}_i$ is then restricted to the remaining events. Hence both obtain the same pruned log.
\item[(2) Redundancy of $e$.] The model discards $e$ if it is made redundant by an event of the pruned log or is self-redundant in it. Line~\ref{line:check} tests exactly the negation of this condition, on the same pruned log.
\item[(3) Insertion.] If $e$ is not redundant, the model extends the pruned log with $e$ as in \cref{def:abstract-execution-extension}, and line~\ref{line:ensurePO} computes the same extension $\mathit{log}_i \cup^{+} \{e\}$. Otherwise, both keep the pruned log.
\end{description}
Hence $\mathit{log}_i^{k+1} = \mathit{log}_{\mathrm{model}}^{k+1}$.
\end{proof}

\section{Proofs for Section \ref{sec:optimisations}} \label{app:proofSec6}

This appendix contains the complete proofs of the results stated in \cref{sec:optimisations}.
\Cref{app:proofsSec61} covers the compact-state model of \cref{sec:flushable}: it shows that flushing preserves the materialized state and that the synthesized CRDTs remain correct when the compact-state algorithm is used.
\Cref{app:proofsSec62} covers stabilization under closed membership (\cref{sec:closed-membership}), showing that stabilizing causally stable events also preserves the materialized state, and hence correctness.

\subsection{Proofs for Section \ref{sec:flushable}}\label{app:proofsSec61}

\begin{lemma}[Flushability Is Decided on Delivery]
\label{lem:flush-arrival}
Let $A$ be the log of a replica running \cref{alg:pureopbased-compact-state} without stabilization, let $A'$ be its log after further deliveries, and let $e$ be an event that is not flushable in~$A$.
Then $e$ is not flushable in~$A'$, nor in the execution obtained from $A'$ by the \redundantBy filter of a delivery step.
\end{lemma}
\begin{proof}
If $e$ is ordered after some event, $e$ is never flushable.
Otherwise, some event $x$ of $A$ that is effective-before $e$ does not commute with it.
By \cref{def:arbPolicy}, one of $x$ and $e$ is ordered after the other, and since $e$ is never ordered after any event, $\orderedAfter(x, e)$.
Hence $x$ is neither redundant nor flushable, as \redundantBy and \flushable both require $\neg\orderedAfter(x, \_)$, so, in the absence of stabilization, no delivery step removes it from the log.
Thus $x$ remains in $A'$ and in every execution obtained from it by a \redundantBy filter, where it is still effective-before $e$ and keeps $e$ from being flushable.
\end{proof}

We now show that flushing preserves the materialized state of an execution.
Intuitively, replaying the full abstract execution $A$ from $\sigma_0$ is equivalent to first replaying the flushed events $F$ to obtain the compact state $\sigma$, and then replaying the residual execution $A\mid_{E \setminus F}$ from $\sigma$.
This decomposition is well-defined because flushable events commute with all their $\eb$-predecessors, so $F$ can always be moved to the front of any linearization of $A$.
The following theorem formalizes this.

\begin{restatable}[Flushing Preserves the Materialized State]{theorem}{ModelsEquivalence}
\label{thm:model-equivalence}
Let $A = (E, \hb, \ao)$ be an abstract execution, $F \subseteq E$ a set of flushable events,
and $\sigma = \delta^*(\sigma_0, \function{call}(\pi))$ for some linear extension $\pi$ of $A\!\mid_F$.
Let $A' = A\!\mid_{E \setminus F}$ be the abstract execution that remains after flushing $F$.
Then for any linear extensions $\tau$ of $A$ and  $\tau'$ of $A'$,
\formula{
\delta^*\!\bigl(\sigma_0,\, \function{call}(\tau)\bigr)
\;=\;
\delta^*\!\bigl(\sigma,\, \function{call}(\tau')\bigr).
}
\end{restatable}
\begin{proof}
Let $e' \in E \setminus F$ and $e_f \in F$ with $e' \eb e_f$. By flushability, $\commutative(c_f, c')$, and since $\ao$ only orders events with non-commuting calls, this ordering is an $\hb$-edge. Hence, the only orderings from $E \setminus F$ into $F$ are $\hb$-edges between commuting calls.

By the definition of $\sigma$ and associativity of $\delta^*$,
\formula{
\delta^*\!\bigl(\sigma,\, \function{call}(\tau')\bigr)
\;=\;
\delta^*\!\bigl(\sigma_0,\, \function{call}(\pi \cdot \tau')\bigr),
}
so it remains to show that $\pi \cdot \tau'$ yields the same state as $\tau$.
If $A$ is acyclic, $\pi \cdot \tau'$ respects all orderings of $A$ except those from $E \setminus F$ into $F$, which are between commuting calls, so the claim follows by \cref{lem:commEdgeElimination}.
Otherwise, \function{ensureAcyclic} ignores these orderings, so no cycle it breaks passes through $F$, and it breaks the cycles among the events of $E \setminus F$ in the same way in $A$ and in $A'$. Hence $\pi \cdot \tau'$ is a linear extension of $A$, and the claim follows by \cref{lemma:equivalentLinearExtensions}.
\end{proof}

\Cref{thm:model-equivalence} is stated without considering redundancy pruning.
In the full compact-state model, redundant events are also pruned from the log, and the two mechanisms interact: an event may be flushed on one replica and discarded as redundant on another. The guarantees of the compact-state model (safe pruning, sequential soundness, and strong convergence) are therefore established directly in \cref{cor:synth-crdt-correct-opt} through \cref{lem:replica-state} and \cref{lem:flushed-or-discarded}.

\begin{lemma}[Materialized State of a Replica]\label{lem:replica-state}
Let $A = (E, \hb, \ao)$ be the abstract execution over all events delivered to replica $i$ running \cref{alg:pureopbased-compact-state}, possibly extended with stabilization (\cref{sec:closed-membership}), and let $D_i \subseteq E$ be the events that replica $i$ discarded via \redundantBy. Then the materialized state of replica $i$ is $\delta^*(\sigma_0, \function{call}(\tau))$ for any linear extension $\tau$ of $A\!\mid_{E \setminus D_i}$.
\end{lemma}

\begin{proof}
Replica $i$ applies the absorbed (flushed or stabilized) events, in the order it absorbed them, to obtain $\sigma_i$, and then replays its log. We show that this sequence yields the state of every linear extension of $A\!\mid_{E \setminus D_i}$, whose events are exactly the absorbed events and the events in the log.

First, once an event $e_a$ is absorbed, it never gains a new $\eb$-predecessor.
If $e_a$ was flushed, an $\ao$-ordering would contradict $\neg\orderedAfter(e_a, \_)$, and by causal delivery, no later event is $\hb$-before $e_a$.
If $e_a$ was stabilized, every later event has $e_a$ in its causal context, so it happens after $e_a$, and no $\ao$-ordering may exist between them.

Second, when $e_a$ is absorbed, each of its $\eb$-predecessors is either already absorbed, and hence applied before $e_a$, or still in the log, and then commutes with $c_a$ (\cref{def:flushable}, \cref{def:causalStability}).

Hence, the only orderings from the log into an absorbed event are $\hb$-edges between commuting calls.
If $A\!\mid_{E \setminus D_i}$ is acyclic, the replay respects all its orderings except these, so by \cref{lem:commEdgeElimination} it yields the state of every linear extension of $A\!\mid_{E \setminus D_i}$.
Otherwise, \function{ensureAcyclic} ignores these orderings, so no cycle it breaks passes through an absorbed event, and it breaks the cycles among the log events in the same way in the log and in $A\!\mid_{E \setminus D_i}$. The replay is then a linear extension of $A\!\mid_{E \setminus D_i}$, and the claim follows by \cref{lemma:equivalentLinearExtensions}.
\end{proof}

\begin{lemma}[Flushed or Discarded]\label{lem:flushed-or-discarded}
Let replicas $i$ and $j$ have delivered the same events $E$, with abstract execution $A$, and let $D_i, D_j \subseteq E$ be the events they discarded via \redundantBy.
Then every $d \in D_j \setminus D_i$ was absorbed (flushed or stabilized) by replica $i$, and the executions $A\!\mid_{E \setminus D_i}$ and $A\!\mid_{E \setminus (D_i \cup D_j)}$ yield the same state.
\end{lemma}
\begin{proof}
Let $d$ be removed by replica $j$ via \redundantBy, with witness $e$.
If $d \hb e$, then $d$ arrived before $e$ and was removed when $e$ arrived, unless replica $i$ had removed it via \redundantBy with another witness, or absorbed it, before.
If $d$ and $e$ are concurrent, then $e$ is ordered after $d$, so $e$ is never removed via \redundantBy or flushed and is stabilized only after $d$ has been delivered.
Therefore, $e$ was in the log of replica $i$ when the later of the two arrived.
If $e$ arrived later, $d$ was removed then, unless replica $i$ had removed or absorbed it before.
If $d$ arrived later, it was redundant on arrival, by $e$, and was discarded, unless it was also flushable, in which case \cref{alg:pureopbased-compact-state} applies it to the compact state instead of discarding it, i.e., $d$ was absorbed at its own delivery.
In all cases, $d$ was removed via \redundantBy or absorbed, and since $d \notin D_i$, it was absorbed.
Furthermore, $d$ is overwritten by an event $w$ still present on replica $i$, in its log or compact state.
Consider the chain $x_0 = d$, $x_1 = e$, $x_2, \ldots$ in which, for $m \geq 1$, $x_{m+1}$ is the witness with which replica $i$ removed $x_m$ via \redundantBy, as long as $x_m$ was removed.
An event $x_m$ removed via \redundantBy satisfies $\neg\orderedAfter(x_m, \_)$, so no $\ao$-ordering enters it. Hence the ordering $x_{m-1} \eb x_m$ is an $\hb$-ordering, i.e., $x_{m-1} \hb x_m$.
The chain is thus strictly $\hb$-increasing up to its last removed event, so it repeats no event, and since $E$ is finite it ends at an event $w = x_k$ that replica $i$ did not remove.
Since subsumption holds from every state and with any calls in between, it can be chained along the witnesses. For instance, if $c_d$ is subsumed by $c_e$ and $c_e$ by $c_w$, then for every $\sigma$ and $\gamma$,
\formula{
\delta^*(\sigma, c_d \cdot \gamma \cdot c_w) = \delta^*(\sigma, c_d \cdot \gamma \cdot c_e \cdot c_w) = \delta^*(\sigma, \gamma \cdot c_e \cdot c_w) = \delta^*(\sigma, \gamma \cdot c_w).
}
Longer chains are handled in the same way.

By \cref{lem:replica-state}, the state of $A\!\mid_{E \setminus D_i}$ is that of replica~$i$'s replay: its compact state $\sigma_i$, which applies the absorbed events in the order they were absorbed, followed by its log.
We show that $w$ comes after $d$ in this replay.
If $w$ is in the log, this is immediate, since $d$ is absorbed and absorbed events are replayed first.
Otherwise, $w$ was absorbed. As shown above, $d$ was absorbed at the latest once both $d$ and $e$ had arrived, so it suffices to show that $w$ was absorbed only after both had arrived.
An event is absorbed only after all of its $\eb$-predecessors have been delivered (by causal delivery and $\neg\orderedAfter$ if it was flushed, by causal stability if it was stabilized).
If $k = 1$, then $w = e$, and $d \eb e$, so $w$ was absorbed after both $d$ and $e$ had arrived.
If $k \geq 2$, then $x_{k-1} \eb w$, so $w$ was absorbed after $x_{k-1}$ had arrived; by the chain argument above, $d \hb e \hb \cdots \hb x_{k-1}$, so by causal delivery $x_{k-1}$ arrived after $d$ and $e$.

We now delete the events of $D_j \setminus D_i$ from the replay one at a time, in the order in which replica $i$ absorbed them.
When deleting $d$, its overwriting event $w$ comes later in the replay, as just shown, and is still present: if $w$ is itself in $D_j \setminus D_i$, it is deleted after $d$.
Applying the chained equality above, with $\gamma$ the calls between $c_d$ and $c_w$, deleting $c_d$ preserves the state.

It remains to show that the resulting replay, which applies the events absorbed by replica $i$ that replica $j$ did not discard, in the order they were absorbed, followed by its log, yields the state of $A\!\mid_{E \setminus (D_i \cup D_j)}$.
An absorbed event $e_a$ gains no new $\eb$-predecessor once absorbed (by $\neg\orderedAfter$ and causal delivery if it was flushed, and by causal stability if it was stabilized), and, when it is absorbed, each of its $\eb$-predecessors was either absorbed earlier or is in the log and commutes with $c_a$ (\cref{def:flushable}, \cref{def:causalStability}).
Deleting the events of $D_j \setminus D_i$ only removes such predecessors, so the only orderings from the log into a remaining absorbed event are $\hb$-edges between commuting calls.
If $A\!\mid_{E \setminus (D_i \cup D_j)}$ is acyclic, the replay respects all its orderings except these, so the claim follows by \cref{lem:commEdgeElimination}. Otherwise, \function{ensureAcyclic} ignores these orderings and breaks the cycles among the log events in the same way in the log and in $A\!\mid_{E \setminus (D_i \cup D_j)}$, so the replay is a linear extension of $A\!\mid_{E \setminus (D_i \cup D_j)}$, and the claim follows by \cref{lemma:equivalentLinearExtensions}.
\end{proof}

\begin{corollary}[Correctness of the Synthesized CRDTs (Compact-State Model)]
\label{cor:synth-crdt-correct-opt}
Let $\mathcal{C}$ be a synthesized pure op-based CRDT for a sequential data type $\mathcal{S}$ in the compact-state model. Then $\mathcal{C}$ is correct with respect to $\mathcal{S}$ in the sense of \cref{def:crdt-correct}, with $\sigma_i, \sigma_j$ the compact states of the respective replicas.
\end{corollary}

\begin{proof}

For a replica $i$ running \cref{alg:pureopbased-compact-state}, let $A = (E, \hb, \ao)$ be the abstract execution over the events delivered to it, and let $D_i \subseteq E$ be the events it removed via \redundantBy. We prove the three clauses of \cref{def:crdt-correct} in turn.

\emph{Safe pruning.} The events a delivery step removes (log events made redundant by the delivered event $e$, and $e$ itself if it is discarded) are redundant in the unpruned execution, with their witness in it. Hence, by \cref{thm:model-safety}, some acyclic weakening of the unpruned execution yields the state obtained after removing them, which by \cref{lem:replica-state} is the materialized state of replica $i$.

\emph{Sequential soundness.}
In a purely sequential execution, $\hb$ totally orders $E$ according to program order, so $\ao = \emptyset$, $A$ is acyclic, and its unique linear extension is the program order $c_1 \cdots c_n$.
By \cref{lem:replica-state}, the materialized state of replica $i$ is that of $A\!\mid_{E \setminus D_i}$.
Every $d \in D_i$ is redundant in $A$: the witness $w$ with which replica $i$ removed $d$ was delivered, so it is in $A$, where $\redundantBy(d, w)$ still holds, since $A$ orders $d$ and $w$ in the same way.
Hence, by \cref{thm:safety-redundancy-pruning}, the state of $A\!\mid_{E \setminus D_i}$ is that of $A$, namely $\delta^*(\sigma_0, c_1 \cdots c_n)$, the state given by the sequential specification.

\emph{Strong convergence.} Let replicas $i$ and $j$ have delivered the same events, so that they share $A$, and let $D_j$ be the events removed by replica $j$. By \cref{lem:replica-state}, their materialized states are those of $A\!\mid_{E \setminus D_i}$ and $A\!\mid_{E \setminus D_j}$, and by \cref{lem:flushed-or-discarded}, applied once as stated and once with $i$ and $j$ swapped, both equal that of $A\!\mid_{E \setminus (D_i \cup D_j)}$.%
\end{proof}

\subsection{Proofs for Section \ref{sec:closed-membership}}\label{app:proofsSec62}

\begin{theorem}[Equivalence under Stabilization]
\label{thm:stabilization-equivalence}
Let $A = (E, \hb, \ao)$ be an abstract execution, $\sigma$ a compact state, and $S \subseteq E$ a set of causally stable events such that $\function{stabilize}(e_s, E)$ holds for every $e_s \in S$ (\cref{def:causalStability}).
Let $\sigma' = \delta^*\bigl(\sigma, \function{call}(\pi)\bigr)$ for some linear extension $\pi$ of $A\!\mid_{S}$, and let $A' = A\!\mid_{E \setminus S}$.
Then for any linear extensions $\tau$ of $A$ and $\tau'$ of $A'$,
\formula{
\delta^*\bigl(\sigma,\, \function{call}(\tau)\bigr) \;=\; \delta^*\bigl(\sigma',\, \function{call}(\tau')\bigr).
}
\end{theorem}

\begin{proof}
Suppose first that $A$ is acyclic. Fix a linear extension $\tau$ of $A$, and let $e_s \in S$ and $e_k \in E \setminus S$ with $e_k$ preceding $e_s$ in $\tau$.
Since $\tau$ respects $\eb$, either $e_k \eb e_s$, and $\commutative(c_s, c_k)$ by \cref{def:causalStability}, or $e_k$ and $e_s$ are unordered by $\eb$, and hence commute.

Hence, by adjacent swaps of commuting calls, which preserve the state from any initial state, the events of $S$ can be moved to the front of $\tau$, preserving their relative order, so $\delta^*(\sigma, \function{call}(\tau)) = \delta^*(\sigma, \function{call}(\pi_1 \cdot \tau_1'))$, where $\pi_1$ and $\tau_1'$ are the restrictions of $\tau$ to $S$ and $E \setminus S$, and are linear extensions of $A\!\mid_{S}$ and $A'$, respectively.
Since \cref{lemma:equivalentLinearExtensions} holds from any state, $\pi_1$ and $\tau_1'$ can be replaced by $\pi$ and $\tau'$,
\formula{
\delta^*\bigl(\sigma,\, \function{call}(\tau)\bigr) \;=\; \delta^*\bigl(\sigma,\, \function{call}(\pi \cdot \tau')\bigr) \;=\; \delta^*\bigl(\sigma',\, \function{call}(\tau')\bigr).
}

If $A$ is cyclic, let $e_k \in E \setminus S$ and $e_s \in S$ with $e_k \eb e_s$. By \cref{def:causalStability}, $\commutative(c_s, c_k)$, and since $\ao$ only orders events with non-commuting calls, this ordering is an $\hb$-edge.
\function{ensureAcyclic} ignores these orderings, so no cycle it breaks passes through $S$, and it breaks the cycles among the events of $E \setminus S$ in the same way in $A$ and in $A'$.
Hence $\pi \cdot \tau'$ is a linear extension of $A$, and since \cref{lemma:equivalentLinearExtensions} holds from any state,
\formula{
\delta^*\bigl(\sigma,\, \function{call}(\tau)\bigr) \;=\; \delta^*\bigl(\sigma,\, \function{call}(\pi \cdot \tau')\bigr) \;=\; \delta^*\bigl(\sigma',\, \function{call}(\tau')\bigr).
}
\end{proof}

\begin{corollary}[Correctness of the Synthesized CRDTs (Closed Membership)]
\label{cor:synth-crdt-correct-stab}
Let $\mathcal{C}$ be a synthesized pure op-based CRDT for a sequential data type $\mathcal{S}$ in the compact-state model extended with stabilization. Then $\mathcal{C}$ is correct with respect to $\mathcal{S}$ in the sense of \cref{def:crdt-correct}, with $\sigma_i, \sigma_j$ the compact states of the respective replicas.
\end{corollary}
\begin{proof}
For a replica $i$ running \cref{alg:pureopbased-compact-state} extended with the \textsf{stable} handler, let $A = (E, \hb, \ao)$ be the abstract execution over the events delivered to it, and let $D_i \subseteq E$ be the events it removed via \redundantBy. \Cref{lem:replica-state,lem:flushed-or-discarded} cover stabilized events, so they apply here.

\emph{Safe pruning.} The \textsf{stable} handler, invoked between delivery steps (\cref{sec:closed-membership}), only moves events from the log into the compact state, so by \cref{lem:replica-state} it does not change the materialized state.
The events a delivery step removes (log events made redundant by the delivered event $e$, and $e$ itself if it is discarded) are redundant in the unpruned execution, with their witness in it. Hence, by \cref{thm:model-safety}, some acyclic weakening of the unpruned execution yields the state obtained after removing them, which by \cref{lem:replica-state} is the materialized state of replica $i$.

\emph{Sequential soundness.} In a purely sequential execution, $\hb$ totally orders $E$ according to program order, so $\ao = \emptyset$, $A$ is acyclic, and its unique linear extension is the program order $c_1 \cdots c_n$.
By \cref{lem:replica-state}, the materialized state of replica $i$ is that of $A\!\mid_{E \setminus D_i}$.
Every $d \in D_i$ is redundant in $A$: the witness $w$ with which replica $i$ removed $d$ was delivered, so it is in $A$, where $\redundantBy(d, w)$ still holds.
Hence, by \cref{thm:safety-redundancy-pruning}, the state of $A\!\mid_{E \setminus D_i}$ is that of $A$, namely $\delta^*(\sigma_0, c_1 \cdots c_n)$, the state given by the sequential specification.

\emph{Strong convergence.} Let replicas $i$ and $j$ have delivered the same events, so that they share $A$, and let $D_j$ be the events removed by replica $j$. By \cref{lem:replica-state}, their materialized states are those of $A\!\mid_{E \setminus D_i}$ and $A\!\mid_{E \setminus D_j}$, and by \cref{lem:flushed-or-discarded}, applied once as stated and once with $i$ and $j$ swapped, both equal that of $A\!\mid_{E \setminus (D_i \cup D_j)}$.
\end{proof}

\section{Optimizations of Redundancy Relations}
\label{app:optimisations-redundancy-relation}
In this section, we discuss how the redundancy relations could be optimized further.
First, we introduce an optimization that exploits \emph{idempotence}, isolating it from the general subsumption case and showing that earlier occurrences of an idempotent call can be removed in favor of later ones.
Then, we show how the redundancy relations can be made more aggressive if minor behavioral changes in the concurrency semantics are acceptable.
Unlike those of the previous appendices, the results of this appendix are not mechanized in Rocq.

\subsection{Idempotent Calls}

This section exploits idempotence as an optimization of the redundancy relations.
Informally, a call is idempotent if reapplying it has no effect beyond its first application.
As noted in \cref{rem:idempotence}, this is the special case of subsumption with two identical calls, so we write $\idempotent(c) \triangleq \subsumed(c, c)$.
Although idempotence is already covered by subsumption, we can optimize the redundancy relations by making it explicit, refining \redundantBy with an additional idempotence case:
\begin{small}
\begin{align*}
\redundantBy(e_r,e_i) \;\triangleq\;
& \bigl(\, e_r \eb e_i \;\land\; \subsumed(c_r,c_i) \;\land\; \neg\orderedAfter(e_r, \_) \,\bigr) \;\lor\\
& \bigl(\, e_r \hb e_i \;\land\; c_r = c_i \;\land\; \idempotent(c_i) \,\bigr).
\end{align*}
\end{small}

Suppose $e_r \hb e_i$ and both events carry the same idempotent call.
Under causal delivery, any event concurrent with $e_r$ is either concurrent with or happens-before $e_i$, so $e_i$ captures any inter-type arbitration constraints captured by $e_r$.
The condition $\neg\orderedAfter(e_r, \_)$ is therefore unnecessary for the idempotence case.

We now prove safety under the refined definition of \redundantBy.
The proof of \cref{lem:safety-single-op} does not rely on $\neg\orderedAfter$ and remains valid under the refined definition, since the idempotence case is a subcase of the subsumption case when $\neg\orderedAfter$ is not required.
It remains to show that \cref{lem:persistence-redundancy-pruning} also holds.

\RedundancyPruning*
\begin{proof}
We prove the lemma under the refined definition of \redundantBy given above (which extends the original with an idempotence disjunct).
Cases (1) and (2) correspond to subsumption and self-redundancy. The subsumption disjunct of \redundantBy is unchanged by the refinement, and \selfRedundant is unaffected, so the arguments from \cref{lem:persistence-redundancy-pruning} apply verbatim.
\smallskip

\textbf{Case (3).}
$e_r \hb e_i \; \land \; c_r = c_i \; \land \; \idempotent(c_i)$.

Since $\idempotent$ is a call-level property independent of the execution, and pruning preserves the $\eb$-relation between remaining events, $\redundantBy(e_r, e_i)$ is preserved in $A'$ whenever both $e_r$ and $e_i$ are in $E'$.
By assumption $e_r \in E'$, so it remains to show $e_i \in E'$.
Since $e_r \hb e_i$ and every event in $R$ either happens before $e_r$ or is concurrent with it, we have $e_i \notin R$, and therefore $e_i \in E'$.

\end{proof}

\Cref{thm:safety-redundancy-pruning} is proved by induction, relying solely on \cref{lem:safety-single-op,lem:persistence-redundancy-pruning}. Since both lemmas continue to hold under the refined definition of \redundantBy, \cref{thm:safety-redundancy-pruning} remains valid under these optimizations.
Sequential soundness (\cref{thm:sequential-soundness}) also carries over, since \cref{lem:pruned-redundant} still holds: an event pruned through the idempotence case carries the same call as its witness, and identical calls commute.
The remaining results (\cref{thm:model-safety,thm:convergence}) do not carry over directly, as their proofs rely on pruned events satisfying $\neg\orderedAfter(e_r, \_)$, which the idempotence case does not require; we expect them to hold under the refinement.

\subsection{Aggressive Redundancy via Arbitration Dependencies} \label{app:ref-redundancy}

This section presents a natural extension of our framework that opens an additional dimension of choice in the concurrency semantics of the synthesized CRDTs. It is exposed here as an optional refinement of the redundancy relations; integrating it as a first-class choice in \tool's synthesis workflow is left for future work.

The behavior exhibited by the compact remove-wins set of \citet{pureop} (\cref{fig:rwset-problem-compact}) embodies a different, but equally valid, concurrency semantics: the causally most recent operation on an element prevails, even at the expense of the arbitration order, in exchange for more aggressive compaction.
Unlike the unintended mismatch between the original and compact RWSet designs illustrated in \cref{fig:rmv-wins-set-problem}, adopting this semantics through the refinement below is an explicit and informed design choice: the programmer knowingly trades strict adherence to the arbitration order for improved compaction, in full awareness of the behavioral difference.
We believe both policies are valid design choices, and it should be the programmer who decides which best fits the application's requirements.

Recall from \cref{sec:redundant-events} that an event is redundant only if it is never needed for conflict resolution.
In the definition of $\redundantBy$ (\cref{def:redundancy}), we use $\neg\orderedAfter(e, \_)$ to ensure that this constraint is upheld.
This condition guarantees that removing an event can never change the outcome of an arbitration involving events that have not yet been delivered, thereby preserving both the arbitration-order semantics and convergence.

However, this restriction can be overly conservative in practice.
The guard $\neg\orderedAfter(e_r, \_)$ considers only whether $c_r$ can win \emph{some} arbitration; it ignores the subsuming event $e_i$ entirely.
Yet once $e_i$ is present, the only way removing $e_r$ could become observable is through a call that conflicts with $c_r$ and is ordered \emph{after} the subsuming call $c_i$: any conflicting call placed before $c_i$ is absorbed together with $c_r$ by subsumption, which holds for arbitrary intervening sequences (\cref{def:supersedence}).
Consequently, if no call that loses to $c_r$ can ever be ordered after $c_i$---neither directly nor through a chain of arbitration edges---then pruning $e_r$ in favor of $e_i$ cannot influence any conflict resolution.

To illustrate this, consider the compact pure operation-based RWSet CRDT presented by \citet{pureop}.
This is a traditional remove-wins set with a twist: the \op{add} operation takes precedence over any concurrent \op{clear}.
Its arbitration order therefore comprises two constraints: \op{rmv} is ordered after a concurrent conflicting \op{add} (remove-wins), and \op{add} is ordered after a concurrent \op{clear}; \op{rmv} and \op{clear} commute.
Under the original definition of $\redundantBy$, pruning \op{rmv} operations is impossible: since $\function{orderedAfterCall}(\op{rmv}, \op{add})$ holds, the guard $\neg\orderedAfter(e_r, \_)$ fails for every \op{rmv} event $e_r$.

Retaining the \op{rmv}, however, is not necessary to guarantee convergence after executing a sequential subsuming \op{add}.
Discarding the \op{rmv} could only be observed through a concurrent event that conflicts with it and is ordered \emph{after} the subsuming \op{add}.
And no such call exists.
The only call conflicting with \op{rmv} is \op{add} and no arbitration chain ever orders an \op{add} after an \op{add}: the only arbitration edges of this data type place \op{rmv} after \op{add} and \op{add} after \op{clear}, while two \op{add} calls of the same element commute and are left unordered.
Hence, the \op{rmv} can safely be discarded in favor of its causal successor \op{add}.
Note that the pruning decision depends only on the $\eb$ relation and on static call-level properties, so replicas that hold the same events take it identically.

More generally, suppose a call $c_r$ is subsumed by a call $c_i$, and no call that loses in arbitration to $c_r$ can ever be ordered after $c_i$, even through a chain of arbitration edges.
Then $c_r$'s role in conflict resolution becomes irrelevant once $c_i$ has been applied, and the event carrying $c_r$ can be safely discarded.
The following predicate formalizes this condition.

\begin{definition}[Never-Ordered-After-Conflicting Call]
\label{def:never-ordered-after-conflicting}
A call $c_1$ is \emph{never ordered after a conflicting call} (\function{noacc})
with respect to a call $c_2$ iff no call that conflicts with $c_1$ and is ordered before $c_1$
can be ordered after $c_2$, either directly by arbitration or indirectly
through a chain of arbitration-ordering edges.
Let $\function{orderedAfterCall}^{+}$ denote the transitive closure of $\function{orderedAfterCall}$, i.e., a chain of arbitrations.
Then:
\begin{small}
\begin{align*}
\function{noacc}(c_1,c_2) \;\triangleq\;
\forall c' \in \mathit{Call}.\;
\big(
\function{orderedAfterCall}(c_1,c')
\implies
\neg \function{orderedAfterCall}^{+}(c',c_2)
\big).
\end{align*}
\end{small}
\end{definition}

Intuitively, $\function{noacc}(c_1, c_2)$ states that every call conflicting and losing to $c_1$ is guaranteed to be linearized before $c_2$, or to be unordered with respect to it because the two commute, so that once $c_2$ is applied, discarding $c_1$ cannot be observed through any future conflict.
Using this predicate, we can relax the definition of redundancy:

\begin{small}
\begin{align*}
\redundantBy(e_r,e_i) \triangleq {}&
    e_r \eb e_i
    \land \subsumed(c_r, c_i)
    \land \function{noacc}(c_r,c_i) \\
&\land \bigl(c_r.op \neq c_i.op
    \lor \commutative(c_r,c_i)\bigr).
\end{align*}
\end{small}

The final conjunct restricts the relaxation to calls of different
operation types (or to commuting calls of the same type).
This is necessary because, for self-conflicting operations, arbitration is
resolved at the event level by the total-order oracle $\Omega$
(\cref{def:arbPolicy}), which the call-level relation
$\function{orderedAfterCall}$---and hence $\function{noacc}$---does not
capture.

This optimization may alter the observable concurrency semantics of the CRDT. For example, consider two replicas that each execute $\op{rmv}(v)$ followed by $\op{add}(v)$ (example depicted in \cref{fig:rmv-wins-set-problem}).
Under our original model, after merging, the two $\op{rmv}$ operations win in arbitration over the $\op{add}$ operations, and the final set is empty.
Under the relaxed redundancy relation (as well as in the compact RWSet of~\citet{pureop}), the latter \op{add} operations remain visible after convergence, yielding a final state in which $v$ is present.
As such, the relaxed redundancy relation trades semantic behavior for improved compaction.

This example makes the trade-off explicit.
The original redundancy relations strictly enforce the arbitration order.
The relaxed relation instead gives preference to the \emph{sequential} semantics of the data type: an operation that is causally overwritten within its own history (here, a \op{rmv} followed by an \op{add} of the same element) is discarded whenever $\function{noacc}$ establishes that doing so cannot cause divergence.

Since $\mathit{Call}$ is finite and the arbitration policy is acyclic, the
$\function{noacc}$ predicate is interpreted coinductively as the greatest
fixpoint of the constraint system. It can therefore be computed statically from
the analysis results.

\section{Comparison of Synthesis Procedure with Katara} \label{sec:app-Katara-comparison}

Katara and Morpheus both start from a sequential specification, but they differ substantially in the amount of programmer guidance they require and in the kind of CRDT they synthesize. \Cref{tbl:syn-overview} gives an overview of the expected inputs and final output.

\begin{table}[t]
\centering
\small
\begin{tabular}{p{0.18\linewidth} p{0.40\linewidth} p{0.35\linewidth}}
\toprule
Aspect & Katara & Morpheus \\
\midrule
Sequential input & Sequential datatype written in a language that can be compiled to LLVM IR & Sequential datatype written in VeriFx \\
Conflict handling & Programmer-specified arbitration strategy & Synthesis explores and selects compatible designs automatically \\
Output form & State-based CRDT merge logic in Rosette & Pure operation-based CRDT implementation (in TypeScript or Scala) \\
\bottomrule
\end{tabular}
\caption{High-level comparison between Katara and Morpheus.}
\label{tbl:syn-overview}
\end{table}

\paragraph{Katara.} Katara expects a sequential implementation together with explicit guidance and a policy that encodes the intended convergence strategy. These inputs are essential for steering the search and determining which concurrent behaviors are acceptable. The policy is generally encoded as an operation arbitration strategy. Its output is a state-based CRDT expressed as merge logic in Rosette, rather than an executable operation-based implementation.

\paragraph{Morpheus.} Morpheus expects a sequential datatype written in VeriFx. From this single input, it automatically derives the specification and explores a space of pure operation-based CRDT designs. The programmer does not need to provide any conflict-resolution policy or arbitration logic. Finally, Morpheus can compile discovered designs into TypeScript (for the Flec runtime) or Scala implementations.

\begin{figure}[t]
\centering
\small

\newcommand{\seqboxheight}{12.5em}

\begin{minipage}[t]{0.48\linewidth}
\centering
\textbf{Katara input}

\medskip
\emph{Sequential implementation}

\vspace{0.25em}
\begin{minipage}[t][\seqboxheight][t]{\linewidth}
\begin{lstlisting}[language=C,basicstyle=\ttfamily\scriptsize]
set* test_init_state() {
  return set_create();
}
set* test_next_state(set* state, int add, int value, int clock) {
  if (add == 1) {
    return set_add(state, value);
  } else {
    return set_remove(state, value);
  }
}
\end{lstlisting}
\end{minipage}

\vspace{0.5em}
\emph{Concurrency semantics}

\begin{lstlisting}[basicstyle=\ttfamily\scriptsize]
"add_wins_set": {
    "ll_name": "sequential1_clock",
    "inOrder": lambda arg1, arg2: Ite(
        # if first command is insert
        Eq(arg1[0], IntLit(1)), 
        # second command must be insert 
        Eq(arg2[0], IntLit(1)), 
        # second can be insert or remove
        BoolLit(True),  
    ),
    "opPrecondition": lambda op: Ge(op[-1], IntLit(1)),
    "stateTypeHint": Set(OpaqueInt()),
    "opArgTypeHint": [BoolInt(), OpaqueInt(), ClockInt()],
    "queryArgTypeHint": [OpaqueInt()],
    "queryRetTypeHint": BoolInt(),
    "fixedLatticeType": (
        lat.Map(OpaqueInt(), lat.MaxInt(ClockInt())),
        lat.Map(OpaqueInt(), lat.MaxInt(ClockInt()))
    ),
},
\end{lstlisting}
\end{minipage}
\hfill
\begin{minipage}[t]{0.48\linewidth}
\centering
\textbf{Morpheus input}

\medskip
\emph{Sequential implementation}

\vspace{0.25em}
\begin{minipage}[t][\seqboxheight][t]{\linewidth}
\begin{lstlisting}[language=VeriFx,basicstyle=\ttfamily\scriptsize]
class SeqSet[V](elems: Set[V]) {
  def init() = new SeqSet(new Set[V]())
  def add(e: V) = new SeqSet(this.elems.add(e))
  def rmv(e: V) = new SeqSet(this.elems.remove(e))
  def clear() = new SeqSet(new Set[V]())
}
\end{lstlisting}
\end{minipage}

\vspace{0.5em}
\emph{Concurrency semantics}

\begin{center}
\fbox{
\begin{minipage}{0.82\linewidth}
\centering
\vspace{0.5em}
\textbf{None}\\[0.35em]
Specifications and conflict-resolution choices are derived automatically by Morpheus.
\vspace{0.5em}
\end{minipage}
}
\end{center}

\end{minipage}

\caption{Example programmer inputs for Katara and Morpheus. Katara requires explicit programmer guidance for discovering the Add-Wins set, whereas Morpheus requires only the sequential datatype to generate all classic set designs.}
\label{fig:katara-morpheus-inputs}
\end{figure}

A concrete side-by-side example of expected inputs for Katara and Morpheus is shown in figure \ref{fig:katara-morpheus-inputs}.
Katara will synthesize an add-wins set from this specification; Morpheus will synthesize all four classic set designs.
In short, Katara relies on explicit semantic guidance from the programmer to resolve conflicts, whereas Morpheus automates this step and synthesizes the replicated design directly from the sequential behavior.

\end{document}